\documentclass[lettersize,journal]{IEEEtran}
\usepackage{amsmath,amsfonts}
\usepackage{algorithmic}
\usepackage{array}
\usepackage[caption=false,font=normalsize,labelfont=sf,textfont=sf]{subfig}
\usepackage{textcomp}
\usepackage{stfloats}
\usepackage{subfig}
\usepackage{url}
\usepackage{verbatim}
\usepackage{graphicx}
\usepackage{amsthm,amsmath,amssymb}
\usepackage{bm}
\usepackage{multirow}
\usepackage{makecell}
\usepackage{adjustbox}
\usepackage{tikz}
\usetikzlibrary{
	shapes.geometric,
	patterns,
	calc,
	positioning,
	decorations.pathreplacing
}
\usetikzlibrary{patterns,positioning}

\newtheorem{lemma}{Lemma}
\newtheorem{theorem}[lemma]{Theorem}
\newtheorem{coro}[lemma]{Corollary}
\newtheorem{definition}[lemma]{Definition}

\newtheorem{rmk}[lemma]{Remark}

\usepackage{algorithm}
\usepackage{algorithmic}
\usepackage{color}
\newcommand{\rev}[1]{{\color{blue}#1}}
\usepackage{diagbox}
\usepackage{multirow}
\def\BibTeX{{\rm B\kern-.05em{\sc i\kern-.025em b}\kern-.08em
    T\kern-.1667em\lower.7ex\hbox{E}\kern-.125emX}}
\usepackage{balance}
\begin{document}
\title{Cost-Utility Trade-Off in Multi-Vehicle Routing: An Approximation Algorithm for $k$-Penalized Multi-Depot Multiple TSP}
\author{Wei Liang\textsuperscript{1*}, Yuhang Weng\textsuperscript{1}, Qile He\textsuperscript{1}, Riheng Jia\textsuperscript{1}, Feilong Lin\textsuperscript{1} and Zhao Zhang\textsuperscript{2*}
	
	\thanks{\textsuperscript{1}School of Computer Science and Technology, Zhejiang Normal University, Jinhua, Zhejiang, 321004, P. R. China.\\
		E-mail: \textsuperscript{1}lvecho1019@zjnu.edu.cn, 202520501180@zjnu.edu.cn, qilehe@zjnu.edu.cn, rihengjia@zjnu.edu.cn, bruce\_lin@zjnu.edu.cn}
	\thanks{\textsuperscript{2}School of Mathematical Sciences, Zhejiang Normal University, Jinhua, Zhejiang, 321004, P. R. China.}
	\thanks{*Corresponding author. E-mail\textsuperscript{1}: lvecho1019@zjnu.edu.cn; E-mail\textsuperscript{2}: hxhzz@sina.com}
}
\markboth{Journal of \LaTeX\ Class Files,~Vol.~18, No.~9, September~2020}%
{How to Use the IEEEtran \LaTeX \ Templates}

\maketitle

\begin{abstract}
\rev{In this paper, we study route scheduling for a fleet of mobile vehicles (including unmanned aerial vehicles, robots, and other autonomous agents) serving Points of Interest (PoIs). We introduce the $k$-Penalized Multi-Depot Multiple Traveling Salesman Problem ($k$-PenMDMTSP), which combines a minimum service requirement with heterogeneous penalties for unserved PoIs. Given a set $P$ of PoIs, a set $R$ of depots with one vehicle assigned to each depot, a metric travel-cost function $w$, a nonnegative effective penalty $\pi_v$ for each PoI, and an integer $k\le |P|$, the objective is to construct depot-rooted closed routes that collectively serve at least $k$ PoIs and minimize the total travel cost plus the penalties of unserved PoIs. For $|R|\ge 2$, we develop a 2-approximation algorithm based on a parameterized primal-dual framework and a cut-based LP relaxation that provides a lower bound on the optimum. Experiments on eight standard benchmark instances and a campus-layout-based patrol simulation show that empirical performance depends on the penalty setting. Greedy achieves lower mean relative gaps on the benchmark instances, whereas Approx. reduces mean total cost by 9.8\%--19.6\% relative to Greedy in the campus simulation with highly penalized critical PoIs, at the cost of longer running times.}
\end{abstract}


\section{Introduction}
\IEEEPARstart{T}{he} real world is full of {\em vehicle routing problems} (VRPs), such as using unmanned aerial vehicles (UAVs) to inspect harsh environments, dispatching robots to collect data from positions of interest (PoIs) in a conservation area, scheduling shuttles to pick up employees, etc \cite{VRPbook1}. In many real world applications, because tasks usually have large scales, multiple vehicles are employed. Designing routes for them is a basic concern, which can be classified into the {\em multiple vehicle routing problem} (MVRP) \cite{VRPbook2,Braekers-VRP,shojaeefard2022nested}. In a basic MVRP model, multiple vehicles are dispatched from their depots, and after accomplishing their services, return to their depots. It is desired that the total traveling distance is as small as possible. This model is essentially the same as the {\em multiple travelling salesman problem} (MTSP).  As a fundamental combinatorial optimization problem, MTSP is closely related to some other optimization problems, such as the sweep coverage problem \cite{Gao2018,liang2022approximation,wu2020optimal} and the task assignment problem \cite{oncan2007survey,mohtavipour2023smooth}. As an important model in the real world, MTSP is widely applied in the fields including robotics \cite{Pasqualetti-2012,macharet2018survey}, logistics \cite{murray2020,kitjacharoenchai2019}, networking \cite{liu2019,Li-2011}, etc.

\begin{figure}[h]
	\centering
	\subfloat[full service]{
		\includegraphics[width=6cm]{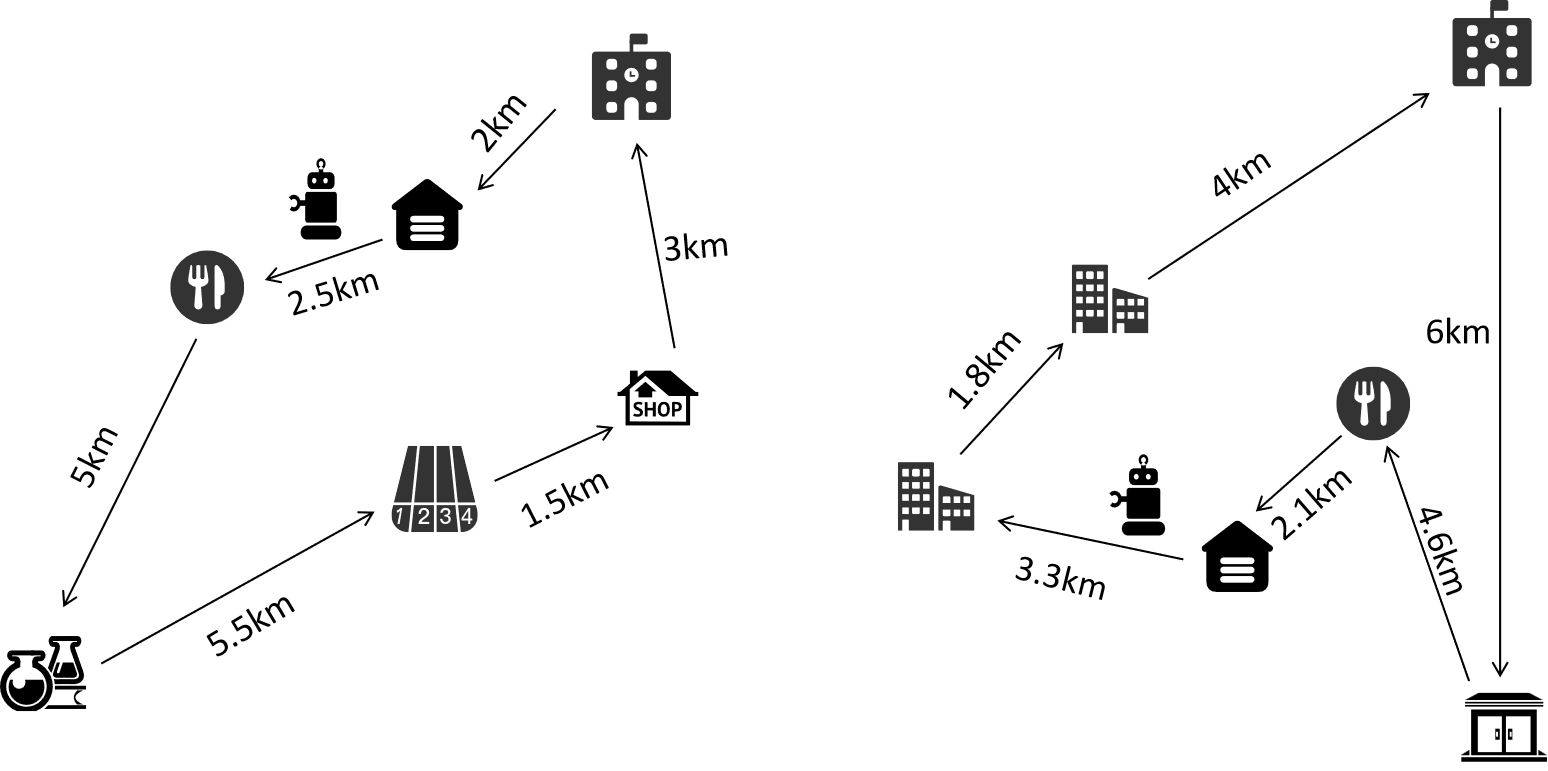}
		\label{subfig0814-1}
	}
	\hfill
	\subfloat[partial service]{
		\includegraphics[width=6cm]{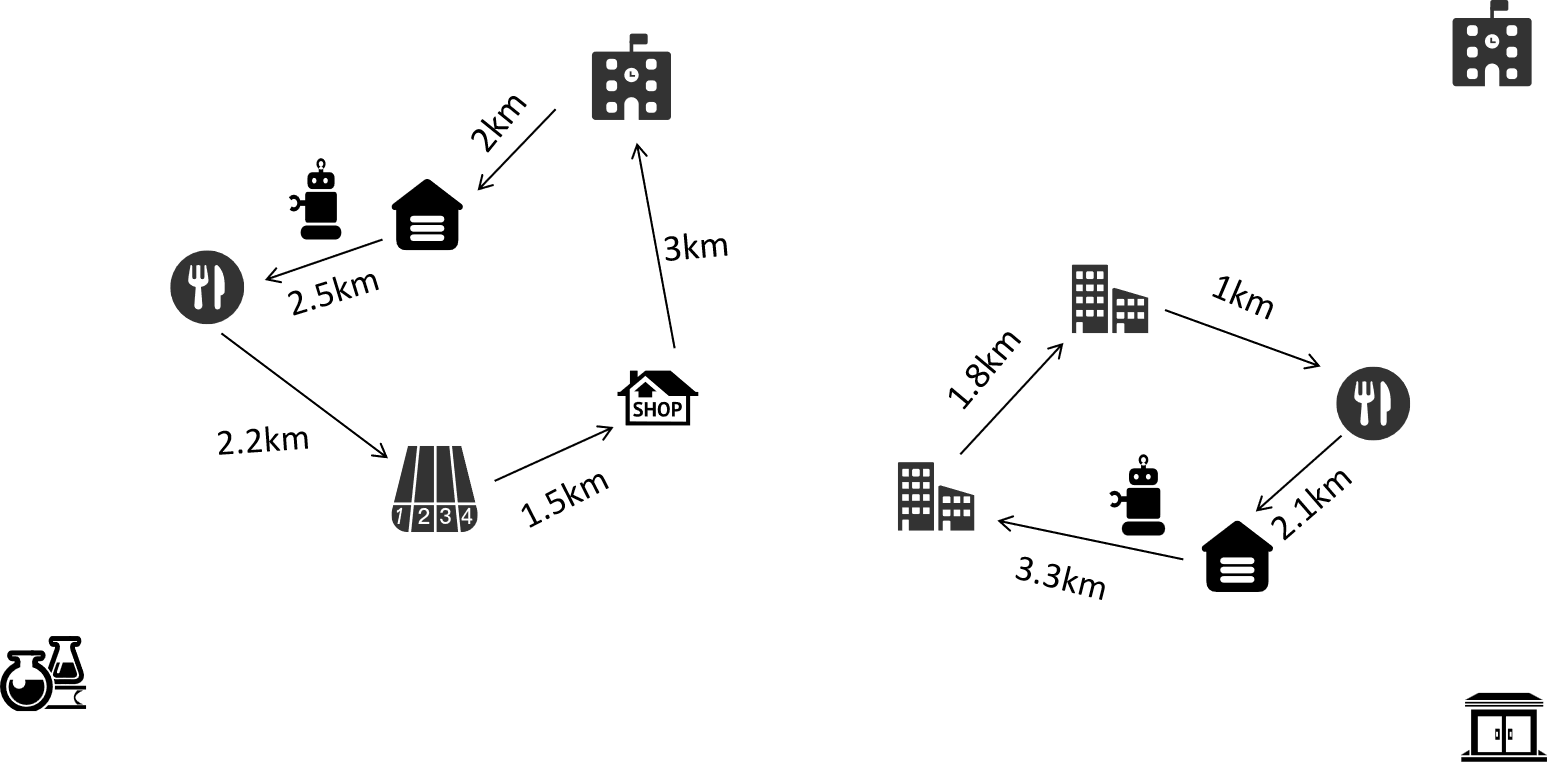}
		\label{subfig0814-2}
	}
	\caption{\rev{Full versus partial service in the campus toy example: serving fewer PoIs can substantially reduce travel cost, but pure partial coverage does not distinguish critical from ordinary PoIs.}}
	\label{fig0402-1}
\end{figure}
\begin{figure}[h]
	\centering
	\subfloat[introduce penalty]{
		\includegraphics[width=6cm]{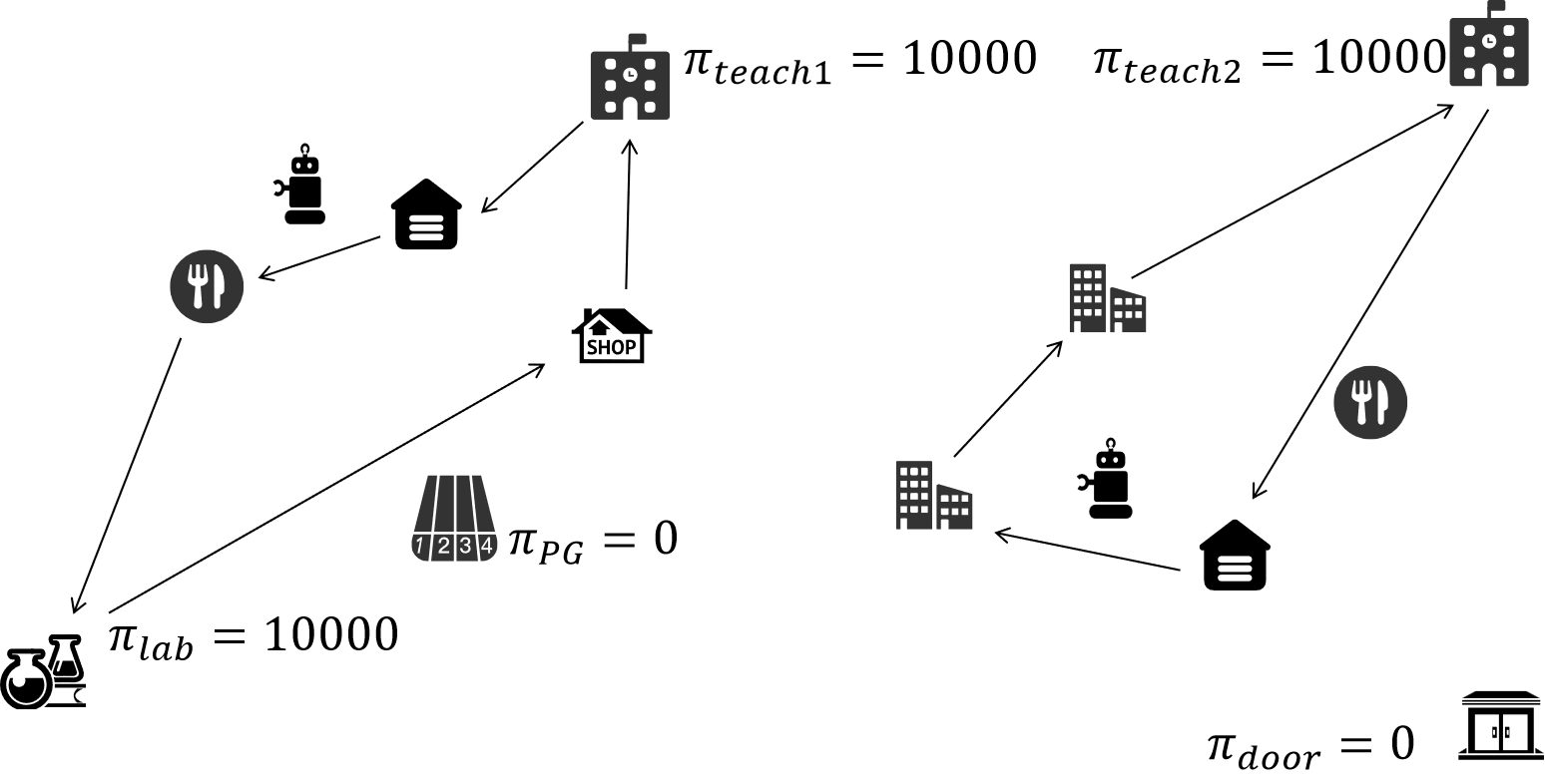}
		\label{subfig1219-1}
	}
	\hfill
	\subfloat[adjust penalty]{
		\includegraphics[width=6cm]{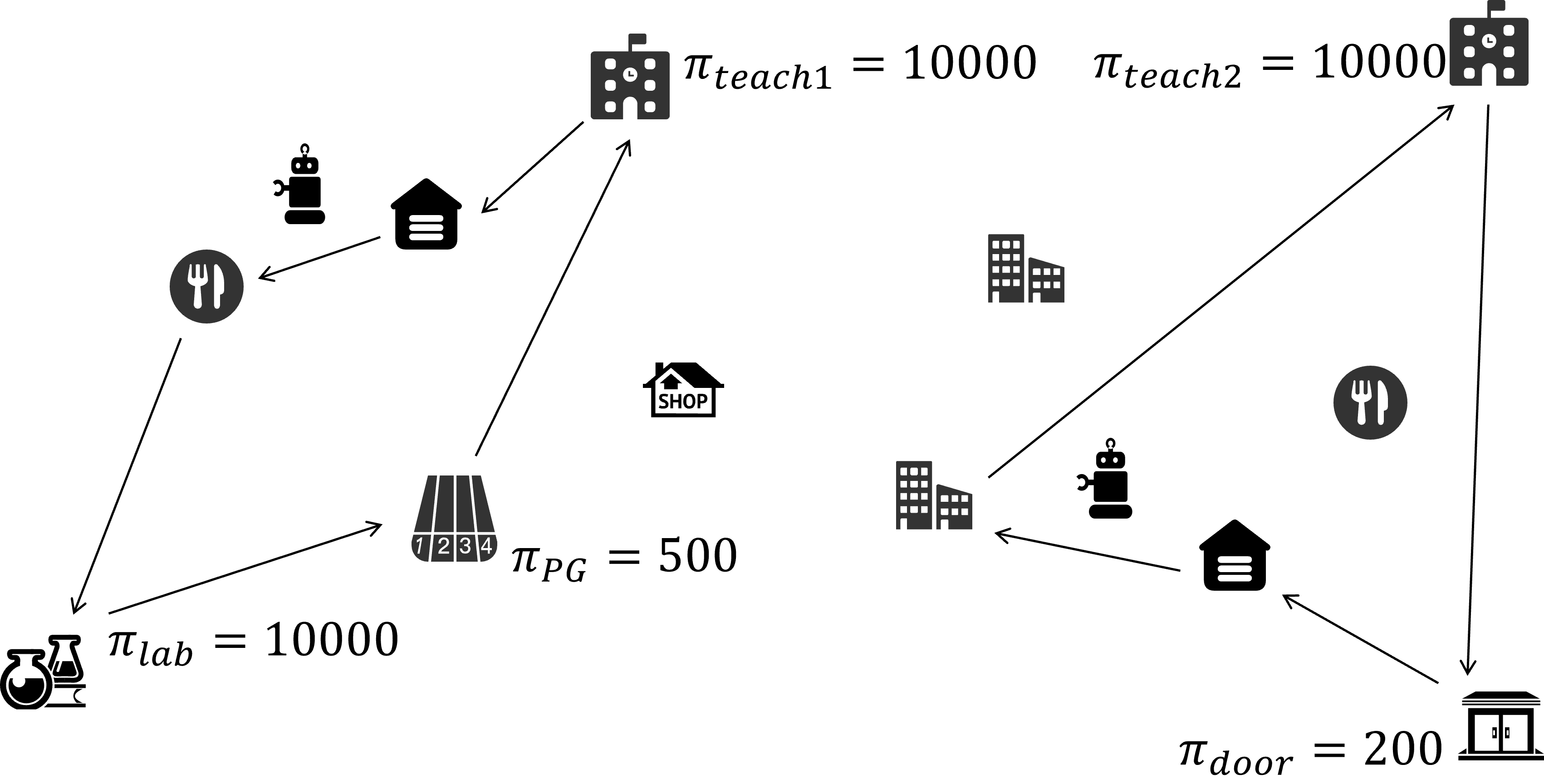}
		\label{subfig1219-2}
	}
	\caption{\rev{Illustration of effective service-loss penalties. Larger penalties make omission more costly; the values shown are illustrative generalized-cost quantities, not dimensionless importance scores.}}
	\label{fig1219-1}
\end{figure}

\rev{Most existing studies in robot path planning require all PoIs to be served \cite{plonski2019approximation,stefas2020approximation,trigui2017fl,imeson2019smt}. From a cost-saving perspective, however, it may be beneficial to leave some geographically remote PoIs unserved, provided that a required service level is still met. Consider the campus example in Fig.~\ref{fig0402-1}. Serving all ten inspection points yields a total travel distance of 41.3 km, whereas serving seven points yields 19.4 km, reducing the travel distance by about 53\%. Pure partial coverage may nevertheless omit remote but critical facilities. We therefore associate every PoI $v$ with an effective penalty $\pi_v$ representing the service-loss cost incurred if $v$ is not visited. Importantly, $\pi_v$ is expressed in the same generalized cost unit as the travel term. More generally, if $q_v$ is a dimensionless importance/risk score, one may set $\pi_v=\lambda q_v$, where $\lambda\ge0$ converts the score to the travel-cost scale. Similarly, a physical distance may be converted to travel cost by a per-unit coefficient. Thus the two terms in the objective are commensurable; changing physical units requires the corresponding conversion coefficients to be changed consistently. The numerical values in Fig.~\ref{fig1219-1} are illustrative effective penalties rather than unit-free importance labels. Increasing a PoI's effective penalty makes omitting that PoI more expensive and can therefore change the selected service set.}

\rev{Motivated by this trade-off, we propose the $k$-penalized multi-depot multiple traveling salesman problem ($k$-PenMDMTSP). Each PoI has a nonnegative effective penalty for missed service, and the fleet must serve at least $k$ PoIs. The objective is the total travel cost plus the effective penalties of the unserved PoIs.}

\subsection{Related Work}

\subsubsection{Applications of (Multiple) TSP in Vehicle Routing}
A wide variety of TSP variants have been proposed to study vehicle routing problems across diverse scenarios. 

Plonski and Isler \cite{plonski2019approximation} studied the problem of efficient aerial image capture with UAVs, where the drone must observe multiple ground targets, each requiring a specific resolution and fixed field of view. They introduced the {\em cone-TSP with neighborhoods problem} (Cone-TSPN), a 3D variant of the TSP that seeks the shortest closed tour starting at a pre-specified point and intersecting a set of given cones. The authors designed an \(O\left(1 + \log\frac{h_{\max}}{h_{\min}}\right)\)-approximation algorithm, where $h_{\max}$ and $h_{\min}$ are the maximum and the minimum cone heights, respectively.
Later, Stefas {\it et al.} \cite{stefas2020approximation} extended the previous problem to scenarios where the optimal viewing angle is not vertical (nadir). For this purpose, the authors generalized Cone-TSPN to Tilted Cone-TSPN by incorporating an orientation (tilt) angle $\epsilon_i$ for each $c_i$. They gave an $O(\frac{1+\tan \alpha}{1-\tan\epsilon\tan \alpha}(1+\log\frac{h_{\max}}{h_{\min}}))$-approximation algorithm, where $\alpha$ is the apex angle of the view cone and  $\epsilon=\max\{\epsilon_1,\ldots,\epsilon_n\}$. 

In \cite{Deng-TON}, Deng {\it et al.} investigated the {\em min-max cycle cover problem with neighborhoods (MMCCN)}. This problem aims to construct closed routes for multiple vehicles to cover all PoIs, with the objective of minimizing the maximum route duration (sum of travel time and PoI service time). A vehicle is allowed to serve a PoI as long as it stays within the corresponding neighborhood of that PoI. Leveraging the 6.75-approximation algorithm for the traveling salesman problem with neighborhoods (TSPN) proposed in \cite{Dumitrescu-TALG}, they derived an approximate solution with a performance bound of at most $(28+\varepsilon)opt+112r$, where $opt$ denotes the optimal value and $r=\frac{R}{\eta}$ with $R$ being the neighborhood radius and $\eta$ the vehicle speed. Xu {\it et al.} \cite{Xu-TON2022} studied the {\em minimum vehicle deployment problem for delay-sensitive IoT data collection with neighborhoods}. The goal is to minimize the number of deployed vehicles while constraining the total travel time of each vehicle within a delay bound $B$. Based on the same 6.75-approximation algorithm for TSPN in \cite{Dumitrescu-TALG}, their approach requires at most $(27+108\lambda)opt-(67.2\lambda+12.5)$ vehicles, where $opt$ is the optimal number of vehicles and $\lambda=\frac{R}{B}$.

	Furthermore, (Multiple) TSP is also widely applied in robotic task allocation \cite{trigui2017fl, wei2020particle}, sample collection\cite{imeson2019smt}, periodic routing\cite{Liang-BSC-TON,Asghar2025,alamdari2014persistent}, adversarial coverage\cite{yehoshua2016robotic,shi2023robust}, and others.

\subsubsection{Approximation Algorithms of MTSP}
MTSP has been studied over 30 years. In view of servers, it involves salesmen, robots, unmanned aerial vehicles (UAVs), etc. In view of applications, it involves transportation, data collection, cooperative mission, etc. In view of approaches, it involves exact algorithms, approximation algorithms, genetic algorithm, etc. For a comprehensive survey on MTSP, one may refer to \cite{cheikhrouhou2021,bektas2006}. In this paper, we focus on the studies of approximation algorithms.

In the study of various TSPs, the distance function is always assumed to be {\em metric}, because it is well-known \cite{Vazirani}
that the non-metric TSP problem cannot be approximated within any polynomial-time computable factor unless $P$=$NP$. The most prevailing variant of MTSP is the {\em multiple depot MTSP} (MDMTSP). In MDMTSP, there is a set $D$ of depots, each depot is associated with one vehicle. Each vehicle departs from and returns to its depot. Rathinam {\it et al.} \cite{rathinam2007} gave a 2-approximation algorithm. Subsequent works are dedicated to trying to improve approximation ratio to $\frac{3}{2}$. However, it still remains as an open problem. In \cite{xu2011}, Xu {\it et al.} improved the approximation ratio to $2-\frac{1}{|D|}$, and in \cite{xu2015}, they showed that MDMTSP admits a $\frac{3}{2}$-approximation with time $O(n^{\Theta(|D|)})$. Note that the time complexity   exponentially depends on the number of depots. In \cite{mnich2023}, the time complexity was reduced to $2^{|D|}\cdot n^{O(1)}$. Besides, the authors gave a randomized algorithm achieving ratio $(\frac{3}{2}+\epsilon)$ with a constant probability, which is executed in time $\left(\frac{ 1}{\epsilon}\right)^{O(|D|\log|D|)}\cdot n^{O(1)}$.

All the above works on MDMTSP require that every PoI should be served by the robots. There are only two papers allowing some PoIs to be ignored. In \cite{liang2022approximation}, Liang {\it et al.} presented a 2-approximation algorithm for the {\em penalized MDMTSP} (i.e., $0$-PenMDMTSP). Later, they \cite{liang2025approximation} extended the work to the setting when there is no prespecified depots.





\subsubsection{Approximation Algorithms of TSP with Partial Coverage requirement}

When $|R|=1$ and $\pi_v=0$ for all $v$ in $k$-PenMDMTSP, it is a $k$-TSP. A problem closely related to $k$-TSP is the $k$-MST problem, which aims to find a minimum weight tree spanning at least $k$ nodes. Ravi {\it et al.} \cite{ravi1996spanning} were the first to study approximation algorithm for $k$-MST. They gave a $3\sqrt{k}$-approximation algorithm. The current best ratio for $k$-MST is 2 achieved in \cite{garg2005saving}, and the same result holds for $k$-TSP.

Incorporating penalty concern into the $k$-MST problem, we have the {\em $k$-penalized Steiner tree problem} ($k$-PenST), which asks for a tree spanning at least $k$ nodes such that the tree-plus-penalty value is minimized. Related studies may refer to \cite{han2019,matsuda2019,pedrosa2022}. The currently best known result is a 2-approximation algorithm given by Pedrosa and Rosado \cite{pedrosa2022}.

\rev{The $k$-PenMDMTSP combines three features that are separated in the closest existing models. Penalized MDMTSP allows PoIs to be skipped at a penalty but does not impose a minimum service quota; $k$-TSP/$k$-MST imposes a coverage quota but has no heterogeneous missed-service penalties; and $k$-PenST combines a quota and penalties but asks for a single tree rather than several depot-rooted tours. In addition, recent MTSP and persistent-routing work continues to study multiple-depot and multi-robot settings \cite{mnich2023,Asghar2025,shi2023robust}. Our setting therefore requires a lower-bound argument that remains valid with a nonconstant number of roots.}


\subsection{Our Contributions}
Our main contributions are as follows.
\begin{itemize}
    \item We formulate $k$-PenMDMTSP, integrating a minimum PoI-service requirement, heterogeneous penalties for unserved PoIs, and multiple fixed depots. We design a 2-approximation algorithm for this problem.

    \item We develop a cut-based LP relaxation and a parameterized primal-dual framework to obtain a lower bound for instances with a nonconstant number of roots. Unlike the formulation in~\cite{pedrosa2022}, which uses set-indexed indicators, our formulation uses node-indexed indicators and constraints indexed by node-set pairs $(v,S)$ with $v\in S$. A finer-grained dual analysis yields a feasible dual solution and establishes the 2-approximation guarantee. The resulting algorithm also reduces the time complexity by a factor of $O(|V|)$ compared with the method in~\cite{pedrosa2022}.
    
       To be specific, in \cite{pedrosa2022}, indicator variables $x_S$ are used for every node set $S$. In contrast, we implement indicator variables $x_v$ for every node $v$, which results in more constraints in the LP formulation, namely there is a constraint for every node-set pair $(v,S)$ with $v\in S$. Intuitively, introducing more constraints makes the LP formulation much tighter. On the other hand, introducing more constraints, which results in more dual variables, brings greater difficulties to the design and analysis. However, through a finer-grained analysis, we managed to derive a lower bound of the optimal solution, based on which a 2-approximation ratio is successfully achieved.

    \item \rev{We conduct extensive experiments on eight NEO MDVRP benchmark instances and a campus-layout-based patrol simulation, comparing Approx. with three baseline algorithms. On the benchmark instances, Greedy achieves lower mean relative gaps than Approx. under both demand-based penalties (2.51\% vs. 3.79\%) and distance-based penalties (2.30\% vs. 7.52\%). In contrast, in the campus simulation with heterogeneous penalties for critical PoIs, Approx. achieves the lowest mean total cost in all nine settings, reducing the mean total cost of Greedy by 9.8\%--19.6\%. These improvements are statistically significant under paired tests, despite the longer running times of Approx.
    }
\end{itemize}

\subsection{Organization}

The rest of this paper is organized as follows: The problem is formally defined in Section 2, together with some preliminary results. The 2-approximation algorithm for $k$-PenMDMTSP is presented in Section 3. Section 4 evaluates the performance of our algorithms through experiments. Section~5 concludes the paper.

\section{Problem formulation and preliminaries}
This section formally defines the problems and introduces some related terminologies.

The environment of vehicle routing is discretized as a network $N=(V,R,E,w)$, which consists of a set $V$ of nodes, a prespecified subset $R=\{r_1,r_2,\ldots,r_M\}\subseteq V$ of nodes called {\em depots}, and a distance function $w$ on $E$. Nodes in $P=V\setminus R$ are called {\em points of interest} (PoIs). For $E'\subseteq E$, let $w(E')=\sum_{e\in E'}w_e$. 
Call $N$ a metric network if $w$ is {\em metric}, that is, $w$ is non-negative, symmetric and satisfies triangle inequality, i.e., $\forall x,y,z\in V$,
$$
w(x,y)\leq w(x,z)+w(z,y),
$$
where $w(x,y)$ is the distance between nodes $x$ and $y$.

\begin{definition}[$k$-Penalized Multi-Depot Multiple Traveling Salesman Problem ($k$-PenMDMTSP)]\label{pro624-1}
\rev{\em Given a metric network $N=(V,R,E,w)$, let $P=V\setminus R$ be the set of PoIs, let $k\in\{1,\ldots,|P|\}$, and let $\pi:P\to\mathbb{R}_{\ge0}$ be the effective penalty function. Each depot $r\in R$ is associated with one vehicle. A feasible solution is a collection $\mathcal C_R=\{C_r:r\in R\}$ where each $C_r$ is a closed route starting and ending at $r$. Define the set of served PoIs by
\[
P(\mathcal C_R)=P\cap\Bigl(\bigcup_{r\in R}V(C_r)\Bigr),
\qquad
\pi(S)=\sum_{v\in S\cap P}\pi_v \quad(S\subseteq V).
\]
The solution must satisfy $|P(\mathcal C_R)|\ge k$ and minimizes
$w(\mathcal C_R)+\pi(P\setminus P(\mathcal C_R))$, where $w(\mathcal C_R)=\sum_{r\in R}\sum_{e\in C_r}w_e$ is the total route cost.}
\end{definition}

\begin{rmk}
	\rev{\em A PoI is counted once even if it appears on more than one route. Moreover, under nonnegative metric costs there exists an optimal solution in which each served PoI is assigned to at most one route: if a PoI is visited by several routes, shortcut it from all but one route; the triangle inequality guarantees that this does not increase travel cost and the served set is unchanged. The present paper studies a fixed fleet with one labeled vehicle per depot. A fixed multiplicity of vehicles at one physical depot can be represented by co-located labeled depot copies; optimizing the fleet size itself introduces an additional fleet-selection decision and is outside the present scope.}
\end{rmk}

%


For a real number $\alpha\geq 1$, a polynomial time algorithm for a minimization problem is considered an {\em $\alpha$-approximation algorithm} if for any instance $I$ of the problem, the output of the algorithm has value at most $\alpha\cdot opt(I)$, where $opt(I)$ is the optimal value of the instance.



In this paper, as a subroutine, we shall employ a {\em short-cutting strategy} to compute a cycle $C$ from a tree $T$. This method is well-known to obtain a 2-approximate solution to the traveling salesman problem \cite{Vazirani}. It first doubles every edge in tree $T$ to create an Eulerian graph. Then, a cycle $C$ is obtained by going along an Euler tour of the double tree (which is a closed walk that traverses every edge exactly once) and short-cutting repeated nodes. When dealing with a metric graph, triangle inequality ensures $w(C)\leq 2w(T)$.

\section{Approximation Algorithms for $k$-Penalized Multi-Depot Multiple Traveling Salesman Problem}\label{sec-003}
In this section, we present a 2-approximation algorithm for $k$-PenMDMTSP. 
In Section \ref{subsec-001}, \rev{we give a cut-based LP relaxation that lower-bounds the optimal value of $k$-PenMDMTSP and write out its dual program.} In Section \ref{sec0327-1}, we propose a parameterized-primal-dual method. By adjusting the parameter, we can obtain a dual feasible solution which provides a lower bound for the optimal value of the $k$-PenMDMTSP instance. In Section~\ref{subsec-002}, a feasible solution is constructed, whose cost is no more than twice of the dual value, and thus at most twice of the optimal value of the $k$-PenMDMTSP instance.

\subsection{LP relaxation and its dual}\label{subsec-001}
\rev{For the approximation analysis, we use a cut-based lower-bounding relaxation. Let $x_v$ indicate the fractional extent to which PoI $v\in P$ is served, and let $x_e\ge0$ denote aggregate use of edge $e$. For a node set $S$, let $\delta(S)$ be the edge cut induced by $S$. Every feasible route set $\mathcal C_R$ induces a feasible point of the relaxation below: set $x_v=1$ for $v\in P(\mathcal C_R)$ and zero otherwise, and let $x_e$ equal the total number of traversals of $e$ across all routes. If $v\in S\subseteq P=V\setminus R$ is served, a depot-rooted closed route containing $v$ must cross $\delta(S)$ at least twice, hence $x(\delta(S))\ge2x_v$. Therefore, the relaxation optimum is no larger than the optimum of $k$-PenMDMTSP.}
\begin{eqnarray}\label{lp-2}
    &&\min \sum_{e\in E}w_ex_e+\sum_{v\in P}\pi_v(1-x_v)  \\
    \mbox{s.t.}&&\sum_{e:e\in\delta(S)}x_e\geq 2x_v, \quad \forall v\in S\subseteq P, \nonumber\\
    &&\sum_{v\in P}x_v\geq k,\nonumber\\
    &&0\leq x_v\leq 1, \quad \forall v\in P, \nonumber\\
    &&x_e\geq 0, \quad \forall e\in E. \nonumber
\end{eqnarray}
\rev{In particular, taking $S=\{v\}$ gives $x_v\le \frac12\sum_{e\in\delta(\{v\})}x_e$, which explicitly links the vertex and edge variables.}
The dual program is
\begin{eqnarray}\label{dual-1}
    && \max\ \alpha k-\sum_{v\in P}\beta_v+\pi(P) \\
    \mbox{s.t.} && 2\sum_{S\subseteq P:v\in S}y_{v,S}+\beta_v\geq \alpha+\pi_v, \quad \forall v\in P, \nonumber\\
    && \sum_{ S\subseteq P:e\in\delta(S)}\sum_{v\in S}y_{v,S}\leq w_e, \quad \forall e\in E,\nonumber\\
    && y_{v,S}\geq 0, \quad\forall v\in S\subseteq P,\nonumber\\
    &&\beta_v\geq 0, \quad\forall v\in P\nonumber\\
     && \alpha\geq 0.\nonumber
\end{eqnarray}

\subsection{Parameterized-primal-dual method}\label{sec0327-1}
In this section, we present a parameterized-primal-dual method. The method consists of two phases: parameterized-growth-phase and reverse-prune-phase.

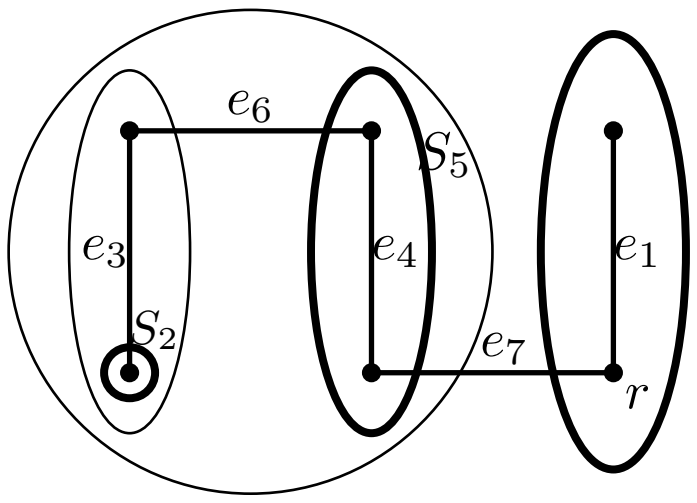
\begin{figure}[htpb]
	\begin{center}
		\begin{tikzpicture}[scale=0.8]
			\filldraw(0,0)circle(2pt);
			\filldraw(0,2)circle(2pt);
			\filldraw(2,0)circle(2pt);
			\filldraw(2,2)circle(2pt);
			\filldraw(4,0)circle(2pt);
			\filldraw(4,2)circle(2pt);
			\draw[line width = 1pt](0,0)--(0,2);
			\draw[line width = 1pt](0,2)--(2,2);
			\draw[line width = 1pt](2,2)--(2,0);
			\draw[line width = 1pt](2,0)--(4,0);
			\draw[line width = 1pt](4,0)--(4,2);
			\node (r1) at (4.2,-0.2) {$r$};
			\node (r1) at (-0.2,1) {$e_3$};
			\node (r1) at (1,2.2) {$e_6$};
			\node (r1) at (2.2,1) {$e_4$};
			\node (r1) at (3.1,0.2) {$e_7$};
			\node (r1) at (4.2,1) {$e_1$};
			\draw[line width = 1.5pt](0,0)circle(6pt);\node (r1) at (0.2,0.35) {\small$S_2$};
			\draw[line width = 0.5pt](0,1)ellipse(0.5 and 1.5);
			\draw[line width = 1.5pt](2,1)ellipse(0.5 and 1.5);
			\draw[line width = 0.5pt](1,1)circle(2);
			\node (r1) at (2.6,1.8) {$S_5$};
			\draw[line width = 1.5pt](4,1)ellipse(0.6 and 1.8);
		\end{tikzpicture}
	\end{center}
	\caption{\rev{Running example of the growth phase for one rooted component. Edge labels indicate insertion events and $S_2,S_5$ indicate node set-deactivation events.}}\label{fig1230-1}
\end{figure}

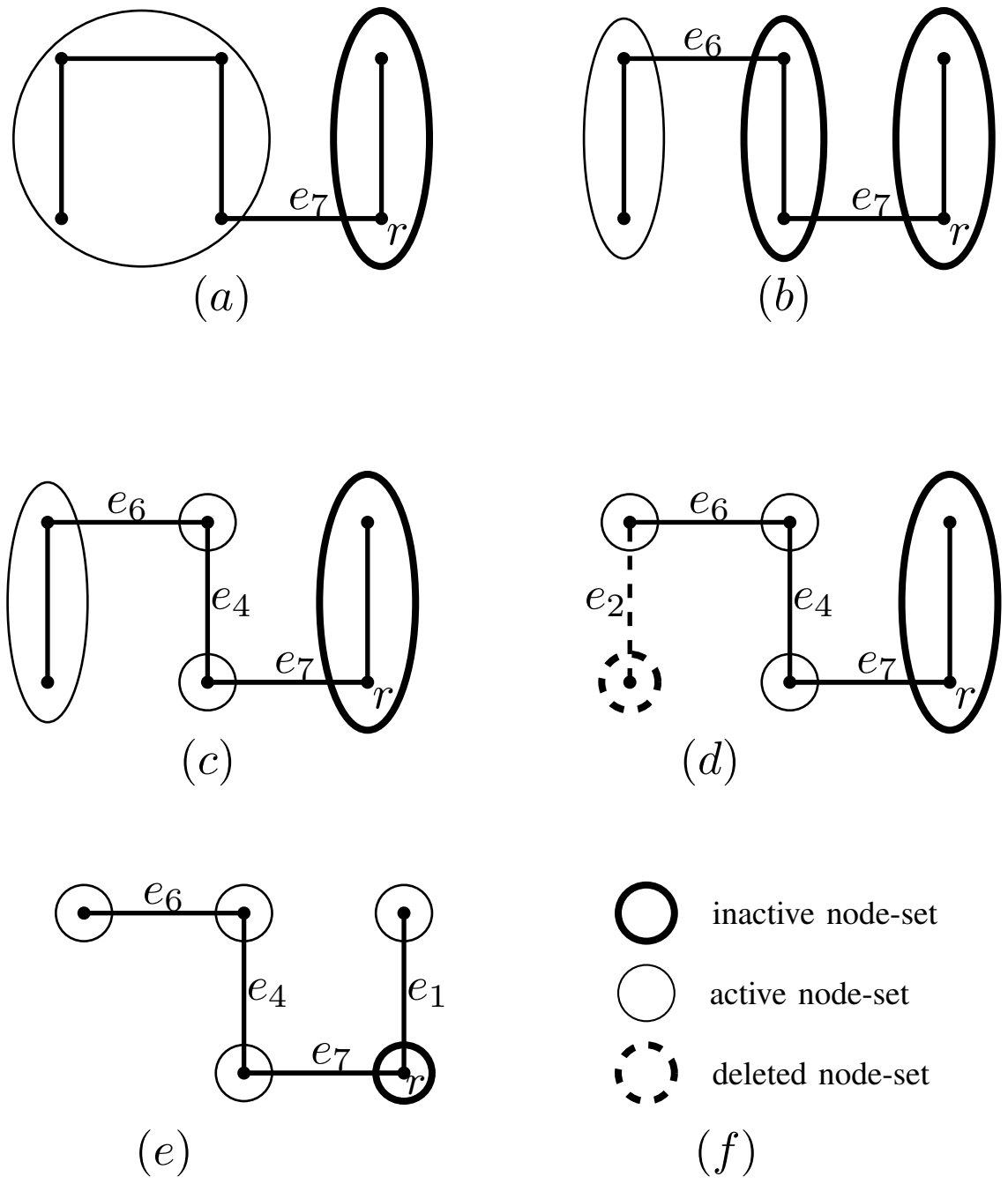
\begin{figure}[htpb]
	\begin{center}
		\begin{tikzpicture}[scale=0.6]
			\filldraw(0,0)circle(2pt);
			\filldraw(0,2)circle(2pt);
			\filldraw(2,0)circle(2pt);
			\filldraw(2,2)circle(2pt);
			\filldraw(4,0)circle(2pt);
			\filldraw(4,2)circle(2pt);
			\draw[line width = 1pt](0,0)--(0,2);
			\draw[line width = 1pt](0,2)--(2,2);
			\draw[line width = 1pt](2,2)--(2,0);
			\draw[line width = 1pt](2,0)--(4,0);
			\draw[line width = 1pt](4,0)--(4,2);
			\node (r1) at (4.2,-0.2) {$r$};
			\draw[line width = 0.5pt](1,1)circle(1.6);
			\draw[line width = 1.5pt](4,1)ellipse(0.6 and 1.6);
			\draw[line width = 1pt](2,0)--(4,0);\node (r1) at (3.1,0.2) {$e_7$};
			\node (r1) at (2,-1) {$(a)$};
		\end{tikzpicture}
		\hskip 1cm
		\begin{tikzpicture}[scale=0.6]
			\filldraw(0,0)circle(2pt);
			\filldraw(0,2)circle(2pt);
			\filldraw(2,0)circle(2pt);
			\filldraw(2,2)circle(2pt);
			\filldraw(4,0)circle(2pt);
			\filldraw(4,2)circle(2pt);
			\draw[line width = 1pt](0,0)--(0,2);
			\draw[line width = 1pt](0,2)--(2,2);
			\draw[line width = 1pt](2,2)--(2,0);
			\draw[line width = 1pt](2,0)--(4,0);
			\draw[line width = 1pt](4,0)--(4,2);
			\node (r1) at (4.2,-0.2) {$r$};
			\draw[line width = 0.5pt](0,1)ellipse(0.5 and 1.5);
			\draw[line width = 1.5pt](2,1)ellipse(0.5 and 1.5);
			\draw[line width = 1.5pt](4,1)ellipse(0.6 and 1.6);
			\draw[line width = 1pt](2,0)--(4,0);\node (r1) at (3.1,0.2) {$e_7$};
			\node (r1) at (1,2.2) {$e_6$};
			\node (r1) at (2,-1) {$(b)$};
		\end{tikzpicture}
		\vskip 1cm
		\begin{tikzpicture}[scale=0.6]
			\filldraw(0,0)circle(2pt);
			\filldraw(0,2)circle(2pt);
			\filldraw(2,0)circle(2pt);
			\filldraw(2,2)circle(2pt);
			\filldraw(4,0)circle(2pt);
			\filldraw(4,2)circle(2pt);
			\draw[line width = 1pt](0,0)--(0,2);
			\draw[line width = 1pt](0,2)--(2,2);
			\draw[line width = 1pt](2,2)--(2,0);
			\draw[line width = 1pt](2,0)--(4,0);
			\draw[line width = 1pt](4,0)--(4,2);
			\node (r1) at (4.2,-0.2) {$r$};
			\draw[line width = 0.5pt](0,1)ellipse(0.5 and 1.5);
			\draw[line width = 0.5pt](2,0)circle(10pt);
			\draw[line width = 0.5pt](2,2)circle(10pt);
			\draw[line width = 1.5pt](4,1)ellipse(0.6 and 1.6);
			\draw[line width = 1pt](2,0)--(4,0);\node (r1) at (3.1,0.2) {$e_7$};
			\node (r1) at (1,2.2) {$e_6$};
			\node (r1) at (2.3,1) {$e_4$};
			\node (r1) at (2,-1) {$(c)$};
		\end{tikzpicture}
		\hskip 1cm
		\begin{tikzpicture}[scale=0.6]
			\filldraw(0,0)circle(2pt);
			\filldraw(0,2)circle(2pt);
			\filldraw(2,0)circle(2pt);
			\filldraw(2,2)circle(2pt);
			\filldraw(4,0)circle(2pt);
			\filldraw(4,2)circle(2pt);
			\draw[line width = 1pt,dashed](0,0)--(0,2);
			\draw[line width = 1pt](0,2)--(2,2);
			\draw[line width = 1pt](2,2)--(2,0);
			\draw[line width = 1pt](2,0)--(4,0);
			\draw[line width = 1pt](4,0)--(4,2);
			\node (r1) at (4.2,-0.2) {$r$};
			\draw[line width = 1.5pt,dashed](0,0)circle(10pt);
			\draw[line width = 0.5pt](0,2)circle(10pt);
			\draw[line width = 0.5pt](2,0)circle(10pt);
			\draw[line width = 0.5pt](2,2)circle(10pt);
			\draw[line width = 1.5pt](4,1)ellipse(0.6 and 1.6);
			\draw[line width = 1pt](2,0)--(4,0);\node (r1) at (3.1,0.2) {$e_7$};
			\node (r1) at (1,2.2) {$e_6$};
			\node (r1) at (2.3,1) {$e_4$};
			\node (r1) at (-0.3,1) {$e_2$};
			\node (r1) at (1,-1) {$(d)$};
		\end{tikzpicture}
		\vskip 0.5cm
		
		\begin{tikzpicture}[scale=0.6]
			\filldraw(0,2)circle(2pt);
			\filldraw(2,0)circle(2pt);
			\filldraw(2,2)circle(2pt);
			\filldraw(4,0)circle(2pt);
			\filldraw(4,2)circle(2pt);
			\draw[line width = 1pt](0,2)--(2,2);
			\draw[line width = 1pt](2,2)--(2,0);
			\draw[line width = 1pt](2,0)--(4,0);
			\draw[line width = 1pt](4,0)--(4,2);
			\node (r1) at (4.15,-0.15) {\small$r$};
			
			\draw[line width = 0.5pt](0,2)circle(10pt);
			\draw[line width = 0.5pt](2,0)circle(10pt);
			\draw[line width = 0.5pt](2,2)circle(10pt);
			\draw[line width = 1.5pt](4,0)circle(10pt);
			\draw[line width = 0.5pt](4,2)circle(10pt);
			\draw[line width = 1pt](2,0)--(4,0);\node (r1) at (3.1,0.2) {$e_7$};
			\node (r1) at (1,2.2) {$e_6$};
			\node (r1) at (4.3,1) {$e_1$};
			\node (r1) at (2.3,1) {$e_4$};
			\node (r1) at (1,-1) {$(e)$};
		\end{tikzpicture}
		\hskip 1cm
		\begin{tikzpicture}[scale=0.6]
			\draw(0,1)[line width=1.5pt]circle(10pt)node[right=10pt]{\scriptsize inactive node-set};
			\draw(0,0)circle(10pt)node[right=10pt]{\scriptsize active node-set};
			\draw[line width=1.5pt,dashed](0,-1)circle(10pt)node[right=10pt]{\scriptsize deleted node-set};
			\node (r1) at (1,-2) {$(f)$};
			
		\end{tikzpicture}
		
	\end{center}
	\caption{\rev{Reverse-prune process corresponding to Fig.~\ref{fig1230-1}. Edges are inspected in reverse insertion order; only inactive unrooted $e$-leaf components are removed.}}\label{fig4}
\end{figure}

\rev{At a high level, initially, each node is assigned to a potential value that is associated with the parameter $p$ and its penalty value. Then, during the growth phase, all {\em active} node sets increase their corresponding dual variables by consuming their potentials, until an edge or a node becomes tight. A tight edge merges two current node sets. A node being tight means its residual potential is exhausted, further growth charged to that node is frozen; the current node set is deactivated only when its total residual potential becomes zero, or when it contains a depot. The reverse-prune phase subsequently removes inactive unrooted pieces that were attached as leaves. Figures~\ref{fig1230-1} and~\ref{fig4} provide a running example of these events.}

{\bf Parameterized-Growth-Phase.} Let $p\geq 0$ be a parameter and define an {\em initial potential assignment} $\gamma^{(0)}$ as follows:
\begin{align}\label{eq0519-1}
	\gamma^{(0)}_v=\left\{\begin{array}{ll}
		p+\pi_v, \ \mbox{if $v\in P$,} \\
		0, \ \mbox{otherwise}
	\end{array}
	\right.
\end{align}
For a potential assignment $\{\gamma_v\}_{v\in V}$ and an edge weight function $\{w_e\}_{e\in E}$, a set of values $\{y_{v,S}\}_{v\in S\subseteq V\setminus R}$ are constructed to satisfy the following two constraints:
\begin{align}
	& 2\sum_{S\subseteq V:v\in S}y_{v,S}\leq \gamma_v, \ \forall v\in V,\label{eq0430-1}\\
	& \sum_{S\subseteq V:e\in\delta(S)}\sum_{v:v\in S}y_{v,S}\leq w_e, \ \forall e\in E,\label{eq0430-2}
\end{align}

An inequality of the form \eqref{eq0430-1} is called a
$v${\em-constraint}, and an inequality of the form
\eqref{eq0430-2} is called an $e${\em-constraint}.
Node $v$ (resp. edge $e$) is said to be {\em tight}
if equality holds in its corresponding constraint.

The outline of the growth phase is as follows: increase
the dual variables until some constraint becomes tight;
select an edge if an $e$-constraint becomes tight, or
deactivate a node-set if its total residual potential
becomes zero. The process terminates when all node-sets
are inactive. The details are described in Algorithm
\ref{algo1}, and the terminologies used in the algorithm
are explained in the following.

The construction of $\{y_{v,S}\}_{v\in S\subseteq V}$
is accompanied by the growth of a spanning forest $F$.
In the algorithm, $\mathcal C$ records the connected
components of $F$, while $\mathcal L$ records all
connected components that have appeared in $\mathcal C$
during the execution. For simplicity, we also use $F$
to denote its edge set, and use $S\in\mathcal C$ or
$S\in\mathcal L$ to refer to both a connected component
and its node set.

Initially, $F=\emptyset$,
$\mathcal L=\mathcal C=\{\{v\}:v\in V\}$, and
$y_{v,S}=0$ for every pair $(v,S)$ with $v\in S$.
Note that there are exponentially many dual variables
$y_{v,S}$. In our algorithm, only those variables with
$S\in\mathcal L$ may have positive values, while all
other variables are implicitly kept at zero. This
ensures that the algorithm runs in polynomial time.
In the following, whenever we refer to a node-set $S$,
it is understood that $S\in\mathcal L$. Accordingly,
only the variables $y_{v,\{v\}}$ need to be explicitly
initialized to zero.

Initially, the potential $\gamma_v$ of node $v$ is
given by \eqref{eq0519-1}. During the algorithm,
increasing $y_{v,S}$ decreases $\gamma_v$ by twice
the corresponding increment. The {\em residual
	potential} of $v$ determines how much its associated
dual variables can be increased in the future.
For a node-set $S$, its potential is defined as
\[
\gamma_S=\sum_{v\in S}\gamma_v.
\]
A node-set $S$ is said to be {\em tight} if
$\gamma_S=0$. A node-set $S$ is {\em active}
(indicated by $\lambda_S=1$) if it has positive
potential and contains no root. An active node-set
is {\em deactivated} (indicated by
$\lambda_S\gets 0$) when its potential becomes zero.

\rev{An edge $e=uv$ is called {\em eligible} if its
endpoints belong to two distinct current components
$S_u,S_v\in\mathcal C$ and
$\lambda_{S_u}+\lambda_{S_v}>0$.
Only eligible edges are considered when determining
the next edge-tightening event.

In each iteration, all active node-sets
	$S\in\mathcal C$ grow simultaneously according to
	the {\em proportional-sharing growth rule}.
	Specifically, within each active node-set $S$, the
	increment of each dual variable $y_{v,S}$ is
	proportional to the current residual potential
	$\gamma_v$ of its corresponding vertex. More
	precisely, let
	$\gamma_S=\sum_{u\in S}\gamma_u$.
	During a growth phase of length $\varepsilon$, we set
	\[
	\Delta y_{v,S}
	=\frac{\gamma_v}{\gamma_S}\varepsilon,
	\qquad v\in S,
	\]
	where the residual potentials in the right-hand side
	are evaluated at the beginning of the growth phase.
	Thus, vertices with larger residual potentials receive
	larger increments, while vertices with zero residual
	potential receive no increment. Since each residual
	potential decreases by twice its corresponding dual
	increment, we have
	\[
	\gamma_v^{\mathrm{new}}
	=\gamma_v\left(1-\frac{2\varepsilon}{\gamma_S}\right).
	\]
	Consequently, all positive residual potentials in
	the same node-set decrease at the same relative rate
	and become zero simultaneously. In particular,
	\[
	\sum_{v\in S}\Delta y_{v,S}=\varepsilon,
	\qquad
	\gamma_S^{\mathrm{new}}=\gamma_S-2\varepsilon.
	\]
	Hence, the time required for an active node-set $S$
	to become tight is $\gamma_S/2$.
	
	With these terminologies in mind, at the beginning
	of the algorithm, every regular node (i.e., a node
	in $V\setminus R$) forms an active node-set with
	potential $\gamma_v^{(0)}$, while every root forms
	an inactive node-set with potential $0$ (see
	Line~2 of Algorithm~\ref{algo1}). The parameters
	$d_v$, $\varepsilon_1$ and $\varepsilon_2$ are used
	to determine the first tight constraint. Specifically,
	$\varepsilon_1$ is the time until an eligible edge
	constraint becomes tight, whereas
	\[
	\varepsilon_2=
	\min_{S\in\mathcal C:\lambda_S=1}
	\frac{\gamma_S}{2}
	=
	\min_{S\in\mathcal C:\lambda_S=1}
	\frac{1}{2}\sum_{v\in S}\gamma_v
	\]
	is the time until an active node-set becomes tight.
	Let $S^*$ be a node-set attaining this minimum.
	Therefore, $\varepsilon=\min\{\varepsilon_1,
	\varepsilon_2\}$ is the growth duration in one phase.
	
	If $\varepsilon=\varepsilon_1$, an $e$-constraint
	becomes tight first, namely the $e^*$-constraint,
	where $e^*$ is the eligible edge determined in
	Line~\ref{line0521-1} of the algorithm. The edge
	$e^*$ is then added to $F$, merging $S_{u^*}$ and
	$S_{v^*}$ into a larger component $S$. Accordingly,
	$\mathcal C$ and $\mathcal L$ are updated (see
	Line~\ref{eq0520-3}).
	
	If $\varepsilon=\varepsilon_2<\varepsilon_1$, the
	total residual potential of $S^*$ becomes zero.
	Consequently, all $v$-constraints for $v\in S^*$
	become tight simultaneously, and $S^*$ is
	deactivated. There is no need to explicitly freeze
	the corresponding dual variables: once
	$\gamma_v=0$, no dual variable indexed by $v$
	can be increased in any subsequent growth phase.
	
	When $\varepsilon_1=\varepsilon_2$, the edge event
	is processed first, as specified in the algorithm.}

\begin{algorithm}[htpb]
	\caption{{\bf Growth-Phase $(N,p)$}}
	\hspace*{0.02in}\raggedright{\bf Input:} A network $N=(V,R,E,w)$ and a parameter $p$.
	
	\hspace*{0.02in}\raggedright{\bf Output:} A set $F$ of edges and a set $\mathcal C$ of node-sets.
	
	\begin{algorithmic}[1]
		\STATE $\gamma_v\gets \gamma_v^{(0)}$ $(\forall v\in V)$, where $\gamma_v^{(0)}$ is defined in \eqref{eq0519-1}; \label{line0530-2}
		\STATE $F\leftarrow\emptyset$, $\mathcal C\leftarrow\{\{v\}:v\in V\}$, $\mathcal L\leftarrow\mathcal C$,\\
		$\forall v\in V$, $y_{v,\{v\}}\leftarrow 0$, $d_v\leftarrow 0$;\\
		$\lambda_{\{v\}}\gets 1$ for $v\in V\setminus R$ and $\lambda_{\{v\}}\leftarrow 0$ for $v\in R$;
		\WHILE {$\exists$ active node-set in $\mathcal C$}
		\STATE $\varepsilon_1\leftarrow
		\min_{\substack{e=uv,\ u\in S_u\in\mathcal C,\ v\in S_v\in\mathcal C,\ S_u\neq S_v\\
				\lambda_{S_u}+\lambda_{S_v}>0}}
		\left\{\frac{w_e-d_u-d_v}{\lambda_{S_u}+\lambda_{S_v}}\right\}$;\\
		$e^*=u^*v^*\leftarrow\arg\min\varepsilon_1$; \label{line0521-1}
		
		\STATE $\varepsilon_2\leftarrow
		\min_{S\in\mathcal C:\lambda_S=1}
		\left\{\frac{1}{2}\sum_{v\in S}\gamma_v\right\}$;\\
		$S^*\leftarrow\arg\min\varepsilon_2$; \label{eq0520-2}
		
		\STATE $\varepsilon\leftarrow\min\{\varepsilon_1,\varepsilon_2\}$;
		
		\FOR{each $S\in\mathcal C$ with $\lambda_S=1$}
		\STATE $\gamma_S\leftarrow\sum_{v\in S}\gamma_v$;
		\FOR{each $v\in S$}
		\STATE $d_v\leftarrow d_v+\varepsilon$;
		\STATE $y_{v,S}\leftarrow y_{v,S}
		+\dfrac{\gamma_v}{\gamma_S}\varepsilon$;
		\STATE $\gamma_v\leftarrow\gamma_v
		-2\dfrac{\gamma_v}{\gamma_S}\varepsilon$;
		\label{line0520-1}
		\ENDFOR
		\ENDFOR
		
		\IF{$\varepsilon_1\leq\varepsilon_2$}
		\STATE $F\leftarrow F+e^*$,
		$S\leftarrow S_{u^*}+S_{v^*}$,\\
		$\mathcal C\gets\mathcal C-\{S_{u^*},S_{v^*}\}+S$,
		$\mathcal L\gets\mathcal L+S$,\\
		$\lambda_S\leftarrow 1$ if $R\cap S=\emptyset$ and
		$\lambda_S\leftarrow 0$ otherwise; \label{eq0520-3}
		\ELSE
		\STATE $\lambda_{S^*}\leftarrow 0$; \label{line0528-1}
		\ENDIF
		\ENDWHILE
		\RETURN $F,\mathcal L$.
	\end{algorithmic}
	\label{algo1}
\end{algorithm}

{\bf Reverse-Prune-Phase.} In this part, we delete some edges and some nodes from forest $F$ obtained by Algorithm \ref{algo1}. This step is to guarantee a desired theoretical bound for the approximation ratio. The deletion rule is as follows.

For an edge $e\in F$, let $F_e\subseteq F$ be the sub-forest immediately before $e$ is added and let $\mathcal C_e\subseteq\mathcal L$ be the connected components of $F_e$. \rev{A component $C_e\in\mathcal C_e$ is called an $e$-leaf component if $e$ is the unique edge of $F_e\cup\{e\}$ with exactly one endpoint in $C_e$; equivalently, after contracting every component of $F_e$, the supernode corresponding to $C_e$ has degree one after $e$ is inserted.} If $e$ cuts an inactive unrooted $e$-leaf component, then the following conditions hold:
\begin{itemize}
	\item[(a)]$C_e$ does not contain any root;
	\item[(b)]$C_e$ is an $e$-leaf component as defined above;
	\item[(c)]$C_e$ is inactive,
\end{itemize}
then $C_e$, together with $e$, is deleted from $F$. The deletion is executed by considering edges of $F$ in reverse order of their additions into $F$. Details are in Algorithm \ref{algo2}. 

An example of constructing a subtree $T_r$ of $F$ is shown in Fig.~\ref{fig1230-1}, in which $r$ is a root, blackened circles are inactive node-sets, light circles indicate active node-sets, and the indices indicate the temporal order of events: $\{e_1,S_2,e_3,e_4,S_5,e_6,e_7\}$. That is, edge $e_1$ becomes tight first and is added into $F$. Note that $e_1$ links a node to a root, so the rightmost circle indicates a new inactive component. Then node set $S_2$ becomes tight and is deactivated. After that, edge $e_3$ becomes tight and is added, etc.

The reverse-deletion on $T_r$ is shown in Fig.~\ref{fig4}. The first edge considered is $e_7$. Although it cuts an inactive leaf component, the node-set contains a root, so $e_7$ is kept. Then consider edge $e_6$. The leaf component cut by $e_6$ is active, so $e_6$ is kept. Because $e_4$ does not cut any leaf component, $e_4$ is kept. Because $e_3$ cuts an inactive leaf component $S_2$ not containing any root, so both $e_3$ and $S_2$ are removed. Finally, for edge $e_1$, since both node-sets incident with $e_1$ are active, so $e_1$ is intact.

\begin{algorithm}[htpb]
	\caption {{\bf Reverse-Prune-Phase} $(F,\mathcal{L})$}
	\hspace*{0.02in}\raggedright{\bf Input:} Edge set $F$ and node-set collection $\mathcal{L}$ that are computed by Algorithm \ref{algo1}.
	
	\hspace*{0.02in}\raggedright{\bf Output:} An edge subset $F'\subseteq F$.
	
	\begin{algorithmic}[1]
		\STATE $F'\leftarrow F$
		\FOR{edges $e\in F'$ in reserve order of their additions into forest $F$ }
		\IF{$e$ cuts an inactive unrooted leaf-component $C_e\in\mathcal C_e$}
		\STATE $F'\leftarrow F'-C_e-e$
		\ENDIF
		\ENDFOR
		\RETURN $F'$
	\end{algorithmic}\label{algo2}
\end{algorithm}

{\bf The Main Algorithm.} The complete parameterized-primal-dual algorithm is presented in Algorithm~\ref{algo3}.

\begin{algorithm}[h]
	\caption {Parameterized-Primal-Dual ({\bf PPD}$(N,p)$)}
	\hspace*{0.02in}\raggedright{\bf Input:} A rooted network $N=(V,R,E,w)$ and a real number $p\geq 0$.
	
	\hspace*{0.02in}\raggedright{\bf Output:} A forest $\mathcal{F}$.
	
	\begin{algorithmic}[1]
		\STATE $F,\mathcal{L}\leftarrow$ {\bf Growth-Phase}$(N,p)$
		\STATE $\mathcal{F}\leftarrow$ {\bf Reverse-Prune-Phase}$(F,\mathcal{L})$
		\RETURN $\mathcal{F}$
	\end{algorithmic}\label{algo3}
\end{algorithm}

\begin{lemma}\label{lem1130-1}
	If the forest $\mathcal{F}$ computed by {\bf PPD}$(N,0)$ spans at least $k$ PoIs, then by short-cutting each rooted tree of $\mathcal{F}$ into a cycle, the resulting cycle set $\mathcal{C}$ is a 2-approximation for $k$-PenMDMTSP.
\end{lemma}

The proof of the lemma is placed in Appendix~\ref{sec-appendix}. In the following, we focus on the case where the forest $\mathcal{F}$ computed by {\bf PPD}$(N,0)$ spans less than $k$ PoIs.

\subsection{Construct a feasible solution}\label{subsec-002}
\rev{
\paragraph{Finding a threshold parameter} The first step is to find a threshold parameter $\hat p$ satisfying Lemma~\ref{lem0627-1}. Our approach follows the parametric threshold idea of \cite{garg2005saving,paul2020budgeted,pedrosa2022}, which identifies a critical parameter by comparing the solutions for parameter values on either side of the threshold. The main challenge in our setting is that multiple rooted components may evolve simultaneously, making the interactions between edge-tightening and node-set deactivation events considerably more involved.
	
	To establish the existence of $\hat p$, we consider two extreme values. When $p=0$, the resulting forest spans fewer than $k$ PoIs. At the other extreme, let $p_{\max}=2w(E)=2\sum_{e\in E}w_e$. Summing the edge constraints shows that no PoI can exhaust its residual potential before being connected to a rooted component, so the resulting pruned forest spans all $|P|$ PoIs. We then rigorously establish the key perturbation property by comparing the executions of ${\bf PPD}(N,p^-)$ and ${\bf PPD}(N,p^+)$ as $p^-,p^+\to\hat p$, carefully accounting for all possible simultaneous events. This extends the existing threshold analysis to our multi-root setting and establishes Lemma~\ref{lem0627-1}. The complete proof and a polynomial-time search procedure for $\hat p$ are provided in Appendix~\ref{app-threshold}.
}

{\color{blue}
\begin{lemma}\label{lem0627-1}
{\rm
	Under the proportional-sharing growth rule,
	a threshold value $\hat p$ can be found in polynomial
	time such that, for
	$\hat p^\pm=\hat p\pm\delta$ and arbitrarily
	small $\delta>0$, the outputs
	$\mathcal F^\pm=\textbf{PPD}(N,\hat p^\pm)$ satisfy
	\begin{enumerate}
		\item[$(\romannumeral1)$]
		$|P(\mathcal F^+)|\geq k>|P(\mathcal F^-)|$;
		
		\item[$(\romannumeral2)$]
		the collections of active components in the two
		growth runs differ only over intervals of total
		length $o(1)$, and
		\[
		|y^+_{v,S}-y^-_{v,S}|=o(1),
		\qquad \forall S\subseteq V,\ v\in S,
		\]
		as $\delta\to0^+$.
		
	\end{enumerate}
	A dual variable indexed by a set absent from one run
	is understood to be zero in that run.}

\end{lemma}
Its proof is provided in Appendix~\ref{app-threshold}.
}

{\color{blue}

\begin{coro}\label{cor:critical-tie-structures}
	{\rm 
	Consider 
	{\bf PPD}$(N,\hat p^-)$ and
	{\bf PPD}$(N,\hat p^+)$ in
	Lemma~\ref{lem0627-1}. Any difference between
	their growth histories that can affect the
	pruned forests $\mathcal F^-$ and $\mathcal F^+$
	can be traced to a
	local tie-breaking changes at $\hat p$:
	\begin{enumerate}

		\item[\emph{(ED)}]
		\emph{Edge--deactivation.}
		An eligible edge $e$ incident to an unrooted
		active component $X$ becomes tight simultaneously
		with $\pi_X$ reaching zero. By the monotonicity
		of the two candidate event times in $\alpha$,
		the edge is processed before $X$ deactivates in
		{\bf PPD}$(N,\hat p^-)$, whereas $X$ deactivates
		first in {\bf PPD}$(N,\hat p^+)$. Thus, $e$
		belongs to the growth forest on the $-$ side;
		on the $+$ side it may be processed later or
		remain unselected. The resulting differences
		in inactive labels and attachment histories
		may lead to different Reverse-Prune outcomes.

		\item[\emph{(EE-I)}]
		\emph{Two edges between the same pair of components.}
		Distinct edges $e$ and $f$ become tight simultaneously
		and join the same two current components. Without
		loss of generality, $e$ is processed first in
		{\bf PPD}$(N,\hat p^+)$ and $f$ first in
		{\bf PPD}$(N,\hat p^-)$. The resulting merged
		vertex set is identical, but the selected growth
		edge, and possibly the edges retained after
		Reverse-Prune, may differ.
		
		\item[\emph{(EE-II)}]
		\emph{Two edges involving different pairs of
			components.}
		Distinct eligible edges $e$ and $f$ become tight
		simultaneously but do not join the same pair of
		current components. Without loss of generality,
		{\bf PPD}$(N,\hat p^+)$ processes $e$ first,
		whereas {\bf PPD}$(N,\hat p^-)$ processes $f$
		first. The second edge may remain eligible and
		subsequently be processed, or become ineligible
		after the first merge. In particular, competing
		attachments to two distinct rooted components
		may change the root assignments. These choices
		may lead to different growth forests and
		Reverse-Prune outcomes.
		
	\end{enumerate}
	Two simultaneous deactivation events commute and
	hence do not constitute an additional source of
	differences. The three cases describe possible
	sources of structural differences; a listed tie
	need not change the pruned forest, and multiple
	local ties may contribute to
	$\mathcal F^-\ne\mathcal F^+$.
}
\end{coro}

%
}

\begin{figure}[htpb]
	\centering
	\resizebox{0.40\textwidth}{!}{%
		\tikzset{
	rootcomp/.style={
		circle,draw=black,line width=0.9pt,
		fill=white,minimum size=0.92cm,inner sep=0pt
	},
	activecomp/.style={
		circle,draw=black,line width=0.9pt,
		fill=white,minimum size=0.78cm,inner sep=0pt
	},
	inactiveset/.style={
		circle,draw=black,line width=0.9pt,
		fill=white,pattern=north east lines,
		pattern color=black,
		minimum size=0.74cm,inner sep=0pt
	},
	criticalset/.style={
		inactiveset,dashed,line width=1.1pt
	},
	forestedge/.style={
		draw=black,line width=0.9pt
	},
	tieedge/.style={
		draw=black,line width=1.0pt,densely dashed
	},
	edgelabel/.style={
		font=\small,fill=white,inner sep=1pt
	},
	overlabel/.style={
		font=\scriptsize,fill=white,inner sep=0.8pt
	},
	setlabel/.style={
		font=\small,inner sep=1pt
	},
	paneltitle/.style={
		font=\bfseries\small
	},
	rootlabel/.style={
		font=\small
	},
	rootgroup/.style={
		draw=red!80!black,line width=1.15pt
	},
	grouplabel/.style={
		font=\small,text=red!80!black,inner sep=1pt
	}
}

\begin{tikzpicture}[x=1cm,y=1cm]
	
	
	\node[rootcomp] (edrone) at (1.25,8.35) {};
	\fill (1.10,8.43) circle (1.1pt);
	\node[rootlabel] at (1.35,8.43) {$r_1$};
	\node[grouplabel] at (1.00,9.16) {$S_{r_1}$};
	
	\node[inactiveset] (edsone) at (3.20,8.35) {};
	\node[setlabel,above=1pt] at (edsone.north) {$S_1$};
	
	\node[inactiveset] (edst) at (6.20,8.35) {};
	\node[setlabel,above=1pt] at (edst.north) {$S_t$};
	
	\node[criticalset] (edx) at (9.45,8.35) {};
	\node[setlabel,above=1pt] at (edx.north) {$S_l=X$};
	
	\draw[forestedge]
	(edrone.east) --
	node[edgelabel,above] {$e_1$}
	(edsone.west);
	
	\draw[forestedge]
	(edsone.east) -- (4.12,8.35);
	
	\node at (4.67,8.35) {$\cdots$};
	
	\draw[forestedge]
	(5.18,8.35) --
	node[edgelabel,above] {$e_t$}
	(edst.west);
	
	\draw[forestedge]
	(edst.east) -- (7.18,8.35);
	
	\node at (7.73,8.35) {$\cdots$};
	
	\draw[tieedge]
	(8.24,8.35) --
	node[edgelabel,above] {$e=e_l$}
	(edx.west);
	
	
	\node[rootcomp] (edrtwo) at (2.10,6.95) {};
	\fill (1.95,7.03) circle (1.1pt);
	\node[rootlabel] at (2.20,7.03) {$r_2$};
	
	\node[grouplabel,anchor=east]
	at (1.59,6.94) {$S_{r_2}$};
	
	\node[rootcomp] (edrthree) at (4.25,6.95) {};
	\fill (4.10,7.03) circle (1.1pt);
	\node[rootlabel] at (4.35,7.03) {$r_3$};
	
	\node[grouplabel,anchor=west]
	at (4.85,6.94) {$S_{r_3}$};
	
	\node[paneltitle] at (5.00,6.09) {(a) ED};

	
	\begin{scope}[yshift=-0.75cm]
		
		
		\node[rootcomp] (eerone) at (1.55,3.45) {};
		\fill (1.40,3.53) circle (1.1pt);
		\node[rootlabel] at (1.65,3.53) {$r_1$};
		
		\node[inactiveset] (eesone) at (1.55,4.78) {};
		\node[setlabel,left=2pt]
		at (eesone.west) {$S_1$};
		
		\node[inactiveset] (eestwo) at (1.55,6.05) {};
		\node[setlabel,left=2pt]
		at (eestwo.west) {$S_2$};
		
		\draw[forestedge]
		(eerone.north) -- (eesone.south);
		
		\draw[forestedge]
		(eesone.north) -- (eestwo.south);
		
		
		\node[activecomp] (eec) at (6.90,3.45) {};
		\node[setlabel,below=2pt]
		at (eec.south) {$C$};
		
		\node[inactiveset] (eesell) at (6.90,4.78) {};
		\node[setlabel,right=2pt]
		at (eesell.east) {$S_l$};
		
		\node[inactiveset] (eest) at (6.90,6.05) {};
		\node[setlabel,right=2pt]
		at (eest.east) {$S_t$};
		
		
		\draw[forestedge]
		(eec.north) --
		node[
		overlabel,
		midway,
		right=6pt
		] {}
		(eesell.south);
		
		\draw[forestedge]
		(eesell.north) -- (eest.south);
		
		
		\draw[tieedge]
		(eerone.east) --
		node[edgelabel,above] {$f$}
		(eec.west);
		
		\draw[tieedge]
		(eestwo.east) --
		node[edgelabel,above] {$e$}
		(eest.west);
		
		
		\draw[rootgroup]
		(4.22,3.45)
		ellipse [
		x radius=3.43cm,
		y radius=0.85cm
		];
		
		\node[grouplabel]
		at (4.22,2.35) {$S_{r_1}$};
		
		
		\node[rootcomp] (eertwo) at (9.60,5.45) {};
		\fill (9.45,5.53) circle (1.1pt);
		\node[rootlabel] at (9.70,5.53) {$r_2$};
		
		\node[grouplabel]
		at (9.60,6.19) {$S_{r_2}$};
		
		\node[rootcomp] (eerthree) at (9.60,3.50) {};
		\fill (9.45,3.58) circle (1.1pt);
		\node[rootlabel] at (9.70,3.58) {$r_3$};
		
		\node[grouplabel]
		at (9.60,2.78) {$S_{r_3}$};
		
	\end{scope}
	
	\node[paneltitle]
	at (5.00,0.99) {(b) EE-I};

	
	\begin{scope}[yshift=-1.50cm]
		
		
		\node[rootcomp] (rleft) at (1.55,1.45) {};
		\fill (1.40,1.53) circle (1.1pt);
		\node[rootlabel] at (1.65,1.53) {$r_1$};
		
		\node[grouplabel,anchor=west]
		at (2.14,1.76) {$S_{r_1}$};
		
		\node[inactiveset] (sone) at (1.55,0.25) {};
		\node[setlabel,left=2pt]
		at (sone.west) {$S_1$};
		
		\node[inactiveset] (st) at (1.55,-0.95) {};
		\node[setlabel,left=2pt]
		at (st.west) {$S_t$};
		
		\draw[forestedge]
		(rleft.south) -- (sone.north);
		
		\draw[forestedge]
		(sone.south) -- (st.north);
		
		
		\node[inactiveset] (sl) at (3.45,-0.95) {};
		\node[setlabel,above=1pt]
		at (sl.north) {$S_l$};
		
		\draw[forestedge]
		(st.east) -- (sl.west);
		
		
		\node[rootcomp] (rright) at (6.75,1.45) {};
		\fill (6.60,1.53) circle (1.1pt);
		\node[rootlabel] at (6.85,1.53) {$r_2$};
		
		\node[inactiveset] (sright) at (6.75,0.25) {};
		\node[setlabel,right=3pt]
		at (sright.east) {$I$};
		
		\draw[forestedge]
		(rright.south) -- (sright.north);
		
		
		\node[activecomp] (cshared) at (5.10,-0.95) {};
		\node[setlabel,below=2pt]
		at (cshared.south) {$C$};
		
		
		\draw[tieedge]
		(sl.east) --
		node[
		edgelabel,
		midway,
		above=3pt
		] {$e$}
		node[
		overlabel,
		midway,
		below=6pt
		] {}
		(cshared.west);
		
		
		\draw[tieedge]
		(sright.south west) --
		node[
		edgelabel,
		above,
		sloped
		] {$f$}
		(cshared.north east);
		
		
		\draw[rootgroup]
		(4.77,-1.61)
		.. controls (4.20,-1.43)
		and (4.20,-0.43) .. (4.82,-0.15)
		.. controls (5.70,0.25)
		and (5.92,0.49) .. (6.03,1.43)
		.. controls (6.16,2.31)
		and (7.48,2.30) .. (7.59,1.46)
		.. controls (7.76,0.40)
		and (7.66,-0.99) .. (6.95,-1.46)
		.. controls (6.42,-1.85)
		and (5.35,-1.80) .. cycle;
		
		\node[grouplabel,anchor=west]
		at (7.87,-0.92) {$S_{r_2}$};
		
		
		\node[rootcomp] (rother) at (9.55,1.45) {};
		\fill (9.40,1.53) circle (1.1pt);
		\node[rootlabel] at (9.65,1.53) {$r_3$};
		
		\node[grouplabel]
		at (9.53,0.74) {$S_{r_3}$};
		
	\end{scope}
	
	\node[paneltitle]
	at (5.00,-3.86) {(c) EE-II};

	
	\draw[forestedge]
	(0.25,-4.71) -- (0.80,-4.71);
	
	\node[anchor=west,font=\footnotesize]
	at (0.90,-4.71) {selected forest edge};
	
	\draw[tieedge]
	(4.35,-4.71) -- (4.90,-4.71);
	
	\node[anchor=west,font=\footnotesize]
	at (5.00,-4.71) {tied tight edge};
	
	\node[inactiveset,minimum size=0.42cm]
	at (8.15,-4.71) {};
	
	\node[anchor=west,font=\footnotesize]
	at (8.48,-4.71) {inactive set};
	
	\node[rootcomp,minimum size=0.42cm]
	at (3.65,-5.33) {};
	
	\fill (3.60,-5.31) circle (0.6pt);
	
	\node[anchor=west,font=\footnotesize]
	at (3.98,-5.33) {rooted component};
	
	\node[activecomp,minimum size=0.42cm]
	at (7.35,-5.33) {};
	
	\node[anchor=west,font=\footnotesize]
	at (7.68,-5.33) {rootless component};
	
\end{tikzpicture}%
	}
	\caption{\color{blue}Schematic illustrations of the three tie-event types relevant to
		constructing a feasible rooted forest: (a) edge--deactivation (ED),
		(b) two tied edges joining the same pair of components (EE-I), and
		(c) two tied edges involving different pairs of components (EE-II).
		Hatched circles represent inactive sets; unshaded circles with a marked
		root represent rooted components, and unshaded circles without a marked
		root represent rootless components. Solid edges are selected forest edges,
		whereas dashed edges (resp. cycles) are tied tight edges (resp. components).}
	\label{fig:three-critical-ties}
\end{figure}
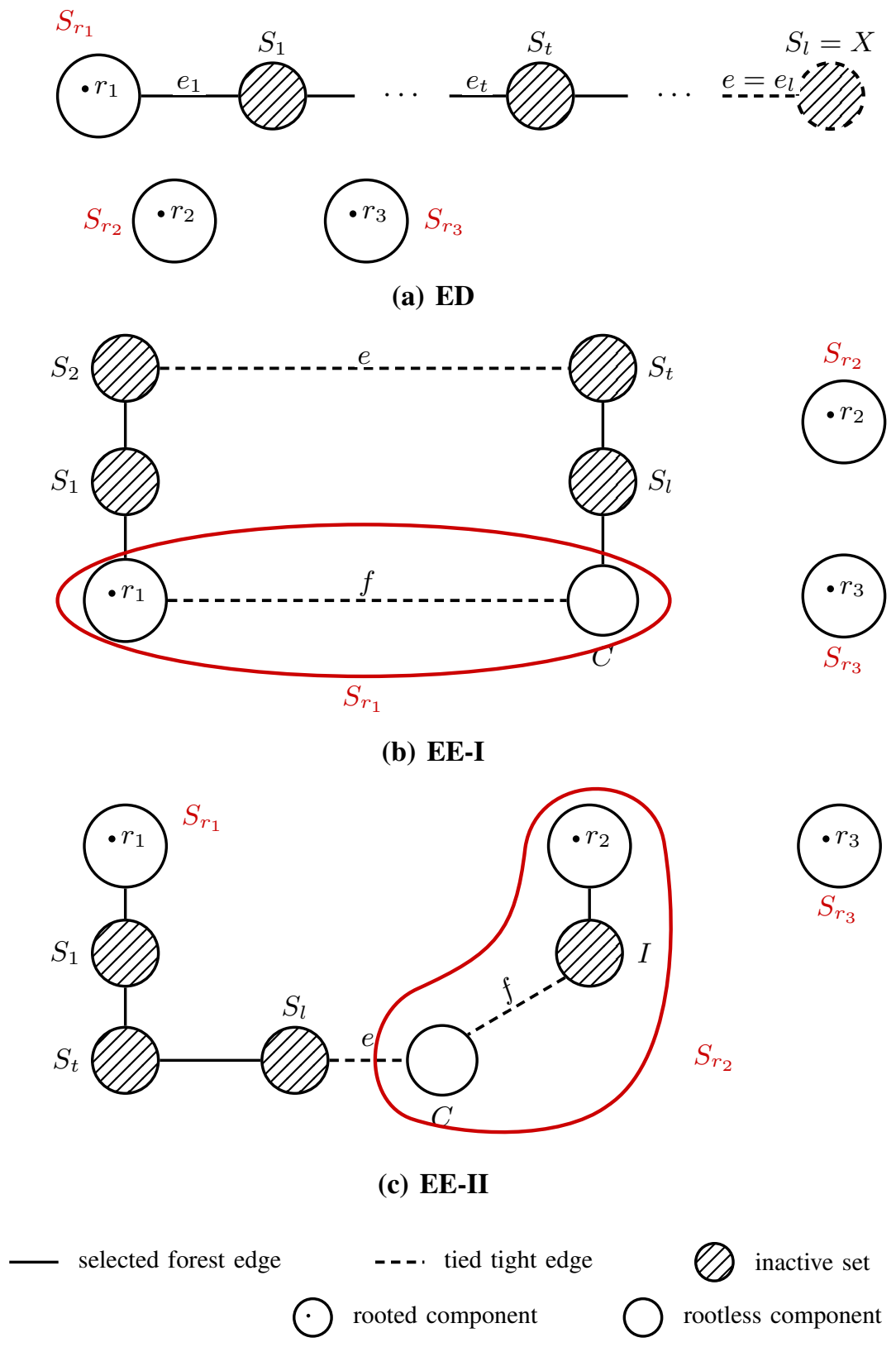

\paragraph{Constructing forest \bm{$\hat{\mathcal F}$}} Next, we show how to construct the final forest $\hat{\mathcal{F}}$ spanning exactly $k$ PoIs using $\mathcal{F^-}$ and $\mathcal{F^+}$. Let $k'=k-|P(\mathcal{F^-})|$. By Lemma \ref{lem0627-1} $(\romannumeral1)$, forest $\mathcal{F^+}$ spans at least $k'$ PoIs and $\mathcal{F^-}$ spans fewer than $k'$ PoIs. The details are stated below, and the readers may refer to Fig. \ref{fig:three-critical-ties} for an illustration. 
The construction of $\hat{\mathcal F}$ is based on the structural relation between $\mathcal{F^+}$ and $\mathcal{F^-}$ described in Corollary~\ref{cor:critical-tie-structures}. Starting from $\mathcal{F^-}$, iteratively add $S_1,S_2,\ldots$ until some index $t$, such that $\mathcal{F}^{(t-1)}=\mathcal{F^-}+S_1+\cdots + S_{t-1}$ has fewer than $k'$ PoIs and $\mathcal{F}^{(t)}=\mathcal{F}^{(t-1)}+S_t$ contains at least $k'$ PoIs. If $\mathcal{F}^{(t)}$ has exactly $k'$ PoIs, then we are done. Otherwise, a subtree $X_t\subset S_t$ has to be added into $\mathcal{F}^{(t-1)}$ in order to result in exactly $k'$ nodes. This is done by a sub-procedure {\bf Pick}$(S_t,v_t,k'-|P(\mathcal{F}^{(t-1)})|)$ described in Algorithm \ref{algopick}, where $v_t$ is the node in $S_t$ that is linked to $S_{t-1}$. 

\rev{Figure~\ref{fig:three-critical-ties} illustrates the three local tie-event structures
identified in Corollary~\ref{cor:critical-tie-structures}. Figure~\ref{fig:three-critical-ties} (a) represents an edge($e_l$)--deactivation($S_l=X$) tie-event, where $\mathcal{F^-}=S_{r_1}\cup S_{r_2}\cup S_{r_3}$  ($S_{r_i}$ denotes the component containing root $r_i$ after {\bf PPD}$(N,\hat\alpha^-)$) and  $\mathcal{F^+}=\mathcal{F^-}\cup S_1\cup \ldots\cup S_l$, where $\{S_1,\ldots,S_l\}$ is a chain of inactive components pruned in {\bf PPD}$(G,\hat\alpha^-)$. Figure~\ref{fig:three-critical-ties} (b) represents an edge($e$)--edge($f$) tie-event between a same component, where $\mathcal{F^-}=S_{r_1}\cup S_{r_2}\cup S_{r_3}$ and  $\mathcal{F^+}=\mathcal{F^-}+S_1+\ldots+S_l$. In Figure~\ref{fig:three-critical-ties} (c), an edge($e$)--edge($f$) tie-event involving different pairs of components, $\mathcal{F^-}=S_{r_1}\cup S_{r_2}\cup S_{r_3}$ while $\mathcal{F^+}=\{S_{r_1}+S_1+\ldots+S_l+C\}\cup \{S_{r_2}-C-I\}\cup S_{r_3}$.

\begin{rmk}
	We clarify the notation used here. The symbol $\cup$
	denotes the union of several connected components,
	whereas $A+B$ denotes the graph obtained by adding
	the component $B$ to $A$, together with an edge
	connecting $A$ and $B$. The same notation convention is adopted throughout the remainder of the paper.
\end{rmk}
}

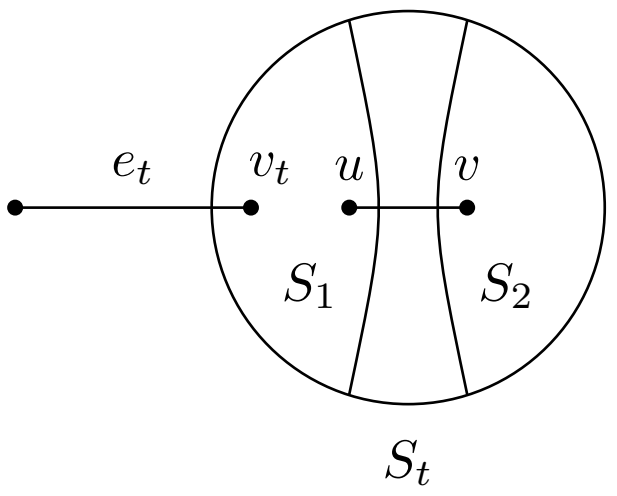
\begin{figure}[htpb]
	
	\begin{center}
		\begin{tikzpicture}[scale=1.3]
			\draw[line width = 0.5pt](0,0)circle(1);
			\draw[line width = 0.5pt](-2,0)--(-0.8,0);
			\filldraw(-2,0)circle(1pt);
			\filldraw(-0.8,0)circle(1pt);
			\node (r1) at (-1.4,0.2) {$e_t$};
			\node (r1) at (-0.7,0.2) {$v_t$};
			\node (r1) at (0,-1.3) {$S_t$};
			\draw[line width = 0.5pt](0.3,0.95)..controls(0.1,0)..(0.3,-0.95);
			\draw[line width = 0.5pt](-0.3,0.95)..controls(-0.1,0)..(-0.3,-0.95);
			\draw[line width = 0.5pt](-0.3,0)--(0.3,0);
			\filldraw(-0.3,0)circle(1pt);
			\filldraw(0.3,0)circle(1pt);
			\node (r1) at (-0.3,0.2) {$u$};
			\node (r1) at (0.3,0.2) {$v$};
			\node (r1) at (-0.5,-0.4) {$S_1$};
			\node (r1) at (0.5,-0.4) {$S_2$};
		\end{tikzpicture}
	\end{center}
	\caption{{\bf Pick}$(S_t,v_t,k-|P(\mathcal{F}^{(t-1)})|)$}\label{fig:pick}
\end{figure}

\begin{algorithm}[htpb]
	\caption {{\bf Pick}($S,w,q$)}
	\hspace*{0.02in}\raggedright{\bf Input:} node set $S$, node $w\in S$ and an integer $0<q\leq |S|$.
	
	\hspace*{0.02in}\raggedright{\bf Output:} subtree $X\subseteq S$ with $w\in X$ and $|X|=q$.
	
	\begin{algorithmic}[1]
		\STATE Let $S_1,S_2\subset S$ be the two node-sets that are merged to form $S$ in the growth phase and let $uv$ be the edge to merge $S_1$ and $S_2$, with $u,w\in S_1$ and $v\in S_2$;
		\IF{$|S_1|=q$}
		\STATE $X\gets S_1$;
		\ELSIF{$|S_1|>q$}
		\STATE $X\gets$ {\bf Pick}($S_1,w,q$);
		\ELSE
		\STATE $X\gets S_1+${\bf Pick}($S_2,v,q-|S_1|$);
		\ENDIF
		\RETURN $X$
	\end{algorithmic}\label{algopick}
\end{algorithm}

\rev{The recursive {\bf Pick} procedure is well-defined because the family $\mathcal L$ is laminar.
\begin{lemma}\label{lem-laminar}
The collection $\mathcal L$ generated by the growth phase is laminar. Moreover, every non-singleton $S\in\mathcal L$ has a unique pair of children $S_1,S_2\in\mathcal L$ corresponding to the merge that created $S$.
\end{lemma}
\begin{proof}
Initially $\mathcal L$ consists of pairwise-disjoint singletons. At every merge, two disjoint current node sets $A$ and $B$ are replaced by $A\cup B$. Every previously created set is either contained in one of $A,B$, disjoint from both, or contains the current node sets in which it lies; hence adding $A\cup B$ preserves laminarity. The merge event that first creates a non-singleton set is unique, which gives its two children.
\end{proof}
}

\paragraph{The complete algorithm} Then short-cut each tree of $\hat{\mathcal F}$ into a cycle to obtain the final solution. The complete algorithm is given in Algorithm~\ref{algo4}.

\begin{algorithm}[htpb]
	\caption {Approximation Algorithm for $k$-PenMDMTSP}
	\hspace*{0.02in}\raggedright{\bf Input:} A network $N=(V,R,E,w)$, effective penalties $\pi$ on $P=V\setminus R$, and an integer $1\leq k\leq |P|$.
	
	\hspace*{0.02in}\raggedright{\bf Output:} A cycle set $\hat{\mathcal{C}}$ serving at least $k$ PoIs.
	
	\begin{algorithmic}[1]
		
		\STATE $\mathcal{F}\leftarrow$ {\bf PPD}($N,0$);
		\IF{$|P(\mathcal{F})|\geq k$}
		\STATE $\hat{\mathcal{C}}\gets$ short-cut each tree of $\mathcal{F}$ into a cycle\label{line0128-1}
		\ELSE
		\STATE Compute threshold value $\hat{p}$ by Lemma \ref{lem0627-1};
		\STATE $\mathcal{F}^-\leftarrow$ {\bf PPD}($N,\hat{p}^-$), $\mathcal{F}^+\leftarrow$ {\bf PPD}($N,\hat{p}^+$);
		\STATE $\mathcal{F}^{(t-1)}\gets \mathcal{F^-}+S_1+\ldots S_{t-1}$, $k_t\leftarrow k-|P(\mathcal{F}^{t-1})|$;
		\STATE Construct a subtree $X_t\subset S_t$ with exactly $k_t$ PoIs using Algorithm \ref{algopick};
		\STATE $\hat{\mathcal{F}}\gets \mathcal{F}^{(t-1)}+ X_t$ \label{line0125-1}
		\STATE $\hat{\mathcal{C}}\gets$ short-cut each tree of $\hat{\mathcal{F}}$ into a cycle.
		\ENDIF
		
		\RETURN $\hat{\mathcal{C}}$
	\end{algorithmic}\label{algo4}
\end{algorithm}

\subsection{Performance analysis}\label{sec240722}

\paragraph{Constructing a feasible potential assignment} To analyze the performance of the above algorithm, we need a feasible potential assignment constructed as follows. A function $\gamma^*\colon V\mapsto \mathbb{R}$ is a {\em feasible potential assignment} if there exist values $\{y_{v,S}\}_{v\in V,S\subseteq V}$ satisfying the following two constraints:
\begin{align}
	& 2\sum_{S\subseteq V:v\in S}y_{v,S}=\gamma^*_v, \ \forall v\in V,\label{eq0209-1}\\
	& \sum_{S\subseteq V:e\in\delta(S)}\sum_{v:v\in S}y_{v,S}\leq w_e, \ \forall e\in E.\label{eq0209-2}
\end{align}
Compare these two conditions with \eqref{eq0430-1} and \eqref{eq0430-2}, the only difference is ``$\leq$'' in \eqref{eq0430-1} and ``$=$'' in \eqref{eq0209-1}. Note that the variables $\{y_{v,S}\}$ computed by Algorithm \ref{algo1} always satisfy constraint \eqref{eq0209-2}. But for the initial potential function $\gamma^{(0)}$ defined in \eqref{eq0519-1}, constraint \eqref{eq0209-1} might be violated. In the following, we analyze in which case constraint \eqref{eq0209-1} is violated, and then modify the initial potential assignment $\gamma^{(0)}$ into a feasible potential assignment $\gamma^*$.

At the end of Algorithm \ref{algo1}, every node-set in $\mathcal{C}$ is inactive. Note that a node set $S$ is inactive in two cases: either its residual potential is reduced to zero (see line \ref{line0528-1}) or it contains a root (see line \ref{eq0520-3}). In the first case, every $v\in S$ has its residual potential reduced to zero, and thus
$$
2\sum_{S\subseteq V:v\in S}y_{v,S}= \gamma_v^{(0)},
$$
satisfying constraint \eqref{eq0209-1}. So, it is the second case that may lead to violation of \eqref{eq0209-1}. Denote by $\gamma^{(r)}_v$ the residual potential of node $v$ at the end of Algorithm \ref{algo1}. Define
\begin{equation}\label{eq1211-1}
	\gamma^*_v=\gamma^{(0)}_v-\gamma^{(r)}_v, \ \forall v\in V.
\end{equation}

Then, at the end of Algorithm \ref{algo1}, every node $v\in V$ satisfies \eqref{eq0209-1},
and thus $\gamma^*$ is a feasible potential assignment.

Note that replacing initial potential assignment $\gamma^{(0)}$ by $\gamma^*$ in line \ref{line0530-2} of Algorithm \ref{algo1}, the output $F$ and $\mathcal L$ are the same, while constraints \eqref{eq0209-1} and \eqref{eq0209-2} are satisfied.

Based on $\gamma^*$, we could derive a lower bound for the optimal value of the $k$-PenMDMTSP instance.

\paragraph{A lower bound of \bm{$opt$}}
Let $opt_k, opt_{lp}$ and $opt_{d}$ be the optimal value of $k$-PenMDMTSP, program \eqref{lp-2} and and its dual program \eqref{dual-1}, respectively. By duality theory,
$$
opt_d\leq opt_{lp}\leq opt_k.
$$
Based on the variables $\{y_{v,S}\}_{v\in S\subseteq V}$ computed by Algorithm \ref{algo1} using feasible potential assignment $\gamma^*$, a feasible solution to \eqref{dual-1} can be constructed as follows.

Let $\alpha=\hat p$ (so $\alpha\geq 0$) and $\beta_v=\alpha-\gamma^*_v+\pi_v$ for $v\in P$. By the definition of $\gamma^*_v$ in~\eqref{eq1211-1}, we have $\gamma^*_v\leq \gamma_v^{(0)}=\hat{p}+\pi_v$ and thus $\beta_v\geq 0\ (\forall v\in P)$. By \eqref{eq0209-2} and observing all dual $\{y_{v,S}: v\in S, S\cap R\neq \emptyset\}$ has value zero, variables $\alpha$ and $\{\beta_v\}$ constructed in this manner satisfy all constraints in the dual program \eqref{dual-1}, whose objective value is
	\begin{align*}
		obj(\alpha,\beta)&= \alpha k-\sum_{v\in P}\beta_v+\pi(P)\\
		&= \hat pk-\sum_{v\in P}(\hat p-\gamma^*_v+\pi_v)+\pi(P)\\
		&= \sum_{v\in P}\gamma^*_{v}-\hat p(|P|-k).
	\end{align*}

Because \eqref{dual-1} is a maximization LP, so
\begin{equation}\label{eq221-1}
	obj(\alpha,\beta) \leq opt_d\leq opt_k.
\end{equation}

\paragraph{2-approximation analysis} \rev{Let $y_{v,S}^{\pm}(\delta)$ denote the dual variable
associated with $v\in S\subseteq V$ in
$\textbf{PPD}(N,\hat p\pm\delta)$, where a variable
indexed by a set absent from a run is defined to be zero.
By Lemma~3 $(ii)$, the dual variables in the two runs differ
by $o(1)$ as $\delta\to0^+$. Since each dual variable
admits one-sided limits at $\hat p$, we define
\[
y_{v,S}:=
\lim_{\delta\to0^+}y_{v,S}^{-}(\delta)
=
\lim_{\delta\to0^+}y_{v,S}^{+}(\delta).
\]
Refer to $y_{v,S}$ as the limiting dual variable
at the threshold $\hat\alpha$.}

In the following, we shall use $v\sim G$ (resp. $v\not\sim G$) to denote that node $v$ is spanned (resp. not spanned) by graph $G$. \rev{For a set $S$ and a node set $U$, define the aggregate dual quantities $y_S:=\sum_{v\in S}y_{v,S}$ and $y_{S|U}:=\sum_{v\in S\cap U}y_{v,S}$. These definitions will be used throughout the following proof.} 

\begin{lemma}\label{lem0326-2}
	$w(\hat{\mathcal{C}})\leq 2\sum_{v\sim\hat{\mathcal{C}}}\hat{\gamma}^*_v$.
\end{lemma}

\begin{proof}
	
	\medskip
	\noindent\textit{\color{blue}\bf Part I. Dual representation of the route cost and reduction to a key inequality.}
	
	By Lemma~\ref{lem0627-1}~$(\romannumeral3)$,
	$y_{v,S}^-=y_{v,S}^+$ for any $v\in S\subseteq V$.
	Denote
	\[
	y_{v,S}=y_{v,S}^-=y_{v,S}^+.
	\]
	Because each edge selected into $\hat{\mathcal F}$
	(computed by Algorithm~\ref{algo4} at Line~\ref{line0125-1})
	is tight, we have
	\begin{align}
		w(\hat{\mathcal F})
		&=\sum_{e\in\hat{\mathcal F}}w_e \nonumber\\
		&=\sum_{e\in\hat{\mathcal F}}
		\sum_{S:e\in\delta(S)}
		\sum_{v:v\in S}y_{v,S} \label{eq0804-1}\\
		&=\sum_{e\in\hat{\mathcal F}}
		\sum_{S:e\in\delta(S)}y_S \nonumber\\
		&=\sum_{S:\delta(S)\cap\hat{\mathcal F}\neq\emptyset}
		|\hat{\mathcal F}\cap\delta(S)|\,y_S.
		\nonumber
	\end{align}
	
	On the other hand, by condition~\eqref{eq0209-1},
	\begin{align}
		\sum_{v\sim\hat{\mathcal C}}\hat{\gamma}^*_v
		&=
		\sum_{v\sim\hat{\mathcal F}}\hat{\gamma}^*_v
		\nonumber\\
		&=
		2\sum_{v\sim\hat{\mathcal F}}
		\sum_{S:v\in S}y_{v,S}
		\nonumber\\
		&=
		2\sum_{S:S\cap V(\hat{\mathcal F})\neq\emptyset}
		\sum_{v\in S\cap V(\hat{\mathcal F})}y_{v,S}
		\nonumber\\
		&=
		2\sum_{S:S\subseteq V(\hat{\mathcal F})}
		\sum_{v\in S\cap V(\hat{\mathcal F})}y_{v,S}
		\nonumber\\
		&\quad+
		2\sum_{\substack{
				S:S\cap V(\hat{\mathcal F})\neq\emptyset,\\
				S\nsubseteq V(\hat{\mathcal F})}}
		\sum_{v\in S\cap V(\hat{\mathcal F})}y_{v,S}
		\nonumber\\
		&=
		2\sum_{S:S\subseteq V(\hat{\mathcal F})}y_S
		+
		2\sum_{\substack{
				S:S\cap V(\hat{\mathcal F})\neq\emptyset,\\
				S\nsubseteq V(\hat{\mathcal F})}}
		y_{S|\hat{\mathcal F}}.
		\label{eq0804-2}
	\end{align}
	
	Since each tree of $\hat{\mathcal F}$ is doubled and
	short-cut to obtain $\hat{\mathcal C}$, we have
	\[
	w(\hat{\mathcal C})\leq 2w(\hat{\mathcal F}).
	\]
	Therefore, by comparing \eqref{eq0804-1} and
	\eqref{eq0804-2}, it suffices to prove
	\begin{align}\label{eq0326-3}
		&\sum_{S:\delta(S)\cap\hat{\mathcal F}\neq\emptyset}
		|\hat{\mathcal F}\cap\delta(S)|\,y_S \\
		&\leq
		2\sum_{S:S\subseteq V(\hat{\mathcal F})}y_S
		+
		2\sum_{\substack{
				S:S\cap V(\hat{\mathcal F})\neq\emptyset,\\
				S\nsubseteq V(\hat{\mathcal F})}}
		y_{S|\hat{\mathcal F}}.
		\nonumber
	\end{align}

	\medskip
	\noindent\textit{\color{blue}\bf Part II. Construction of the contraction graph and classification of key node sets.}
	
	For the analysis of \eqref{eq0326-3}, we construct a
	\emph{contraction graph} $H$ for each iteration of the
	growth phase.
	
	Let $\mathcal C^{(i)}$ be the collection of current node sets
	at the beginning of the $i$-th iteration of the while-loop
	that have a nonempty intersection with $\hat{\mathcal F}$.
	Contract every node set in $\mathcal C^{(i)}$ into a supernode.
	The graph $H$ consists of the edges of $\hat{\mathcal F}$
	between these supernodes; equivalently, its edges are those
	in
	\[
	\delta(C)\cap\hat{\mathcal F},
	\qquad C\in\mathcal C^{(i)}.
	\]
	In the following, we use $C$ to denote both a node set in
	$\mathcal C^{(i)}$ and the corresponding supernode in $H$.
	Let $deg_C$ denote the degree of $C$ in $H$.
	
	Partition $\mathcal C^{(i)}$ into the active and inactive
	subcollections
	\[
	\mathcal C_A
	\quad\mbox{and}\quad
	\mathcal C_I,
	\]
	respectively. Furthermore, define
	\[
	\widetilde{\mathcal C}
	=
	\left\{
	C\in\mathcal C^{(i)}:
	C\cap V(\hat{\mathcal F})\neq\emptyset,\
	C\nsubseteq V(\hat{\mathcal F})
	\right\}.
	\]
	
	We first observe that
	\[
	|\widetilde{\mathcal C}|\leq 1.
	\]
	Indeed, $\mathcal L$ is laminar and a component of
	$\mathcal C^{(i)}$ can be partially selected into
	$\hat{\mathcal F}$ only through procedure \textbf{Pick}.
	By the construction of \textbf{Pick}, only the last node set
	processed by \textbf{Pick} can be partially contained in
	$\hat{\mathcal F}$.
	
	Figure~\ref{fig730-1} illustrates the two possibilities.
	Here, $S_t$ is the last node set in the chain processed by
	\textbf{Pick} (see Fig.~\ref{fig:three-critical-ties}), and
	$\widetilde S$ is the last node set inside $S_t$ selected into
	$\hat{\mathcal F}$ (see Fig.~\ref{fig:pick}).
	In Fig.~\ref{fig730-1}(a), every component in
	$\mathcal C^{(i)}$ that intersects $\hat{\mathcal F}$ is
	completely contained in $\hat{\mathcal F}$, and hence
	$\widetilde{\mathcal C}=\emptyset$.
	In Fig.~\ref{fig730-1}(b), exactly one component is only
	partially contained in $\hat{\mathcal F}$.
	If such a component exists, we denote it by $\widetilde C$.
	
	\begin{figure}[htpb]
		\begin{center}
			\begin{tikzpicture}[scale=1]
				\draw[line width = 0.5pt](0,0)circle(1);
				\draw[line width=1.5pt](-0.3,0.95)arc(110:250:1);
				\draw[line width = 1.5pt](-1.5,0)--(-0.8,0);
				\draw[line width = 1.5pt](0.5,0.4)circle(8pt);
				\draw(0.5,-0.4)circle(8pt);
				\draw[line width = 0.5pt](0.5,0.15)--(0.5,-0.15);
				\filldraw(0.5,0.4)circle(1pt);
				\node at (0,-1.3) {$S_t$};
				\draw[line width = 0.5pt](0.3,0.95)..controls(0.1,0)..(0.3,-0.95);
				\draw[line width = 1.5pt](-0.3,0.95)..controls(-0.1,0)..(-0.3,-0.95);
				\draw[line width = 1.5pt](-0.3,0.4)--(0.3,0.4);
				\node at (0.6,0.3) {{\tiny $\widetilde S$}};
				\node at (0,-2) {$(a)$ $\widetilde{\mathcal C}=\emptyset$};
			\end{tikzpicture}
		\end{center}
		
		\hskip 0.05cm
		
		\begin{center}
			\begin{tikzpicture}[scale=1]
				\draw[line width = 0.5pt](0,0)circle(1);
				\draw[line width = 1.5pt](-1.5,0)--(-0.8,0);
				\draw(0.5,0.4)circle(8pt);
				\draw(0.5,-0.4)circle(8pt);
				\draw[line width = 0.5pt](0.5,0.15)--(0.5,-0.15);
				\filldraw(0.5,0.4)circle(1pt);
				\node at (0,-1.3) {$S_t$};
				\draw[line width = 1.5pt](0.3,0.95)..controls(0.1,0)..(0.3,-0.95);
				\draw[line width = 1.5pt](-0.3,0.95)..controls(-0.1,0)..(-0.3,-0.95);
				\draw[line width = 1.5pt](-0.3,0.4)--(0.3,0.4);
				\draw[line width=1.5pt](-0.3,0.95)arc(110:250:1);
				\draw[line width=1.5pt](0.3,-0.95)arc(290:430:1);
				\node at (0.6,0.3) {{\tiny $\widetilde S$}};
				\node at (1.2,-0.3) {$\widetilde C$};
				\node at (0,-2) {$(b)$ $|\widetilde{\mathcal C}|=1$};
			\end{tikzpicture}
		\end{center}
		
		\caption{Illustration of the two possible cases for
			$\widetilde{\mathcal C}$.}
		\label{fig730-1}
	\end{figure}
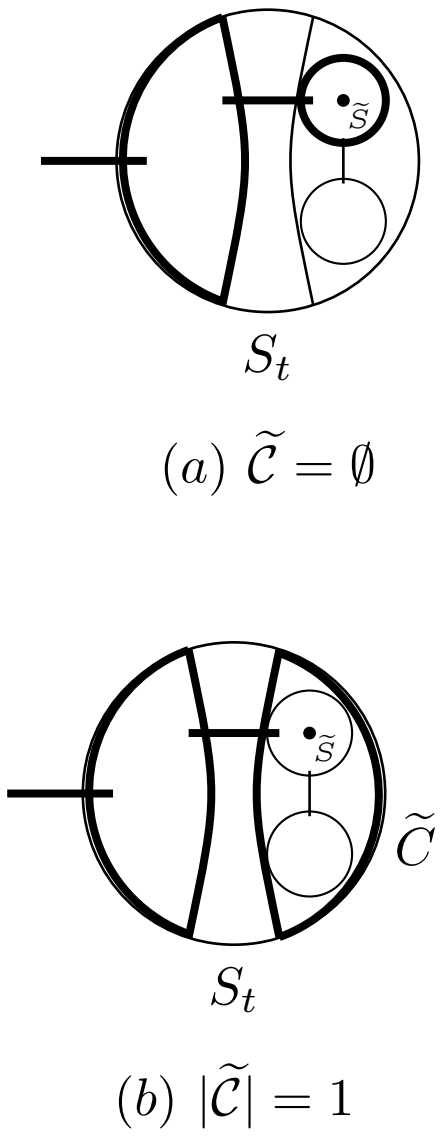
	
	We mainly consider the case in which
	$\widetilde{\mathcal C}=\{\widetilde C\}$.
	The case $\widetilde{\mathcal C}=\emptyset$ is simpler and
	will be considered at the end of the proof.
	
	The following structural observation will be used repeatedly:
	\begin{equation}\label{eq0731-6}
		\begin{array}{l}
			\mbox{every component of $\mathcal F^-$ contains at most one}\\
			\mbox{inactive node set of $\mathcal L$ that is a leaf component.}
		\end{array}
	\end{equation}
	Indeed, all such inactive unrooted leaf components are removed
	during the reverse-prune phase. Since every component of
	$\mathcal F^-$ contains exactly one root, at most one such
	inactive leaf component can remain in each rooted component.
	This proves observation~\eqref{eq0731-6}.

	\medskip
	\noindent\textit{\color{blue}\bf Part III. Induction over the growth-phase while-loop.}
	
	Denote by
	$\{y_{v,S}^{(i)}\}_{v\in S\subseteq V}$
	the dual variables at the end of the $i$-th iteration of the
	while-loop, and let
	\[
	y_S^{(i)}
	=
	\sum_{v:v\in S}y_{v,S}^{(i)}
	\]
	and
	\[
	y_{S|S'}^{(i)}
	=
	\sum_{v:v\in S\cap S'}y_{v,S}^{(i)}.
	\]
	
	We prove \eqref{eq0326-3} by induction on $i$.
	For $i=0$, it holds trivially because
	$y_{v,S}^{(0)}=0$
	for every $v\in S$.
	
	Assume that \eqref{eq0326-3} holds at the end of iteration
	$i-1$, i.e.,
	\begin{align}\label{eq0326-4}
		&\sum_{S:\delta(S)\cap\hat{\mathcal F}\neq\emptyset}
		|\hat{\mathcal F}\cap\delta(S)|
		y_S^{(i-1)}
		\\
		&\leq
		2\sum_{S:S\subseteq V(\hat{\mathcal F})}
		y_S^{(i-1)}+
		2\sum_{\substack{
				S:S\cap V(\hat{\mathcal F})\neq\emptyset,\\
				S\nsubseteq V(\hat{\mathcal F})}}
		y_{S|\hat{\mathcal F}}^{(i-1)}.
		\nonumber
	\end{align}
	It remains to prove that during the $i$-th iteration,
	\begin{align}\label{eq0326-5}
		&\mbox{the increase in the LHS of \eqref{eq0326-4}}\\
		&\mbox{is no greater than the increase in the RHS.}
		\nonumber
	\end{align}
	
	Suppose that during the $i$-th iteration every active
	component $C\in\mathcal C_A$ increases its dual value by
	$\varepsilon$.
	The increase in the LHS of \eqref{eq0326-4} is
	\begin{equation}\label{eq0731-1}
		\sum_{C\in\mathcal C_A}
		|\hat{\mathcal F}\cap\delta(C)|\varepsilon
		=
		\varepsilon
		\sum_{C\in\mathcal C_A}deg_C.
	\end{equation}
	
	The increase in the RHS depends on whether the unique
	partially intersecting component $\widetilde C$, if it exists,
	is active or inactive. We distinguish two cases.
	
	\medskip
	\noindent\textit{Case 1. $\widetilde C\in\mathcal C_I$.}
	
	In this case, every active component contributes
	$2\varepsilon$ to the increase in the RHS of
	\eqref{eq0326-4}.
	Hence, by \eqref{eq0731-1}, it suffices to prove
	\begin{align}\label{eq0326-7}
		\sum_{C\in\mathcal C_A}deg_C
		\leq
		2|\mathcal C_A|.
	\end{align}
	
	Since $H$ is a forest with $|R|$ connected components, the
	handshaking lemma yields
	\begin{align}\label{eq0326-8}
		\sum_{C\in\mathcal C^{(i)}}deg_C
		=
		2\bigl(|\mathcal C^{(i)}|-|R|\bigr).
	\end{align}
	
	Moreover, $\widetilde C$ has degree one in $H$.
	This follows from the fact that $\hat{\mathcal F}$ is obtained
	from $\mathcal F^-$ by adding a chain of node sets and the last
	one is contained in $\widetilde C$.
	
	By observation~\eqref{eq0731-6}, $H$ contains at most
	\[
	q\leq |R|+1
	\]
	inactive degree-one supernodes; only the component containing
	$\widetilde C$ can contribute one additional inactive
	degree-one supernode. Every other inactive supernode has
	degree at least two. Therefore,
	\begin{align*}
		\sum_{C\in\mathcal C^{(i)}}deg_C
		&=
		\sum_{C\in\mathcal C_A}deg_C
		+
		\sum_{C\in\mathcal C_I}deg_C\\
		&\geq
		\sum_{C\in\mathcal C_A}deg_C
		+
		q+2(|\mathcal C_I|-q)\\
		&=
		\sum_{C\in\mathcal C_A}deg_C
		+
		2(|\mathcal C^{(i)}|-|\mathcal C_A|)
		-q.
	\end{align*}
	Combining this with \eqref{eq0326-8} and
	$q\leq |R|+1$, we obtain
	\begin{align}\label{eq0801-1}
		2(|\mathcal C^{(i)}|-|R|)
		&\geq
		\sum_{C\in\mathcal C_A}deg_C
		+
		2(|\mathcal C^{(i)}|-|\mathcal C_A|)
		\nonumber\\
		&\quad-|R|-1.
	\end{align}
	Rearranging gives
	\[
	\sum_{C\in\mathcal C_A}deg_C
	\leq
	2|\mathcal C_A|-|R|+1
	\leq
	2|\mathcal C_A|.
	\]
	Thus \eqref{eq0326-7}, and hence
	\eqref{eq0326-5}, hold in Case~1.
	
	\medskip
	\noindent\textit{Case 2. $\widetilde C\in\mathcal C_A$.}

\rev{The difference from Case~1 is that $\widetilde C$ may
contribute less than $2\varepsilon$ to the increase in
the RHS of \eqref{eq0326-4}, possibly even zero.
Indeed, under the proportional-sharing rule of
Algorithm~\ref{algo1}, its contribution is
\[
2\sum_{v\in\widetilde C\cap V(\hat{\mathcal F})}
\Delta y_{v,\widetilde C}
=
2\varepsilon
\frac{
	\sum_{v\in\widetilde C\cap V(\hat{\mathcal F})}\gamma_v
}{
	\sum_{u\in\widetilde C}\gamma_u
},
\]
which may be zero if all vertices in
$\widetilde C\cap V(\hat{\mathcal F})$ have zero
residual potential.}

	Hence the increase in the RHS is at least
	\[
	2\varepsilon(|\mathcal C_A|-1),
	\]
	and it suffices to prove
	\begin{align}\label{eq0801-2}
		\sum_{C\in\mathcal C_A}deg_C
		\leq
		2(|\mathcal C_A|-1).
	\end{align}
	
	Let $q$ denote the number of inactive degree-one supernodes
	in $H$. Since $\widetilde C$ is active in this case, there is
	no additional inactive degree-one supernode arising from the
	partially intersecting component. Therefore,
	\[
	q\leq |R|.
	\]
	Using the same degree-counting argument as in Case~1 gives
	\[
	2(|\mathcal C^{(i)}|-|R|)
	\geq
	\sum_{C\in\mathcal C_A}deg_C
	+
	2(|\mathcal C^{(i)}|-|\mathcal C_A|)
	-|R|.
	\]
	Rearranging and using $|R|\geq2$, we obtain
	\[
	\sum_{C\in\mathcal C_A}deg_C
	\leq
	2|\mathcal C_A|-|R|
	\leq
	2(|\mathcal C_A|-1).
	\]
	Thus \eqref{eq0801-2}, and hence
	\eqref{eq0326-5}, hold in Case~2.
	
	Finally, when
	\[
	\widetilde{\mathcal C}=\emptyset,
	\]
	the same argument as in Case~1 applies.
	Therefore, in every iteration the increase in the LHS of
	\eqref{eq0326-4} is no greater than the increase in the RHS.
	By induction, inequality~\eqref{eq0326-3} holds.
	
	Combining \eqref{eq0326-3} with
	\eqref{eq0804-1}, \eqref{eq0804-2}, and
	$w(\hat{\mathcal C})\leq2w(\hat{\mathcal F})$ gives
	\[
	w(\hat{\mathcal C})
	\leq
	2\sum_{v\sim\hat{\mathcal C}}\hat{\gamma}^*_v.
	\]
	The lemma follows.
\end{proof}

\begin{lemma}\label{lem0326-1}
	$\pi(P\setminus P(\hat{\mathcal C}))\leq \sum_{v\in P,\,v\not\sim\hat{\mathcal{C}}}\hat{\gamma}^*_v-\hat{p}(|P|-k).$
\end{lemma}
\begin{proof}
	It should be observed that
	\begin{equation}\label{eq1022-1}
		\mbox{every PoI $v\in P$ with $v\not\sim\mathcal{F}^-$ has potential $\hat{\gamma}_v^*=\hat{p}+\pi_v$.}
	\end{equation}
	The reason is as follows. At the end of the growth-phase of {\bf PPD}($N,\hat{p}^-$), every node set in $\mathcal C$ is inactive. For a node set $S\in\mathcal C$ not containing root, it is deactivated because all nodes contained in $S$ have their potentials reduced to zeros. So, every PoI $v$ in such $S$ has potential $\hat{\gamma}_v^*=\hat{p}+\pi_v$. For the same reason, every PoI $v$ that is removed during the prune-phase of {\bf PPD}($N,\hat{p}^-$) has $\hat{\gamma}_v^*=\hat{p}+\pi_v$, because only nodes in an inactive unrooted set $S$ can be removed. This proves observation \eqref{eq1022-1}. 
	
	Because $\mathcal{F^-}\subseteq \hat{\mathcal F}$ and thus $P\setminus P(\hat{\mathcal F})\subseteq P\setminus P(\mathcal{F^-})$, every PoI $v\in P$ with $v\not\sim\hat{\mathcal{F}}$ also has potential $\hat{\gamma}_v^*=\hat{p}+\pi_v$.
	Combining this with the fact that $\hat{\mathcal{F}}$ serves exactly $k$ PoIs, we get
		\begin{align*}
			\pi(P\setminus P(\hat{\mathcal C}))&=\pi(P\setminus P(\hat{\mathcal F}))=\sum_{v\in P,\,v\not\sim\hat{\mathcal{F}}}(\hat{\gamma}^*_v-\hat{p})\\
			&=\sum_{v\in P,\,v\not\sim\hat{\mathcal{F}}}\hat{\gamma}^*_v-\hat{p}(|P|-k).
		\end{align*}
	So the lemma is proved.
\end{proof}

\begin{theorem}
	{\rm Algorithm~\ref{algo4} is a  $2$-approximation algorithm for the $k$-PenMDMTSP problem, which runs in time $O(n^2(m+n))$, where $n=|V|$ and $m=|E|$.}
\end{theorem}
\begin{proof}
	By Lemma~\ref{lem1130-1}, Lemma~\ref{lem0326-2}, Lemma~\ref{lem0326-1} together with equation \eqref{eq221-1}, 
		\begin{align*}
			&w(\hat{\mathcal{C}})+2\pi(P\setminus P(\hat{\mathcal{C}}))\\
			\leq& 2\sum_{v\sim\hat{\mathcal{C}}}\hat{\gamma}^*_v + 2\left(\sum_{v\in P,\,v\not\sim\hat{\mathcal{C}}}\hat{\gamma}^*_v-\hat{p}(|P|-k)\right)\\
			=&2\left(\sum_{v\in P}\gamma_v^*-\hat{p}(|P|-k)\right)\leq 2opt_k.
		\end{align*}
		Thus, the performance ratio is proved.

	\rev{For completeness, we give an explicit event count. The growth phase has at most $n-1$ merge events and at most $n-|R|$ deactivation events, hence $O(n)$ iterations. Scanning candidate edge and vertex events takes $O(m+n)$ time per iteration, so Growth-Phase runs in $O(n(m+n))$. Reverse-Prune processes at most $n-1$ selected edges; a direct implementation that checks the relevant component information in $O(m+n)$ time per edge is therefore $O(n(m+n))$. Thus one PPD call is $O(n(m+n))$. The threshold search in Appendix~\ref{app-threshold} extends a common tie-breaking prefix by at least one event at each call, and a growth execution contains $O(n)$ events; hence it invokes PPD $O(n)$ times. The total running time is consequently $O(n^2(m+n))$.}
\end{proof}

\section{\color{blue}Performance Evaluation}
\label{sec:experiments}

We compare Approx. with three baselines on NEO MDVRP benchmarks and a
campus-layout-based patrol simulation. We evaluate solution quality,
travel--penalty trade-offs, robustness to penalty settings, runtime,
and statistical significance. All algorithms are implemented in Python~3.11
and run on an Intel Core i5-1155G7 (2.50 GHz). Each comparison uses
matched instances and penalty settings.

\subsection{Experimental Setup and Baseline Algorithms}
\label{subsec:baseline}

No existing method directly addresses $k$-PenMDMTSP. We compare our
algorithm (Approx.) with three baselines.

\medskip
\noindent
\textbf{Greedy.}
For each $k'\in\{k,\ldots,|P|\}$, a nearest-neighbor
heuristic constructs $|R|$ depot-rooted cycles covering $k'$ distinct
PoIs; each route returns to its own depot.
Let $\mathcal{C}_{k'}$ denote the resulting set of depot-rooted cycles.
The algorithm returns
\[
k^*
=
\arg\min_{k'=k,\ldots,|P|}
\left\{
w(\mathcal{C}_{k'})
+
\pi(P\setminus P(\mathcal{C}_{k'}))
\right\}.
\]

\medskip
\noindent
\textbf{Randomized.}
For each $k'\in\{k,\ldots,|P|\}$, sample $k'$ distinct PoIs
uniformly and construct depot-rooted cycles using~\cite{rathinam2007}.
Return the candidate minimizing travel plus unserved-PoI penalty.

\medskip
\noindent
\textbf{Pedrosa--Rosado-based Steiner baseline
	($\mathcal A_{ST}$).}
We apply the 2-approximation algorithm of~\cite{pedrosa2022}
to the corresponding $k$-PenST instance, partition the resulting tree
into subtrees each containing one depot, and obtain cycles by doubling
and shortcutting.

We express $k$ as a percentage of $|P|$. For a solution
$\mathcal C$, we report travel cost, unserved-PoI penalty, and total
objective,
\[
w(\mathcal C),
\qquad
\pi(P\setminus P(\mathcal C)),
\qquad
w(\mathcal C)+\pi(P\setminus P(\mathcal C)),
\]
as well as served-PoI count and runtime. In randomized experiments,
all methods use matched instances and we report means and standard
deviations over repeated trials.

\subsection{Benchmark Instances}
\label{subsec:benchmark}

We use eight NEO MDVRP instances~\cite{neo}, each specifying PoIs,
depots, Euclidean distances, and customer demands $d_v$.

The penalty of PoI $v$ is
\[
\pi_v=\lambda q_v,
\]
where $q_v$ is a normalized risk or importance score and $\lambda>0$ is a
common scaling parameter.

We scale penalties by the average nearest-depot distance,
\[
\bar d_R
=
\frac{1}{|P|}
\sum_{v\in P}
\min_{r\in R} w(v,r),
\]
and set
\[
\lambda=c\,\bar d_R,
\]
where $c>0$ controls the travel--penalty trade-off.

The normalized scores satisfy
\[
\frac{1}{|P|}
\sum_{v\in P}q_v
=
1.
\]
Therefore,
\[
\frac{1}{|P|}
\sum_{v\in P}\pi_v
=
\lambda
=
c\,\bar d_R.
\]
Thus, the mean penalty is $c\bar d_R$ and is expressed on the same scale as the characteristic travel cost of the instance.
Unless otherwise stated,
\[
c=1.
\]
For sensitivity analysis, we use
\[
c\in\{0.5,1,2\}.
\]

\subsubsection{Overall Performance and Cost Decomposition}
\label{subsubsec:overall}

For demand-based penalties, customer demand proxies PoI importance:
\[
q_v^{\mathrm{dem}}
=
\frac{d_v}
{\frac{1}{|P|}\sum_{u\in P}d_u}.
\]

Table~\ref{tab:benchmark-costs} decomposes each algorithm's
objective into travel and penalty costs and reports coverage.

\begin{table*}[t]
\centering
\caption{Travel cost, unserved-PoI penalty, total objective, and served PoIs on the NEO MDVRP benchmarks (demand-based penalties, $c=1$). Random values are averages over 30 runs; other methods are deterministic.}
\label{tab:benchmark-costs}
\scriptsize
\setlength{\tabcolsep}{2.15pt}
\renewcommand{\arraystretch}{1.08}
\resizebox{\textwidth}{!}{%
\begin{tabular}{cc*{16}{r}}
\hline
\multirow{2}{*}{Instance} & \multirow{2}{*}{$k$} & \multicolumn{4}{c}{Approx.} & \multicolumn{4}{c}{Greedy} & \multicolumn{4}{c}{Random} & \multicolumn{4}{c}{$\mathcal A_{ST}$}\\
\cline{3-18}
 & & Travel & Penalty & Total & Served & Travel & Penalty & Total & Served & Travel & Penalty & Total & Served & Travel & Penalty & Total & Served\\
\hline
  $(p01,50,4)$ & 50\% & 473.36 & 55.56 & \textbf{528.91} & 43 & 378.36 & 163.03 & 541.39 & 38 & 511.93 & 46.81 & 558.75 & 45.6 & 599.78 & 18.03 & 617.82 & 48 \\
  $(p01,50,4)$ & 70\% & 473.36 & 55.56 & \textbf{528.91} & 43 & 378.36 & 163.03 & 541.39 & 38 & 532.26 & 27.41 & 559.68 & 47.3 & 599.78 & 18.03 & 617.82 & 48 \\
  $(p01,50,4)$ & 90\% & 496.58 & 40.99 & \textbf{537.56} & 45 & 526.09 & 20.04 & 546.13 & 48 & 551.19 & 13.75 & 564.94 & 48.6 & 599.78 & 18.03 & 617.82 & 48 \\
\hline
  $(p03,75,5)$ & 50\% & 594.29 & 51.01 & \textbf{645.30} & 68 & 459.12 & 211.99 & 671.11 & 56 & 659.26 & 17.69 & 676.95 & 73.4 & 638.66 & 75.05 & 713.72 & 66 \\
  $(p03,75,5)$ & 70\% & 594.29 & 51.01 & \textbf{645.30} & 68 & 459.12 & 211.99 & 671.11 & 56 & 663.91 & 15.57 & 679.48 & 73.6 & 638.66 & 75.05 & 713.72 & 66 \\
  $(p03,75,5)$ & 90\% & 594.29 & 51.01 & \textbf{645.30} & 68 & 622.89 & 90.10 & 712.98 & 68 & 655.17 & 22.19 & 677.37 & 72.9 & 668.01 & 51.74 & 719.75 & 68 \\
\hline
  $(pr01,48,4)$ & 50\% & 871.65 & 47.96 & \textbf{919.61} & 44 & 376.51 & 552.51 & 929.02 & 26 & 970.29 & 36.13 & 1006.42 & 46.3 & 892.01 & 52.76 & 944.77 & 44 \\
  $(pr01,48,4)$ & 70\% & 871.65 & 47.96 & \textbf{919.61} & 44 & 751.48 & 191.84 & 943.32 & 40 & 957.66 & 48.47 & 1006.13 & 45.7 & 892.01 & 52.76 & 944.77 & 44 \\
  $(pr01,48,4)$ & 90\% & 871.65 & 47.96 & \textbf{919.61} & 44 & 877.74 & 115.11 & 992.84 & 44 & 986.39 & 24.94 & 1011.33 & 46.9 & 892.01 & 52.76 & 944.77 & 44 \\
\hline
  $(pr02,96,4)$ & 50\% & 994.31 & 246.50 & 1240.81 & 80 & 887.60 & 345.93 & \textbf{1233.53} & 83 & 1347.92 & 4.21 & 1352.13 & 95.7 & 1089.77 & 266.60 & 1356.37 & 81 \\
  $(pr02,96,4)$ & 70\% & 994.31 & 246.50 & 1240.81 & 80 & 887.60 & 345.93 & \textbf{1233.53} & 83 & 1338.23 & 13.26 & 1351.49 & 95.1 & 1089.77 & 266.60 & 1356.37 & 81 \\
  $(pr02,96,4)$ & 90\% & 1094.76 & 178.14 & \textbf{1272.90} & 87 & 1126.72 & 153.29 & 1280.00 & 90 & 1342.59 & 7.73 & 1350.33 & 95.5 & 1228.38 & 184.57 & 1412.94 & 87 \\
\hline
  $(pr03,144,4)$ & 50\% & 1865.54 & 69.78 & 1935.32 & 135 & 1408.21 & 267.50 & \textbf{1675.71} & 128 & 1988.99 & 102.66 & 2091.65 & 139.3 & 2100.70 & 74.21 & 2174.90 & 136 \\
  $(pr03,144,4)$ & 70\% & 1865.54 & 69.78 & 1935.32 & 135 & 1408.21 & 267.50 & \textbf{1675.71} & 128 & 1994.05 & 95.45 & 2089.50 & 139.9 & 2100.70 & 74.21 & 2174.90 & 136 \\
  $(pr03,144,4)$ & 90\% & 1865.54 & 69.78 & 1935.32 & 135 & 1475.17 & 227.95 & \textbf{1703.13} & 130 & 2022.70 & 64.35 & 2087.05 & 141.1 & 2100.70 & 74.21 & 2174.90 & 136 \\
\hline
  $(pr04,192,4)$ & 50\% & 2039.63 & 122.15 & 2161.78 & 182 & 1956.02 & 161.41 & \textbf{2117.43} & 184 & 2246.15 & 18.54 & 2264.69 & 191.1 & 2203.99 & 134.37 & 2338.36 & 182 \\
  $(pr04,192,4)$ & 70\% & 2039.63 & 122.15 & 2161.78 & 182 & 1956.02 & 161.41 & \textbf{2117.43} & 184 & 2261.62 & 8.80 & 2270.42 & 191.5 & 2203.99 & 134.37 & 2338.36 & 182 \\
  $(pr04,192,4)$ & 90\% & 2039.63 & 122.15 & 2161.78 & 182 & 1956.02 & 161.41 & \textbf{2117.43} & 184 & 2257.50 & 11.92 & 2269.42 & 191.3 & 2203.99 & 134.37 & 2338.36 & 182 \\
\hline
  $(pr07,72,6)$ & 50\% & 1049.53 & 96.33 & \textbf{1145.86} & 64 & 706.36 & 483.44 & 1189.80 & 52 & 1202.42 & 128.86 & 1331.27 & 65.6 & 1071.69 & 121.66 & 1193.35 & 64 \\
  $(pr07,72,6)$ & 70\% & 1049.53 & 96.33 & \textbf{1145.86} & 64 & 706.36 & 483.44 & 1189.80 & 52 & 1254.90 & 93.12 & 1348.02 & 67.0 & 1071.69 & 121.66 & 1193.35 & 64 \\
  $(pr07,72,6)$ & 90\% & 1049.69 & 92.76 & \textbf{1142.45} & 65 & 1130.81 & 73.14 & 1203.95 & 69 & 1288.59 & 71.77 & 1360.36 & 68.2 & 1092.29 & 111.85 & 1204.15 & 65 \\
\hline
  $(pr08,144,6)$ & 50\% & 1703.35 & 114.32 & 1817.68 & 136 & 1514.69 & 162.27 & \textbf{1676.95} & 137 & 1886.82 & 52.68 & 1939.49 & 141.5 & 1973.05 & 115.61 & 2088.67 & 137 \\
  $(pr08,144,6)$ & 70\% & 1703.35 & 114.32 & 1817.68 & 136 & 1514.69 & 162.27 & \textbf{1676.95} & 137 & 1895.55 & 47.64 & 1943.19 & 141.8 & 1973.05 & 115.61 & 2088.67 & 137 \\
  $(pr08,144,6)$ & 90\% & 1703.35 & 114.32 & 1817.68 & 136 & 1514.69 & 162.27 & \textbf{1676.95} & 137 & 1896.42 & 40.20 & 1936.62 & 142.0 & 1973.05 & 115.61 & 2088.67 & 137 \\
\hline
\end{tabular}}\end{table*}

In the 24 demand-based configurations ($c=1$), Approx. attains the
lowest total cost 13 times, versus 11 for Greedy, although Greedy has
a slightly lower unnormalized mean total. Relative to Greedy, Approx.
incurs more travel in 19 configurations, less penalty in 21, and serves
more PoIs on average (94.4 versus 91.3). Random averages 30 runs per
configuration; the remaining methods are deterministic.

\textbf{Approx. achieves the lowest total cost in slightly
	more configurations than Greedy, primarily by visiting
	more PoIs at the expense of higher travel costs.
	In contrast, Greedy favors shorter routes and incurs
	higher unserved-PoI penalties.} 

\subsubsection{Runtime and Scalability}
\label{subsubsec:runtime}

\begin{figure*}[t]
\centering
\subfloat[Runtime versus the number of PoIs (demand-based, $c=1$); vertical axis is logarithmic.]{\includegraphics[width=0.48\textwidth]{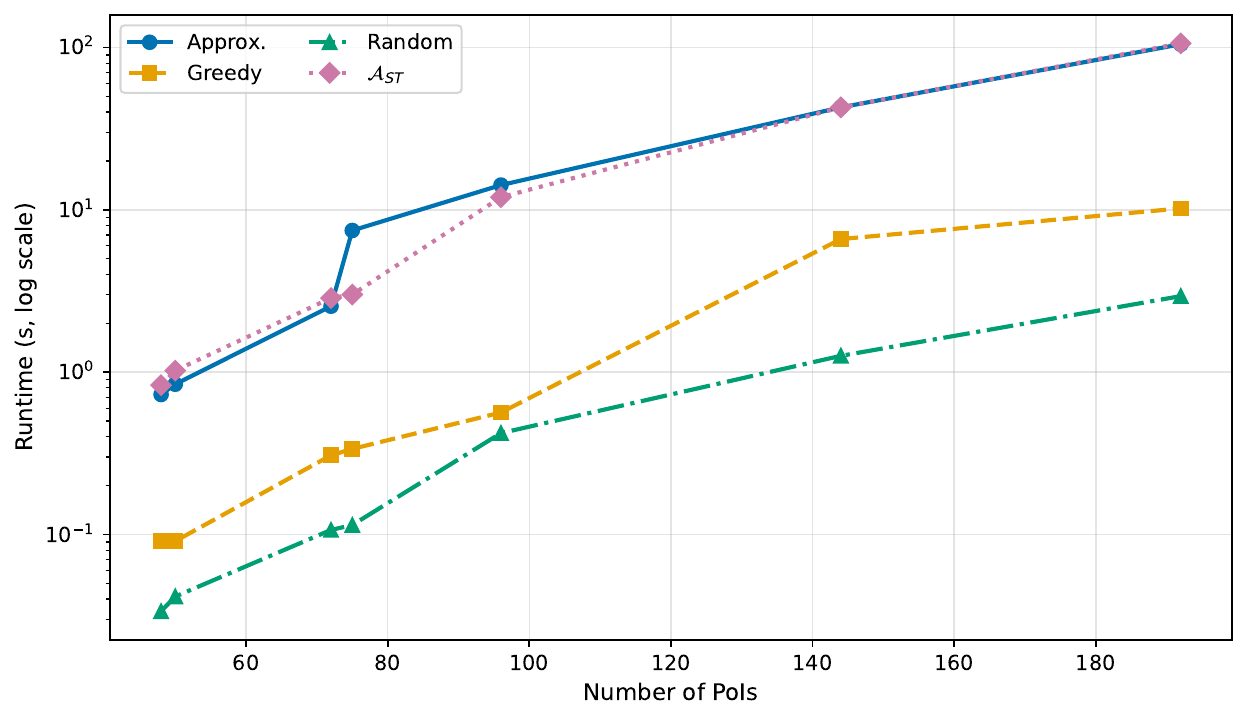}\label{fig:runtime-n}}
\hfill
\subfloat[Median runtime across eight benchmark instances for each $k$ (demand-based, $c=1$); vertical axis is logarithmic.]{\includegraphics[width=0.48\textwidth]{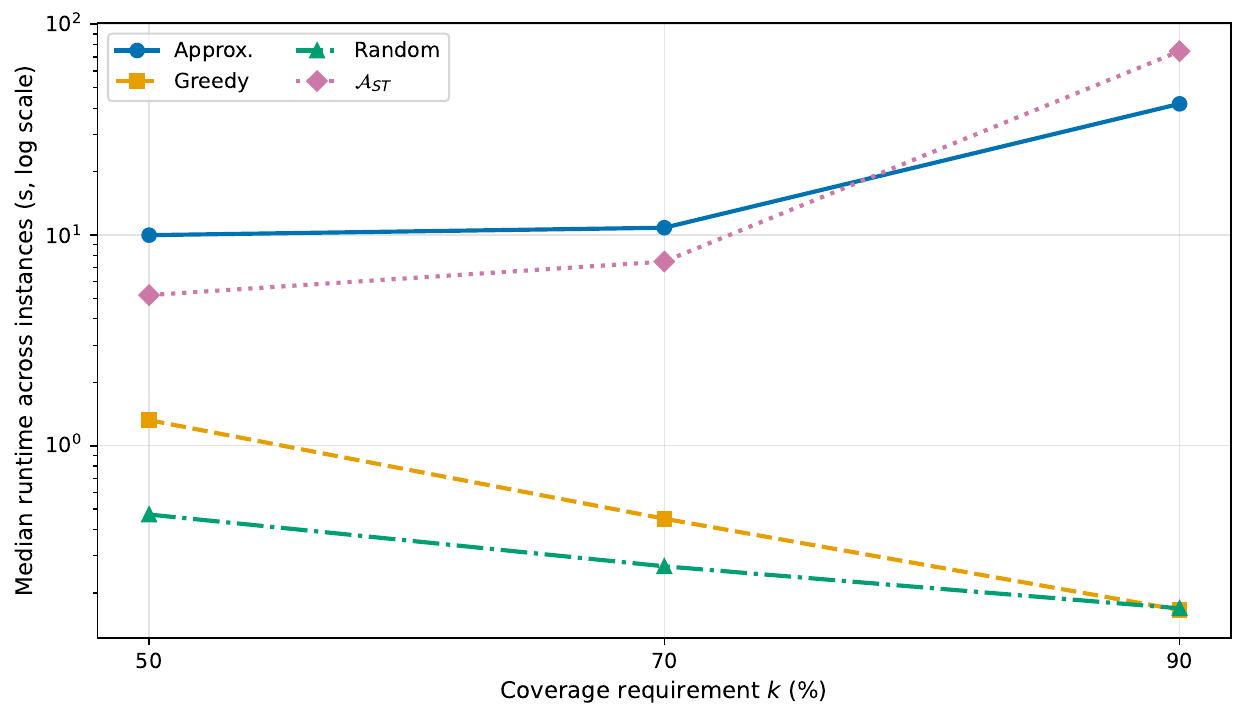}\label{fig:runtime-k}}
\caption{Runtime comparison on the benchmark instances.}
\label{fig:runtime-combined}
\end{figure*}

Figure~\ref{fig:runtime-combined} compares wall-clock runtime
across instance sizes and coverage levels on a logarithmic scale.

Greedy and Random run substantially faster than Approx. and
$\mathcal A_{ST}$. The anomalous pr07 Greedy times were not reproduced:
five reruns at each coverage level yielded identical costs and shorter,
stable timings. Figure~\ref{fig:runtime-combined} uses their medians;
the original and repeated measurements are retained in the supplementary
data. This correction concerns isolated timings, not a full rerun under
controlled hardware conditions.

\textbf{Greedy and Random are faster; Approx.'s strengths are its
approximation guarantee and cost--coverage trade-off rather than speed.}

\subsubsection{Comparison with the Exact Optimum}
\label{subsubsec:exact}

We compare Approx. with COPT-certified optima on four benchmark
instances (p01, p03, pr01, and pr07), at three coverage levels
under demand-based penalties ($c=1$). Using the MILP in
Appendix~\ref{app-exact-milp}, we report
\[
\rho_{\mathrm{emp}}
=
\frac{\mathrm{ALG}}{\mathrm{OPT}}.
\]

\begin{table*}[t]
\centering
\caption{Comparison of Approx. with COPT-certified optimal values on complete benchmark instances under demand-based penalties with $c=1$. The listed ALG/OPT values are cross-run empirical comparisons; the COPT and heuristic data were produced with slightly different Euclidean-distance rounding conventions.}
\label{tab:exact}
\small
\setlength{\tabcolsep}{10pt}
\begin{tabular}{c c r r r}
\hline
Instance & $k$ & ALG & OPT & ALG/OPT\\
\hline
p01 & 50\% & 528.91 & 392.91 & 1.346 \\
p01 & 70\% & 528.91 & 392.91 & 1.346 \\
p01 & 90\% & 537.56 & 400.20 & 1.343 \\
\hline
p03 & 50\% & 645.30 & 515.21 & 1.253 \\
p03 & 70\% & 645.30 & 515.21 & 1.253 \\
p03 & 90\% & 645.30 & 515.21 & 1.253 \\
\hline
pr01 & 50\% & 919.61 & 716.45 & 1.284 \\
pr01 & 70\% & 919.61 & 716.45 & 1.284 \\
pr01 & 90\% & 919.61 & 727.65 & 1.264 \\
\hline
pr07 & 50\% & 1145.86 & 876.06 & 1.308 \\
pr07 & 70\% & 1145.86 & 876.06 & 1.308 \\
pr07 & 90\% & 1142.45 & 892.22 & 1.280 \\
\hline
\end{tabular}
\end{table*}

All 12 COPT runs certify optimality. Table~\ref{tab:exact} gives
ALG/OPT values of 1.253--1.346. Because the algorithms and COPT used
slightly different Euclidean-distance rounding, these are cross-run
comparisons, not exact same-metric approximation ratios; matched edge
costs would be required for the latter.

\textbf{The observed cross-run ratios are below the theoretical
worst-case bound of 2, subject to this rounding limitation.}

\subsubsection{Penalty-Scale Sensitivity}
\label{subsubsec:penalty-scale}

We vary the penalty scale with fixed demand-based scores:
\[
c\in\{0.5,1,2\}.
\]
Since
\[
\lambda=c\bar d_R,
\]
larger $c$ increases the cost of leaving PoIs unserved.

\begin{figure*}[t]
\centering
\includegraphics[width=\textwidth]{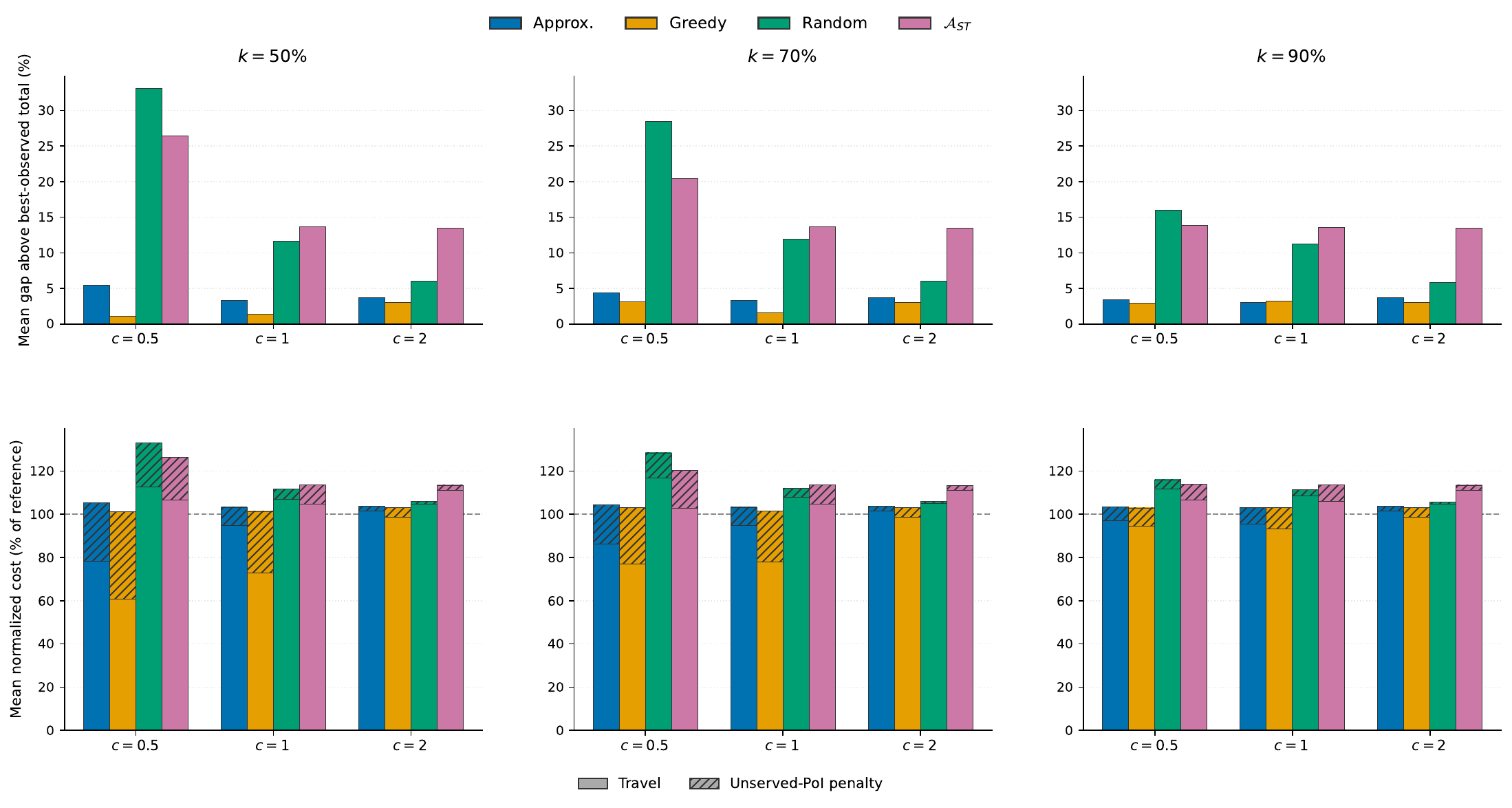}
\caption{Instance-normalized demand-based benchmark comparison over all
eight instances. Columns correspond to $k=50\%,70\%,90\%$.
Top: average percentage gap from the lowest observed total cost among
the four algorithms for each instance and $(k,c)$, shown for
$c=0.5,1,2$. Bottom: mean normalized Travel (solid) and unserved-PoI
Penalty (hatched), each divided by the same instance-specific
best-observed total. Colors identify the algorithms. The dashed
100\% line denotes the best-observed total-cost reference. Random is
first averaged within each instance. Smaller gaps are better; the
reference is not a certified optimum.}
\label{fig:penalty-scale}
\end{figure*}

To compare different-sized instances fairly, we normalize costs by
the lowest observed total objective for each instance $I$, penalty
scheme $s$, coverage $k$, and scale $c$:
\[
 B_{I,s,k,c}=\min_{A\in\{\mathrm{Approx.},\mathrm{Greedy},
                  \mathrm{Random},\mathcal A_{ST}\}}
             \mathrm{Total}_{A}(I,s,k,c).
\]
For Random, the per-instance reference uses its mean objective over
repeated trials. $B_{I,s,k,c}$ is the best \emph{observed} total, not
a certified optimum. Define
\[
\begin{aligned}
 G_A(I,s,k,c)&=100\frac{\mathrm{Total}_A-B_{I,s,k,c}}
                                  {B_{I,s,k,c}},\\
 T_A^{\mathrm{norm}}&=100\frac{\mathrm{Travel}_A}{B_{I,s,k,c}},\qquad
 P_A^{\mathrm{norm}}=100\frac{\mathrm{Penalty}_A}{B_{I,s,k,c}}.
\end{aligned}
\]
The normalized components sum to approximately $100+G_A$ (up to
rounding). We normalize within each instance, then average equally
across instances. The resulting gaps are empirical, not worst-case
approximation ratios. Figure~\ref{fig:penalty-scale} shows the results
for all eight demand-based instances: mean gaps (top) and normalized
travel--penalty decomposition (bottom), grouped by $k$ and $c$.

Across the 72 instance-setting pairs, Greedy has a lower mean
relative gap than Approx. (2.51\% versus 3.79\%). This is consistent
with neither algorithm dominating Table~\ref{tab:benchmark-costs}:
Approx. wins 13 of 24 configurations at $c=1$, while Greedy wins 11.
The normalized components show that Greedy generally saves travel at
the expense of higher penalties. The reference is recomputed for each
$(k,c)$, so normalized values at different penalty scales do not share
an absolute cost baseline.

\textbf{Under demand-based penalties, Greedy has the smaller mean
relative gap, while Approx. trades additional travel for coverage.}

\subsubsection{Robustness under Different Penalty Schemes}
\label{subsubsec:penalty-schemes}

\begin{figure*}[t]
\centering
\includegraphics[width=\textwidth]{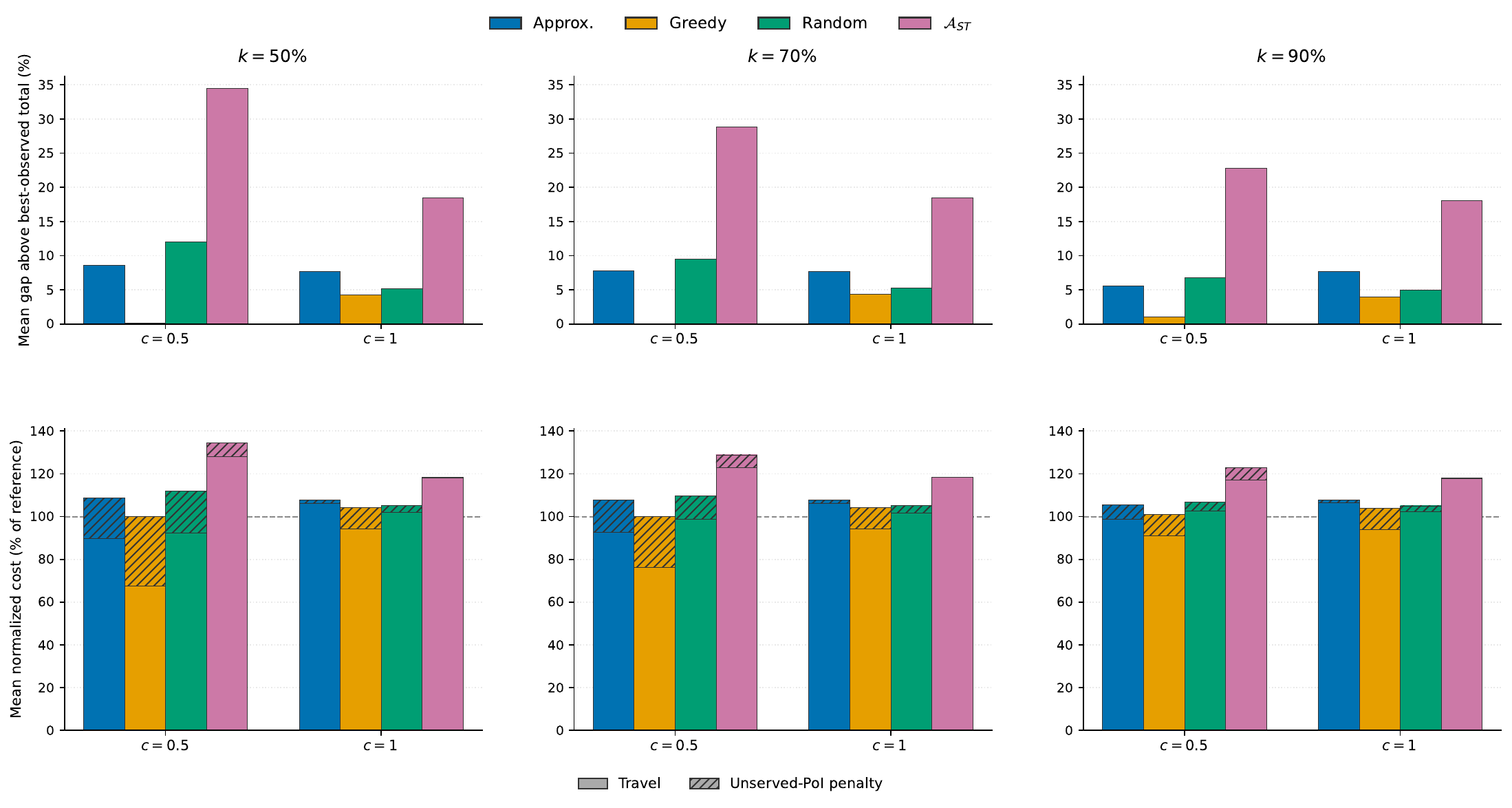}
\caption{Instance-normalized distance-based penalty comparison over
seven matched benchmark instances. Columns correspond to
$k=50\%,70\%,90\%$ and groups to $c=0.5,1$. Top: mean relative
gap from the best observed total in the \emph{same} instance and
$(k,c)$. Bottom: mean normalized Travel (solid) and unserved-PoI
Penalty (hatched) using that same reference. Colors identify the four
algorithms; the dashed 100\% line is the best-observed total reference; the reference is not a
certified optimum.}
\label{fig:penalty-schemes}
\end{figure*}

To test another penalty construction, we use the normalized
nearest-depot distance
\[
d(v,R)=\min_{r\in R} w(v,r)
\]
and set
\[
q_v^{\mathrm{dist}}=\frac{d(v,R)}{\frac{1}{|P|}\sum_{u\in P}d(u,R)}.
\]
Using $c\in\{0.5,1\}$ and $k\in\{50\%,70\%,90\%\}$,
Figure~\ref{fig:penalty-schemes} applies the same normalization to
seven instances complete at both scales (p01, p03, pr01, pr02, pr03, pr04
pr07, and pr08). 
Random is averaged within each instance before the seven equally
weighted instance means are computed.

Across 42 matched instance-setting pairs, the mean relative gaps are
2.30\% (Greedy), 7.52\% (Approx.), 7.32\% (Random), and 23.54\%
($\mathcal A_{ST}$). Greedy again tends to reduce travel while accepting
higher penalties. The reference is the best observed objective, not OPT.
Figures~\ref{fig:penalty-scale} and~\ref{fig:penalty-schemes} use
eight and seven instances, respectively; comparing schemes directly
would require the same instance set.

\textbf{Greedy has the lowest mean relative gap under both benchmark
penalty constructions, without implying superiority for all penalty
regimes.}

\subsection{Campus-Layout-Based Patrol Simulation}
\label{subsec:campus}

\subsubsection{Simulation Setup}
\label{subsubsec:campus-setup}

We also test a campus-layout-based simulation at Zhejiang Normal
University. The map contains manually annotated obstacles, three
depots, and 314 candidate PoIs (62 critical and 252 ordinary).
A probabilistic roadmap (PRM) incorporates obstacle-free waypoints;
Dijkstra's algorithm computes pairwise shortest-path distances.

For a sampled instance, let $H\subseteq P$ contain its critical
PoIs. We assign
\[
\pi_v=\begin{cases}
M, & v\in H,\\
\pi_v^{\mathrm{orig}}, & v\in P\setminus H,
\end{cases}
\]
where ordinary penalties satisfy
$\pi_v^{\mathrm{orig}}\propto d(v,R)$.
Let $U$ be the travel cost of a feasible route set visiting all
sampled PoIs, and choose
\[
M=U+1.
\]
Since omitting a critical PoI incurs at least $M>U$,
every optimal solution visits all critical PoIs. This does not
guarantee the same for heuristics; we therefore check their visited
sets and flag any violation of critical coverage.

We report served-PoI counts and critical coverage,
\[
\eta_H(\mathcal C)=\frac{|H\cap P(\mathcal C)|}{|H|}.
\]
where $P(\mathcal C)$ is the visited PoI set. Critical coverage is
checked per run. Unlike the benchmark penalties, the campus penalties
have a separate high-priority tier. The datasets also differ in
graph geometry and size, so this comparison does not isolate penalty
heterogeneity as the sole cause of any performance difference.

\begin{figure}[t]
	\centering
	\includegraphics[width=\linewidth]{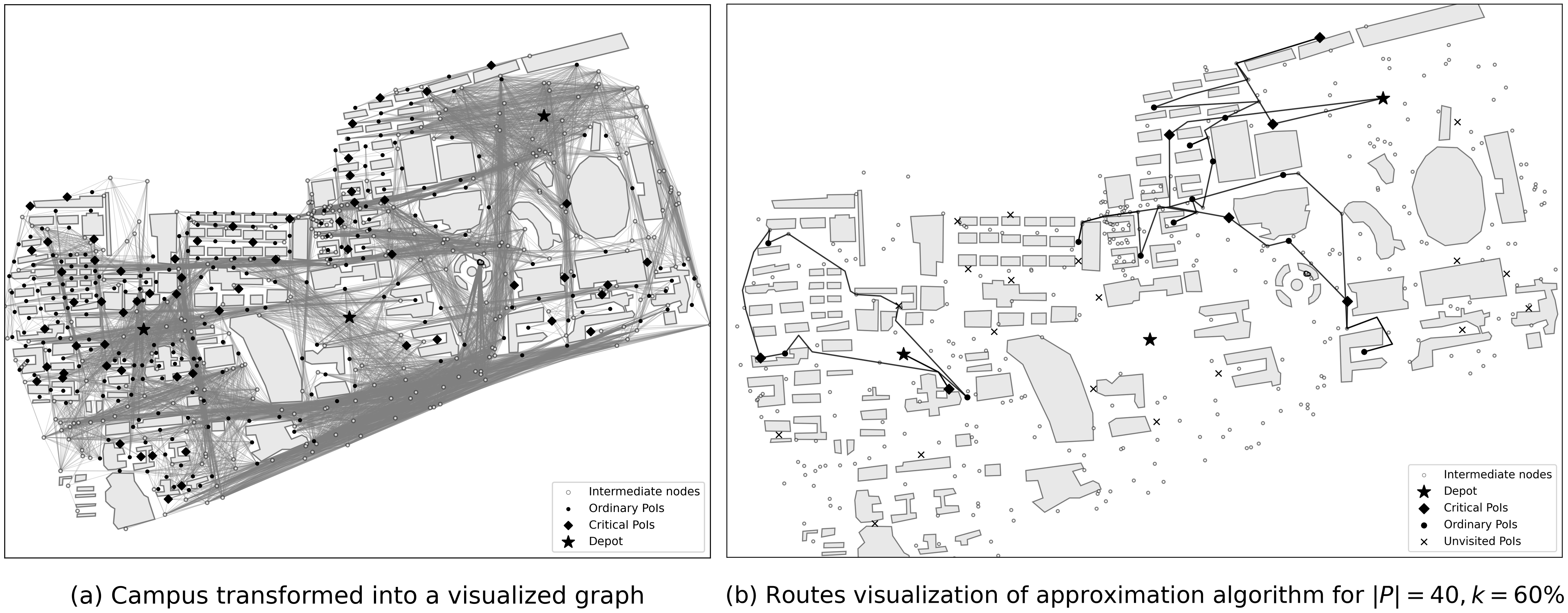}
	\caption{Campus-layout-based patrol simulation.
	    (a) Processed campus layout with obstacles, the PRM graph, candidate PoIs,
	    and depots.
	    (b) Representative depot-rooted patrol routes returned by the proposed
	    algorithm.
	    The figure illustrates how the metric routing instance is constructed from
	    the underlying spatial environment.}
	\label{fig:campus-layout}
\end{figure}

\subsubsection{Repeated-Run Performance and Statistical Analysis}
\label{subsubsec:campus-performance}

We generate 30 paired, stratified samples at each size
$|P|\in\{40,70,100\}$, containing 8, 14, and 20 critical PoIs,
respectively. Each sample is evaluated at
$k\in\{40\%,60\%,80\%\}$ by all four algorithms with identical
PoIs, depots, distances, and penalties. We record the cost components,
coverage, running time, and critical-PoI feasibility.

Table~\ref{tab:campus-cost-30} reports means and standard deviations
from the 30 paired trials. Approx. has the lowest mean total cost in
all nine settings, improving over Greedy by 9.8\%--19.6\%, Random
by 51.1\%--67.6\%, and $\mathcal A_{ST}$ by 11.1\%--22.5\%.
All 1,080 algorithm runs meet the minimum coverage and visit every
critical PoI. The cost advantage comes at a runtime cost: Approx.
reaches 150.47 s on average at $|P|=100$, $k=80\%$, versus under
0.02 s for Greedy and Random across the tested settings.

\textbf{In this critical-priority campus simulation, Approx. yields
lower mean total costs than all baselines.}

\begin{table*}[t]
\centering
\caption{Travel, unserved-PoI penalty, and total cost over 30 paired campus trials (mean $\pm$ standard deviation).}
\label{tab:campus-cost-30}
\scriptsize
\setlength{\tabcolsep}{3pt}
\begin{tabular}{cc l r r r r}
\hline
$|P|$ & $k$ & Method & Travel & Penalty & Total & Time (s) \\
\hline
40 & 40\% & Approx. & 4490.85 $\pm$ 1027.48 & 436.73 $\pm$ 140.55 & 4927.58 $\pm$ 925.12 & 0.48 $\pm$ 0.05 \\
40 & 40\% & Greedy & 6020.01 $\pm$ 780.14 & 108.14 $\pm$ 109.42 & 6128.15 $\pm$ 710.47 & 0.00 $\pm$ 0.00 \\
40 & 40\% & Random & 11102.86 $\pm$ 1635.54 & 114.92 $\pm$ 105.22 & 11217.77 $\pm$ 1561.58 & 0.00 $\pm$ 0.00 \\
40 & 40\% & $\mathcal A_{ST}$ & 6165.88 $\pm$ 837.65 & 191.87 $\pm$ 131.98 & 6357.75 $\pm$ 753.86 & 0.57 $\pm$ 0.04 \\
\hline
40 & 60\% & Approx. & 4596.47 $\pm$ 971.95 & 401.27 $\pm$ 109.85 & 4997.75 $\pm$ 899.64 & 5.47 $\pm$ 6.52 \\
40 & 60\% & Greedy & 6020.01 $\pm$ 780.14 & 108.14 $\pm$ 109.42 & 6128.15 $\pm$ 710.47 & 0.00 $\pm$ 0.00 \\
40 & 60\% & Random & 11102.86 $\pm$ 1635.54 & 114.92 $\pm$ 105.22 & 11217.77 $\pm$ 1561.58 & 0.00 $\pm$ 0.00 \\
40 & 60\% & $\mathcal A_{ST}$ & 6165.88 $\pm$ 837.65 & 191.87 $\pm$ 131.98 & 6357.75 $\pm$ 753.86 & 0.57 $\pm$ 0.04 \\
\hline
40 & 80\% & Approx. & 5296.45 $\pm$ 674.43 & 242.96 $\pm$ 45.46 & 5539.41 $\pm$ 663.12 & 11.21 $\pm$ 3.48 \\
40 & 80\% & Greedy & 6037.40 $\pm$ 754.70 & 102.87 $\pm$ 90.75 & 6140.27 $\pm$ 697.24 & 0.00 $\pm$ 0.00 \\
40 & 80\% & Random & 11224.81 $\pm$ 1502.53 & 100.91 $\pm$ 78.17 & 11325.72 $\pm$ 1451.96 & 0.00 $\pm$ 0.00 \\
40 & 80\% & $\mathcal A_{ST}$ & 6221.48 $\pm$ 744.47 & 177.97 $\pm$ 108.05 & 6399.46 $\pm$ 685.54 & 2.67 $\pm$ 4.78 \\
\hline
70 & 40\% & Approx. & 6856.94 $\pm$ 909.01 & 595.74 $\pm$ 195.33 & 7452.69 $\pm$ 781.05 & 2.54 $\pm$ 0.13 \\
70 & 40\% & Greedy & 8648.61 $\pm$ 919.02 & 131.51 $\pm$ 109.15 & 8780.12 $\pm$ 847.54 & 0.01 $\pm$ 0.00 \\
70 & 40\% & Random & 20113.35 $\pm$ 1572.25 & 76.93 $\pm$ 75.63 & 20190.28 $\pm$ 1538.55 & 0.00 $\pm$ 0.00 \\
70 & 40\% & $\mathcal A_{ST}$ & 8942.10 $\pm$ 831.81 & 253.27 $\pm$ 169.68 & 9195.37 $\pm$ 714.15 & 2.93 $\pm$ 0.10 \\
\hline
70 & 60\% & Approx. & 6870.06 $\pm$ 892.11 & 590.29 $\pm$ 183.96 & 7460.34 $\pm$ 773.79 & 6.68 $\pm$ 15.01 \\
70 & 60\% & Greedy & 8648.61 $\pm$ 919.02 & 131.51 $\pm$ 109.15 & 8780.12 $\pm$ 847.54 & 0.00 $\pm$ 0.00 \\
70 & 60\% & Random & 20113.35 $\pm$ 1572.25 & 76.93 $\pm$ 75.63 & 20190.28 $\pm$ 1538.55 & 0.00 $\pm$ 0.00 \\
70 & 60\% & $\mathcal A_{ST}$ & 8942.10 $\pm$ 831.81 & 253.27 $\pm$ 169.68 & 9195.37 $\pm$ 714.15 & 3.02 $\pm$ 0.51 \\
\hline
70 & 80\% & Approx. & 7328.36 $\pm$ 633.03 & 403.22 $\pm$ 73.59 & 7731.59 $\pm$ 601.10 & 51.56 $\pm$ 22.44 \\
70 & 80\% & Greedy & 8648.61 $\pm$ 919.02 & 131.51 $\pm$ 109.15 & 8780.12 $\pm$ 847.54 & 0.01 $\pm$ 0.01 \\
70 & 80\% & Random & 20113.35 $\pm$ 1572.25 & 76.93 $\pm$ 75.63 & 20190.28 $\pm$ 1538.55 & 0.00 $\pm$ 0.00 \\
70 & 80\% & $\mathcal A_{ST}$ & 8955.34 $\pm$ 804.63 & 247.83 $\pm$ 155.67 & 9203.17 $\pm$ 700.25 & 5.05 $\pm$ 11.43 \\
\hline
100 & 40\% & Approx. & 8297.19 $\pm$ 1354.89 & 799.93 $\pm$ 308.41 & 9097.12 $\pm$ 1120.87 & 8.16 $\pm$ 0.36 \\
100 & 40\% & Greedy & 10491.65 $\pm$ 1379.89 & 177.07 $\pm$ 161.89 & 10668.72 $\pm$ 1258.00 & 0.01 $\pm$ 0.00 \\
100 & 40\% & Random & 28035.77 $\pm$ 1834.66 & 82.40 $\pm$ 80.16 & 28118.17 $\pm$ 1812.90 & 0.00 $\pm$ 0.00 \\
100 & 40\% & $\mathcal A_{ST}$ & 10251.66 $\pm$ 1214.59 & 445.28 $\pm$ 272.90 & 10696.95 $\pm$ 1021.69 & 9.03 $\pm$ 0.30 \\
\hline
100 & 60\% & Approx. & 8338.88 $\pm$ 1283.88 & 788.09 $\pm$ 284.86 & 9126.96 $\pm$ 1075.45 & 20.41 $\pm$ 46.40 \\
100 & 60\% & Greedy & 10491.65 $\pm$ 1379.89 & 177.07 $\pm$ 161.89 & 10668.72 $\pm$ 1258.00 & 0.01 $\pm$ 0.00 \\
100 & 60\% & Random & 28035.77 $\pm$ 1834.66 & 82.40 $\pm$ 80.16 & 28118.17 $\pm$ 1812.90 & 0.00 $\pm$ 0.00 \\
100 & 60\% & $\mathcal A_{ST}$ & 10251.66 $\pm$ 1214.59 & 445.28 $\pm$ 272.90 & 10696.95 $\pm$ 1021.69 & 9.14 $\pm$ 0.57 \\
\hline
100 & 80\% & Approx. & 8963.42 $\pm$ 842.04 & 560.94 $\pm$ 118.41 & 9524.36 $\pm$ 802.32 & 150.47 $\pm$ 80.11 \\
100 & 80\% & Greedy & 10491.65 $\pm$ 1379.89 & 177.07 $\pm$ 161.89 & 10668.72 $\pm$ 1258.00 & 0.01 $\pm$ 0.00 \\
100 & 80\% & Random & 28035.77 $\pm$ 1834.66 & 82.40 $\pm$ 80.16 & 28118.17 $\pm$ 1812.90 & 0.00 $\pm$ 0.00 \\
100 & 80\% & $\mathcal A_{ST}$ & 10296.83 $\pm$ 1152.24 & 414.81 $\pm$ 219.28 & 10711.64 $\pm$ 1003.27 & 36.01 $\pm$ 69.49 \\
\hline
\end{tabular}
\end{table*}

\begin{figure*}[t]
\centering
\includegraphics[width=\textwidth]{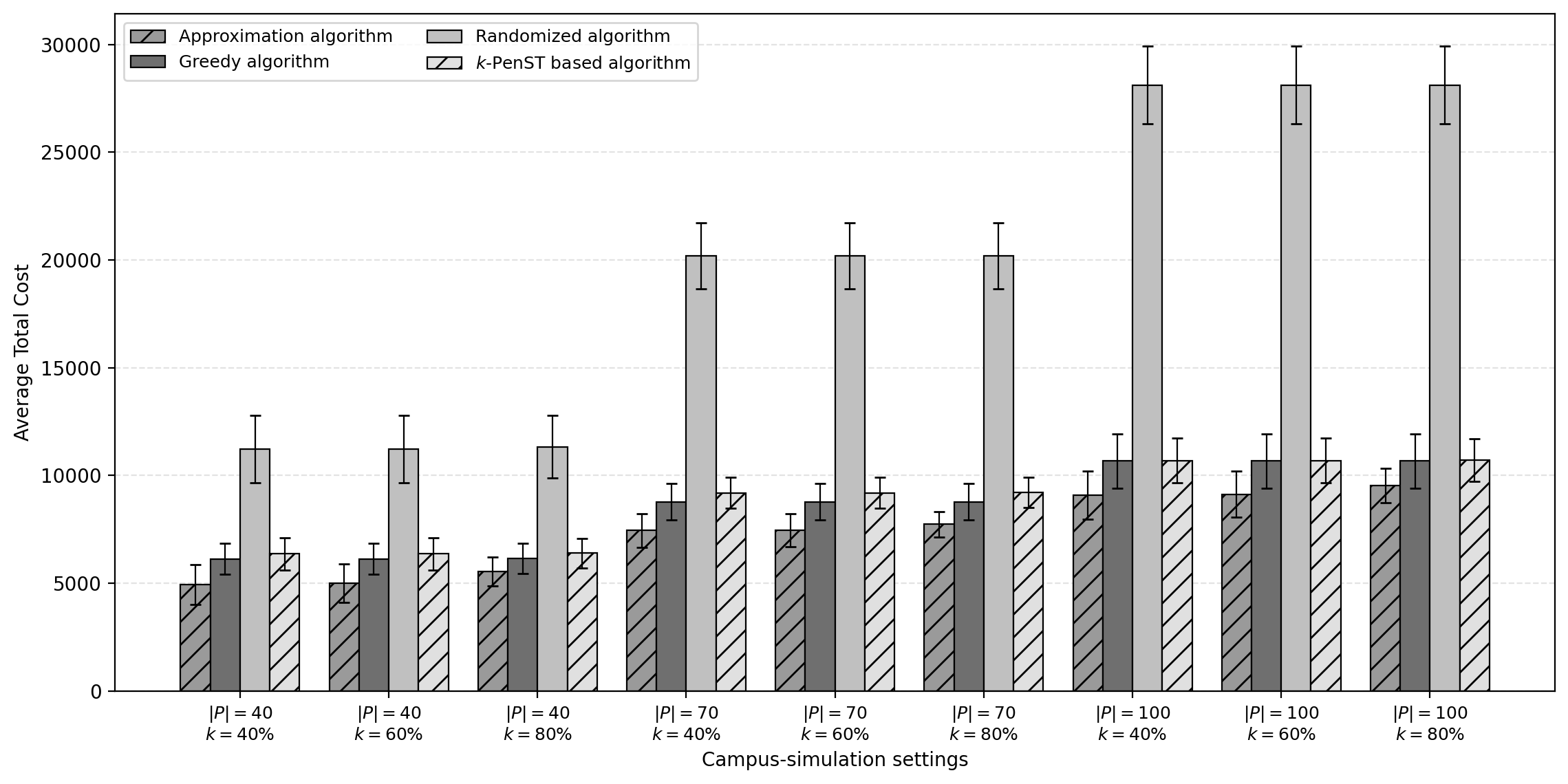}
\caption{Direct visual comparison of the mean total objective over 30 paired campus trials. Error bars indicate one sample standard deviation. Approx. attains the lowest mean total cost in all nine settings.}
\label{fig:campus-total-bar}
\end{figure*}

Figure~\ref{fig:campus-total-bar} visualizes these mean totals
and their standard deviations. Two-sided paired Wilcoxon signed-rank
tests with Holm adjustment over 27 comparisons (Table~\ref{tab:campus-significance})
confirm that Approx. has lower total costs than each baseline in
all nine settings (adjusted $p<0.001$). These tests concern total
cost, not runtime or the worst-case approximation guarantee.

\textbf{The paired tests support Approx.'s total-cost advantage
throughout the campus experiments.}

\begin{table*}[t]
\centering
\caption{Holm-adjusted $p$-values from two-sided paired Wilcoxon tests on the total objective (30 trials per setting).}
\label{tab:campus-significance}
\setlength{\tabcolsep}{8pt}
\renewcommand{\arraystretch}{1.12}
\begin{tabular}{c c c c c}
\hline
$|P|$ & $k$ & Approx. vs. Greedy & Approx. vs. Random & Approx. vs. $\mathcal A_{ST}$\\
\hline
40 & 40\% & $7.15e-06$ & $5.03e-08$ & $5.03e-08$\\
40 & 60\% & $7.15e-06$ & $5.03e-08$ & $5.03e-08$\\
40 & 80\% & $6.29e-05$ & $5.03e-08$ & $2.05e-07$\\
70 & 40\% & $2.05e-07$ & $5.03e-08$ & $5.03e-08$\\
70 & 60\% & $2.05e-07$ & $5.03e-08$ & $5.03e-08$\\
70 & 80\% & $2.48e-07$ & $5.03e-08$ & $5.03e-08$\\
100 & 40\% & $7.15e-06$ & $5.03e-08$ & $5.03e-08$\\
100 & 60\% & $7.15e-06$ & $5.03e-08$ & $5.03e-08$\\
100 & 80\% & $1.60e-05$ & $5.03e-08$ & $2.05e-07$\\
\hline
\end{tabular}
\end{table*}

Table~\ref{tab:campus-service} shows that all four methods visit
all critical PoIs ($\eta_H=100\%$). Approx. generally serves
fewer ordinary PoIs than Greedy and Random; its lower travel cost
more than offsets its larger residual penalty.

\textbf{Approx.'s campus advantage is lower total routing cost,
not exclusive coverage of critical PoIs.}

\begin{table}[t]
\centering
\caption{Mean numbers of served PoIs over 30 paired campus trials. All methods attain $\eta_H=100\%$ in every trial.}
\label{tab:campus-service}
\scriptsize
\setlength{\tabcolsep}{4pt}
\begin{tabular}{ccrrrr}
\hline
$|P|$ & $k$ & Approx. & Greedy & Random & $\mathcal A_{ST}$\\
\hline
40 & 40\% & 25.07 & 37.57 & 36.00 & 34.87\\
40 & 60\% & 26.20 & 37.57 & 36.00 & 34.87\\
40 & 80\% & 32.00 & 37.70 & 36.50 & 35.27\\
70 & 40\% & 48.70 & 66.60 & 67.23 & 62.80\\
70 & 60\% & 48.93 & 66.60 & 67.23 & 62.80\\
70 & 80\% & 56.20 & 66.60 & 67.23 & 62.93\\
100 & 40\% & 72.67 & 95.73 & 96.87 & 87.17\\
100 & 60\% & 73.03 & 95.73 & 96.87 & 87.17\\
100 & 80\% & 80.97 & 95.73 & 96.87 & 88.07\\
\hline
\end{tabular}
\end{table}

\noindent\textbf{Cross-setting comparison.}
On demand- and distance-based benchmarks without a separate mandatory
service tier, Greedy achieves smaller mean relative gaps than Approx.
(2.51\% vs. 3.79\% and 2.30\% vs. 7.52\%, respectively).
Under the heterogeneous critical-priority campus penalties, Approx.
reduces Greedy's mean total cost by 9.8\%--19.6\%, with statistically
significant paired differences. All methods cover the critical PoIs;
Approx.'s saving comes from lower travel cost despite greater residual
penalty. \textbf{The relative ranking reverses between the benchmark
and campus settings.} As their graph structures and penalty schemes both
differ, controlled experiments on the same graphs would be needed to
attribute the change specifically to penalty heterogeneity.

\subsection{Reproducibility and Supplementary Material}
\label{subsec:reproducibility}

The NEO MDVRP instances are publicly available~\cite{neo}.
The supplementary material provides benchmark settings, penalty
parameters, seeds, sampled PoI sets, processed campus graph and PRM,
and scripts for running experiments and reproducing the figures.

\section{Conclusion and Future Work}\label{secConclusion}
\rev{This paper formulates $k$-PenMDMTSP, a multi-depot routing problem that combines a minimum service requirement with heterogeneous penalties for unserved PoIs. We present a 2-approximation algorithm based on a cut-based LP lower bound and a parameterized primal-dual construction.

Experiments show that Greedy achieves lower mean relative gaps on the standard benchmarks, whereas Approx. reduces mean total cost by 9.8\%--19.6\% relative to Greedy across nine campus settings with highly penalized critical PoIs, despite longer running times. Since the benchmark and campus experiments differ in both graph structure and penalty design, this performance reversal cannot be attributed to penalty heterogeneity alone.

Future work includes controlled comparisons on the same graph under different penalty distributions, as well as extensions incorporating vehicle energy and capacity constraints or jointly optimizing fleet size.} 

\section*{Acknowledgements}

This research is supported in part by National Natural Science Foundation of China (12571342 and 12601625).

\ifCLASSOPTIONcaptionsoff
\newpage
\fi

\bibliographystyle{IEEEtran}
\bibliography{KRMSF}



%

%

\begin{IEEEbiography}[{\includegraphics[width=1in,height=1.25in,clip,keepaspectratio]{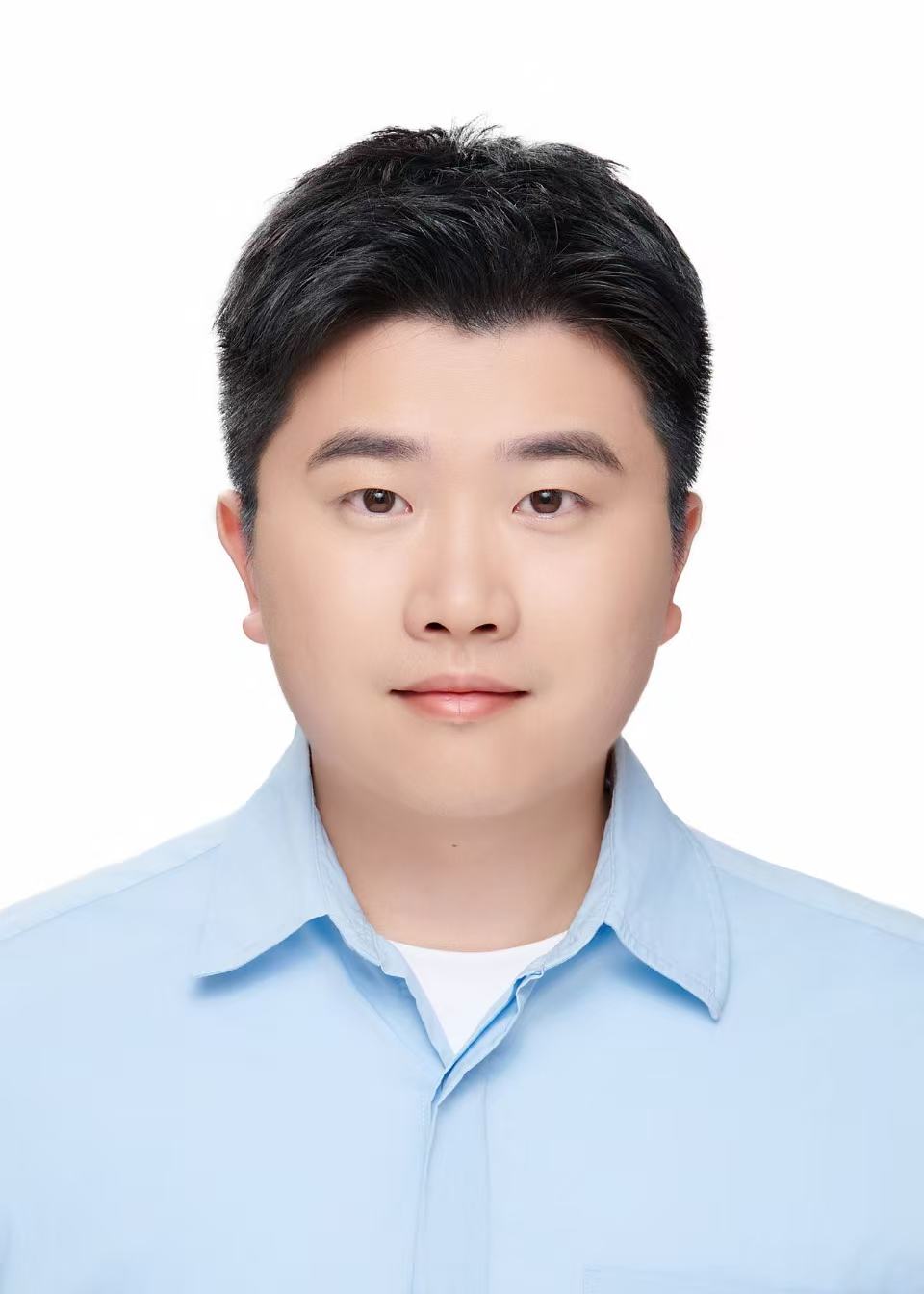}}]{Wei Liang}
	received his PhD degree from Zhejiang Normal University in 2025. He is now a lecturer in School of Computer Science and Technology, Zhejiang Normal University. His main interest is about approximation algorithms for coverage problems in networks.
\end{IEEEbiography}

\begin{IEEEbiography}[{\includegraphics[width=1in,height=1.25in,clip,keepaspectratio]{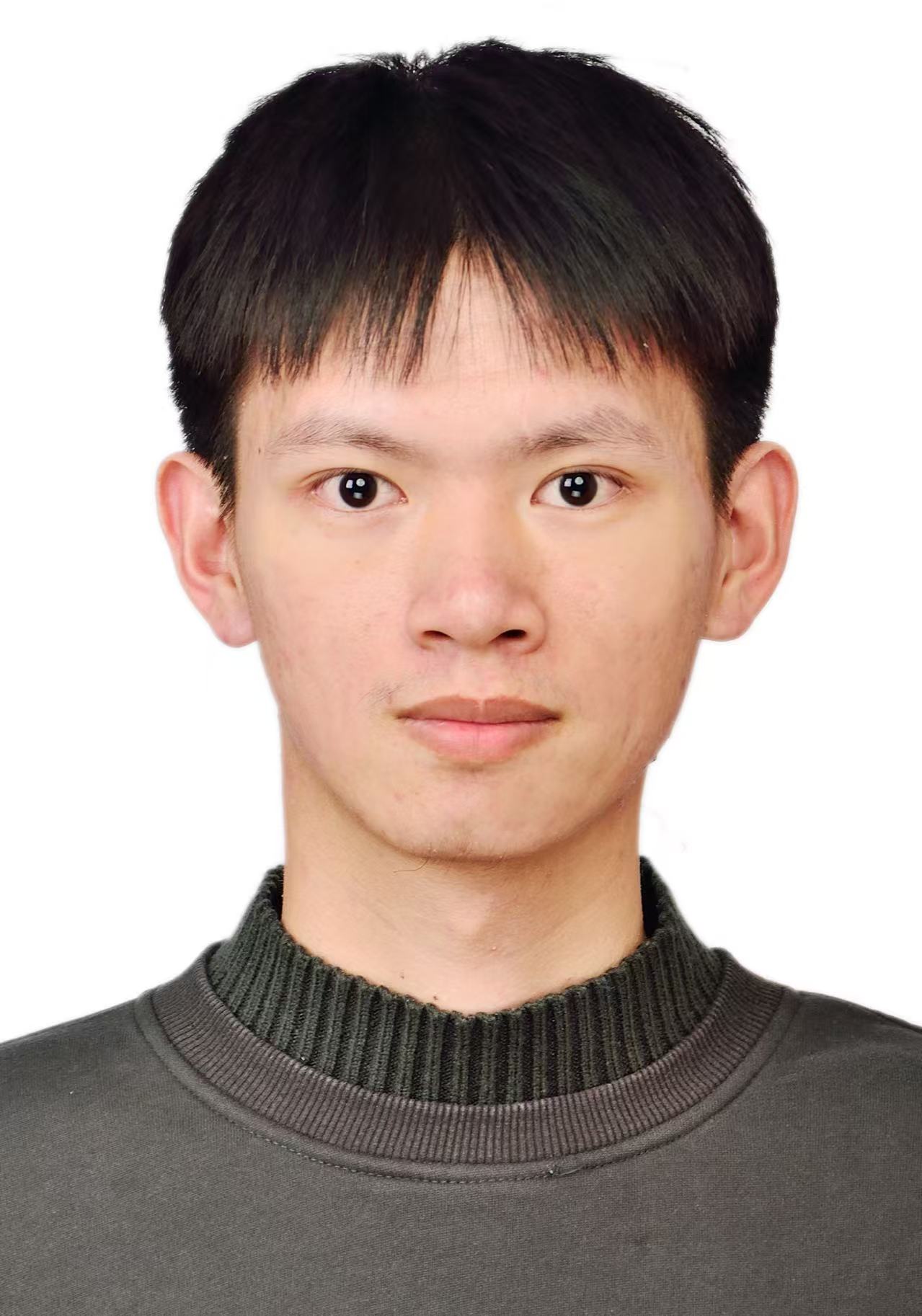}}]{Yuhang Weng}
 is currently pursuing a master's degree at the School of Computer Science and Technology of Zhejiang Normal University.His current research interests include unmanned aerial vehicle path planning and reinforcement learning.
\end{IEEEbiography}

\begin{IEEEbiography}[{\includegraphics[width=1in,height=1.25in,clip,keepaspectratio]{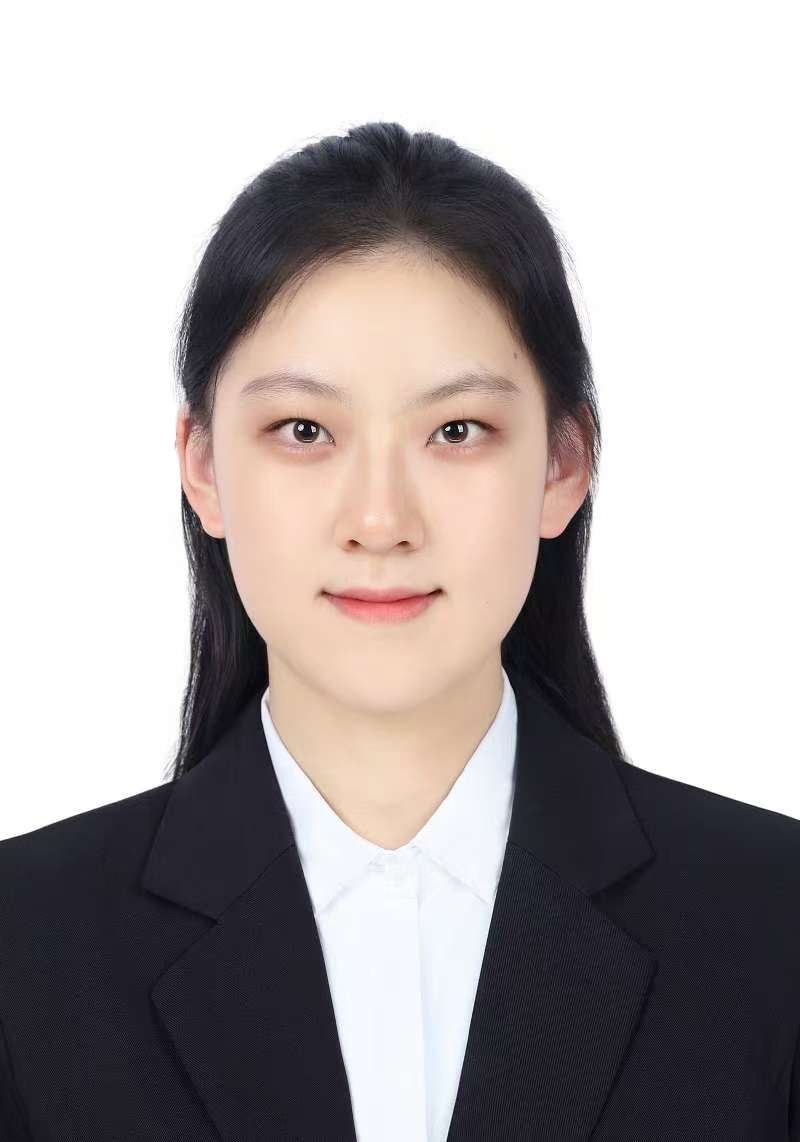}}]{Qile He}
	entered Zhejiang Normal University's School of Computer Science and Technology in 2022 as an undergraduate student, and she will graduate in 2026. After graduation, she will pursue a master's degree at East China Normal University. During her undergraduate studies, her research focus has been on ‌unmanned aerial vehicle (UAV) path planning algorithms‌.
\end{IEEEbiography}

\begin{IEEEbiography}[{\includegraphics[width=1in,height=1.25in,clip,keepaspectratio]{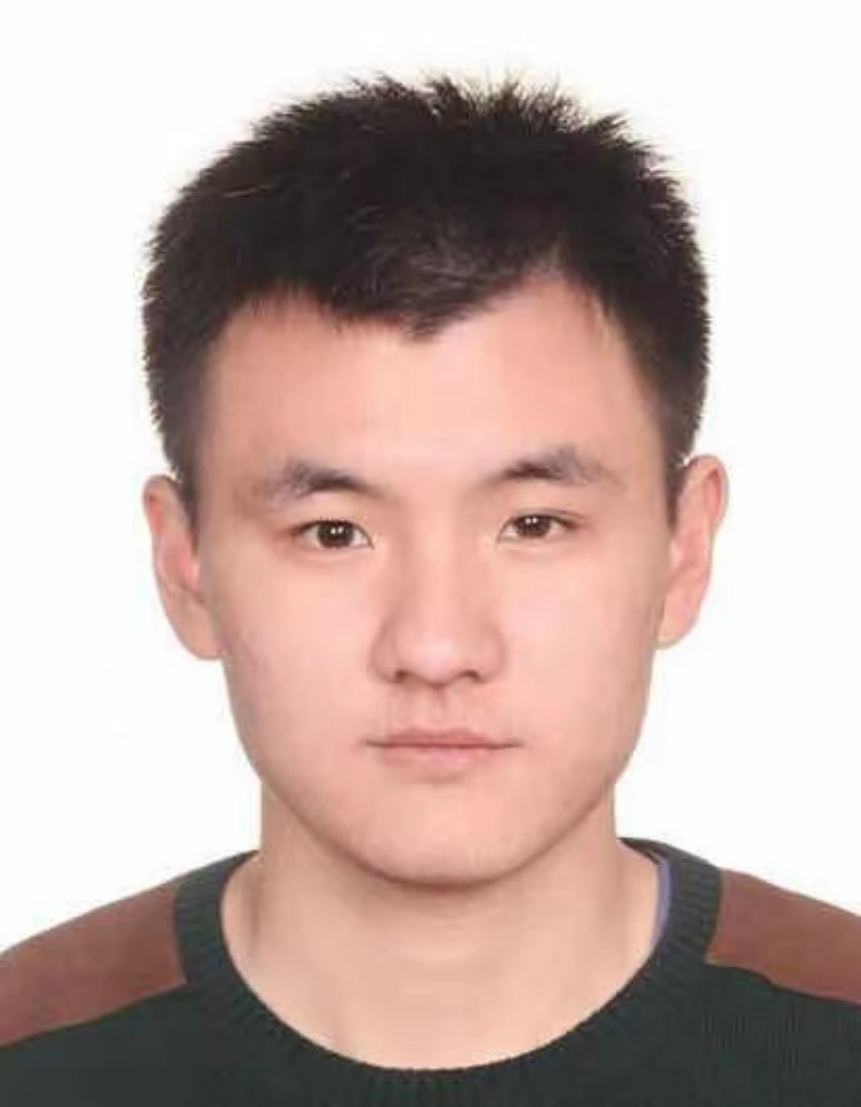}}]{Riheng Jia}
	received his B.E. degree in Electronics and Information Engineering from Huazhong University of Science and Technology, China, in 2012, and Ph.D. degree in Computer Science and Technology from Shanghai Jiao Tong University, Shanghai, China, in 2018. He is currently a full Professor with the School of Computer Science and Technology, Zhejiang Normal University, China. His current research interests include smart IoT, robotics, and reinforcement learning.
\end{IEEEbiography}

\begin{IEEEbiography}[{\includegraphics[width=1in,height=1.25in,clip,keepaspectratio]{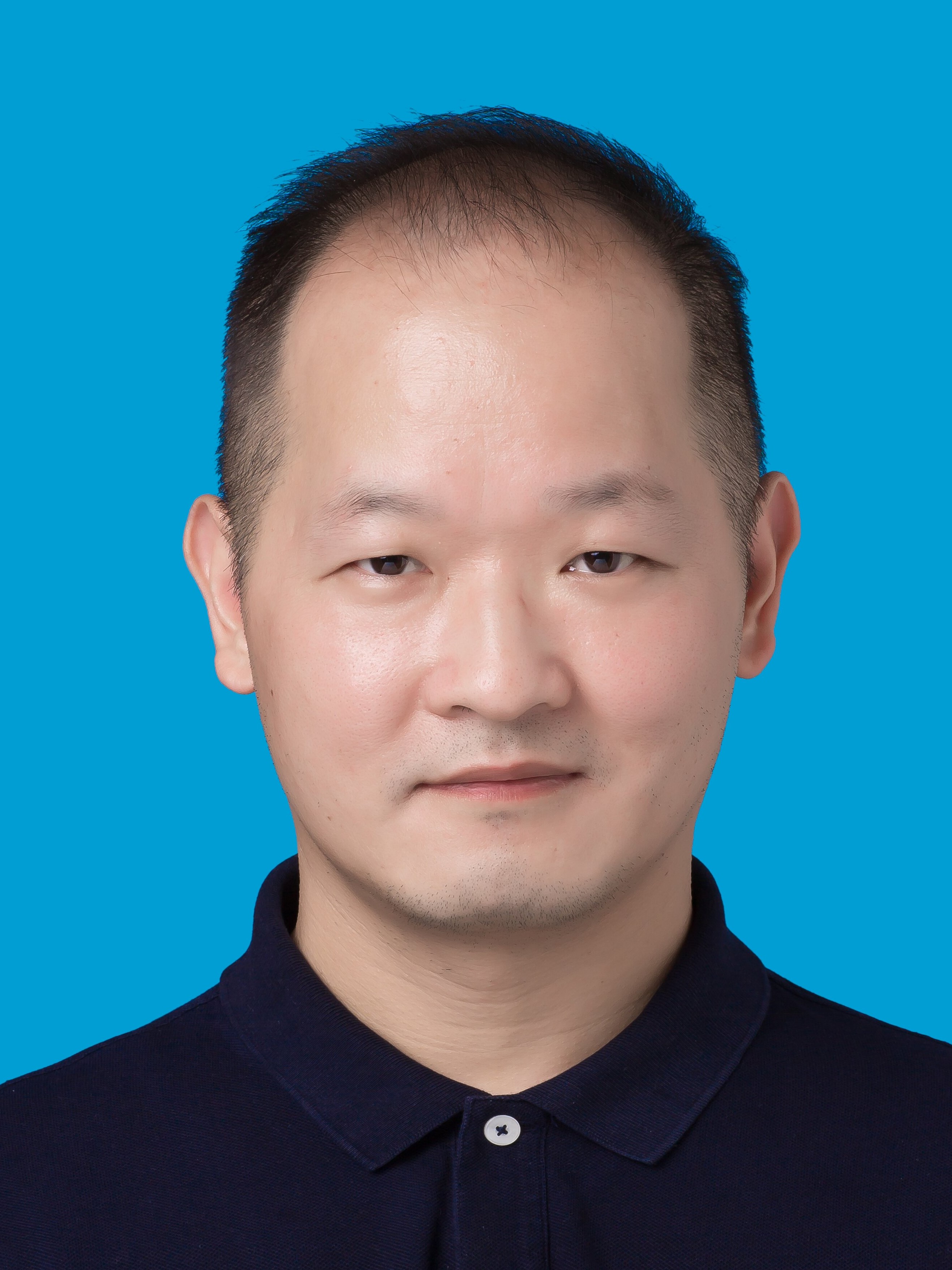}}]{Feilong Lin}
 received the B.Eng. degree and M.Eng. degree in electronic information engineering from Xidian University, Xi’an, China, in 2004 and 2007, respectively, and the Ph.D. degree in control science and engineering from Shanghai Jiao Tong University, Shanghai, China, in 2016. He is currently a professor with the School of Computer Science and Technology, Zhejiang Normal University, Jinhua, China. His research interests include blockchain, edge computing, and federated learning, and their applications in industrial networks, medical big data, and new energy networks.
\end{IEEEbiography}

\begin{IEEEbiography}[{\includegraphics[width=1in,height=1.25in,clip,keepaspectratio]{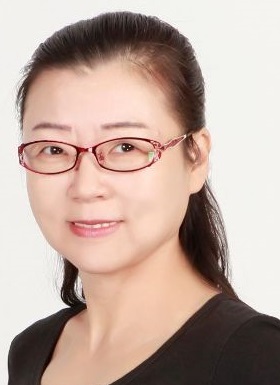}}]{Zhao Zhang}
	received her PhD degree from Xinjiang University in 2003. She worked in Xinjiang University from 1999 to 2014, and now is a professor in School of Mathematical Sciences, Zhejiang Normal University. Her main interest is in combinatorial optimization, especially approximation algorithms for NP-hard
	problems which have their background in networks.
\end{IEEEbiography}




\newpage
\section{Appendix}\label{sec-appendix}

\rev{\subsection{Exact MILP for Small-Instance Validation}
\label{app-exact-milp}

For the small instances used to measure the empirical optimality gap, we
employ the following vehicle-indexed exact formulation.
For each depot $r\in R$, let
\[
E_r
=
\{e=\{u,v\}\in E:\; u,v\in P\cup\{r\}\}
\]
denote the set of edges available to the vehicle rooted at $r$.
Thus, a vehicle rooted at $r$ cannot traverse another depot.
For $S\subseteq P\cup\{r\}$, let
\[
\delta_r(S)
=
\{e\in E_r:\text{$e$ has exactly one endpoint in $S$}\},
\]
and write $\delta_r(v)=\delta_r(\{v\})$.

For each depot $r\in R$ and PoI $v\in P$, let
$z_v^r\in\{0,1\}$ indicate whether $v$ is served by the vehicle rooted at
$r$, and let $x_e^r\in\{0,1\}$ indicate whether edge $e\in E_r$ is used by
that vehicle. The exact MILP is
\begin{align}
	\min\quad
	&
	\sum_{r\in R}\sum_{e\in E_r} w_e x_e^r
	+
	\sum_{v\in P}
	\pi_v
	\left(
	1-\sum_{r\in R}z_v^r
	\right)
	\label{eq:exact-obj}
	\\
	\text{s.t.}\quad
	&
	\sum_{r\in R}z_v^r\leq 1,
	\forall v\in P,
	\label{eq:exact-assignment}
	\\
	&
	\sum_{v\in P}\sum_{r\in R}z_v^r\geq k,
	\label{eq:exact-coverage}
	\\
	&
	\sum_{e\in\delta_r(v)}x_e^r
	=
	2z_v^r,
	\forall r\in R,\ \forall v\in P,
	\label{eq:exact-poi-degree}
	\\
	&
	\sum_{e\in\delta_r(r)}x_e^r
	\leq 2,
	\forall r\in R,
	\label{eq:exact-depot-degree}
	\\
	&
	\sum_{e\in\delta_r(S)}x_e^r
	\geq
	2z_v^r,
	\forall r\in R,\ 
	\forall S\subseteq P,\ 
	\forall v\in S,
	\label{eq:exact-connectivity}
	\\
	&
	x_e^r\in\{0,1\},
	\forall r\in R,\ \forall e\in E_r,
	\label{eq:exact-x}
	\\
	&
	z_v^r\in\{0,1\},
	\forall r\in R,\ \forall v\in P.
	\label{eq:exact-z}
\end{align}

Constraint~\eqref{eq:exact-assignment} ensures that each PoI is served by at
most one vehicle, while Constraint~\eqref{eq:exact-coverage} enforces the
minimum service requirement.
Constraint~\eqref{eq:exact-poi-degree} requires every PoI assigned to a
vehicle to have degree two in the corresponding route.
Constraint~\eqref{eq:exact-depot-degree} allows a vehicle to remain unused;
if vehicle $r$ serves at least one PoI, the connectivity constraints imply
that its depot has degree at least two, and hence exactly two.
Finally, Constraint~\eqref{eq:exact-connectivity} eliminates disconnected
subtours and guarantees that every PoI assigned to vehicle $r$ belongs to
the cycle rooted at depot $r$.
Consequently, the selected edges for each used vehicle form one
depot-rooted cycle containing all PoIs assigned to that vehicle.

This MILP is used only to obtain exact optimal solutions for small-instance
experimental validation and is not required by the proposed approximation
algorithm.


\subsection{Proof of Lemma~\ref{lem0627-1}}\label{app-threshold}

\begin{proof}[Proof of Lemma~\ref{lem0627-1}]
	We adapt the threshold and event-by-event induction
	arguments of Paul et al.~\cite{paul2020budgeted}.
	Throughout the growth phase, let
	\[
	\gamma_S=\sum_{v\in S}\gamma_v,
	\qquad
	d_v=\sum_{S\in\mathcal L:v\in S}
	\sum_{u\in S}y_{u,S}.
	\]
	
	\emph{Threshold parameter.}
	Fix an interval of $\alpha$ over which the sequence
	of processed events and the component memberships
	remain unchanged. Initially, every $d_v$ and $\gamma_S$
	is affine in $\alpha$. When an active component $S$
	grows for $\varepsilon$, the total increment of
	$\sum_{u\in S}y_{u,S}$ is $\varepsilon$ under
	proportional sharing. Consequently, each $d_v$,
	$v\in S$, increases by $\varepsilon$, while
	$\gamma_S$ decreases by $\varepsilon$. Merging components
	adds their residual potentials. Hence, these aggregate
	quantities remain affine along a fixed event history.
	
	The candidate additional event times are
	\[
	\varepsilon_e=
	\frac{p w_e-d_u-d_v}
	{\lambda_{S_u}+\lambda_{S_v}}
	\quad(e=uv),
	\qquad
	\varepsilon_S=\gamma_S/2
	\quad(S\text{ active}).
	\]
	Thus, on a fixed event history, all candidate event
	times are affine functions of $p$.
	
	Following the parametric refinement in the proof of
	Lemma~2 of Paul et al., we maintain an interval over
	which the first $k$ events are identical. We locate
	intersections of competing event-time functions to
	subdivide this interval, and then update the affine
	expressions after fixing the next event. Since each
	run has at most $O(|V|)$ edge and deactivation events,
	and each refinement step involves polynomially many
	candidate event-time comparisons, the threshold can
	be found in polynomial time.
	
Note that for $p=0$, $\mathcal{F}= ${ \bf PPD}($N,0$) spans fewer than $k$ PoIs (because this subsection considers this case). At the other extreme, let $p_{\max}=2w(E)=2\sum_{e\in E}w_e$. Summing all edge constraints shows that the total dual mass that can be charged before all tight-edge merges is at most $w(E)$; hence no PoI can lose more than $2w(E)$ units of residual potential. Thus, with $p=p_{\max}$, no unrooted node set is deactivated because of exhausted potential before the tight-edge process attaches it to a rooted node set, and the pruned forest spans all $|P|$ PoIs. Hence, the threshold argument yields $\hat p$ satisfying $(\romannumeral1)$.
	
	\medskip
	\emph{Continuity of proportional sharing.}
	Suppose an active component $S$ starts a growth
	interval with residual potentials $\gamma_v\ge0$,
	total potential $\gamma_S=\sum_{v\in S}\gamma_v>0$, and grows
	for $0\le t\le \gamma_S$. Under proportional sharing,
	\begin{equation}\label{eq:prop-proof-increment}
		\Delta y_{v,S}=\frac{\gamma_v}{\gamma_S}t,
		\qquad
		\gamma_v'=\gamma_v\left(1-\frac{2t}{\gamma_S}\right).
	\end{equation}
	If the starting potentials and growth durations
	differ by $o(1)$ in two runs, so do the individual
	dual increments. Indeed, this follows from continuity
	when $\gamma_S$ has a positive limit, whereas for $\gamma_S\to0$
	we have
	\[
	0\le\Delta y_{v,S}\le \gamma_v/2\le \gamma_S/2.
	\]
	
	\medskip
	\emph{Event-by-event comparison.}
	We compare the executions at
	$\hat p^-$ and $\hat p^+$ by induction over
	successive events. The inductive properties are:
	\begin{enumerate}
		\item the active components in the two runs
		coincide, except over intervals of total length
		$o(1)$;
		\item the corresponding residual potentials,
		edge loads, and dual variables differ by $o(1)$.
	\end{enumerate}
	These properties hold initially, since both runs
	start from the same components with zero dual variables.
	
	Suppose that they hold immediately before the next
	events. Since the candidate event times depend
	continuously on the current residual potentials
	and edge loads, corresponding event times in the
	two runs differ by $o(1)$. If the same event occurs
	next in both runs, processing it preserves the
	inductive properties: the active-component structure
	is unchanged, apart from the $o(1)$ difference in
	event times, and the resulting dual increments
	differ by $o(1)$ according to
	\eqref{eq:prop-proof-increment}.
	
	Otherwise, the two next events must occur
	simultaneously at the limiting parameter $\hat p$.
	We distinguish the following cases.
	
	\begin{enumerate}
		
		\item[\emph{EE-I.}]
		\emph{Two edges between the same pair of components
			become tight together.}
		
		Selecting either edge merges exactly the same
		two vertex sets, making the other edge ineligible.
		The resulting component has the same root status
		and residual potentials on both sides, up to
		$o(1)$. Thus, the active-component structures
		again agree, although the selected forest edge
		may differ.
		
		\item[\emph{EE-II.}]
		\emph{Two edges involving different pairs of
			components become tight together.}
		
		If the second edge remains eligible after the
		first merge, its slack is $o(1)$ and it is processed
		after at most $o(1)$ additional active growth.
		If another event occurs first, we compare that
		event as the next step of the induction.
		
		If the second edge becomes ineligible because
		its endpoints have already been connected, it
		causes no further component change. Otherwise,
		the only relevant root-conflict case is when the
		two edges compete to attach the same active
		component to two distinct rooted components.
		Selecting either edge makes this active component
		rooted and hence inactive. The unselected edge
		then connects two distinct rooted components
		and remains ineligible throughout the subsequent
		growth. Its slack remains $o(1)$ because neither
		rooted component contributes further dual growth.
		Thus, although the two runs may produce different
		rooted components, the same active component
		ceases growing on both sides.
		
		\item[\emph{ED.}]
		\emph{An eligible edge $e=xy$ and an unrooted active
			component $X$ become tight simultaneously.}
		
		Since the candidate edge-event time is increasing
		in $\alpha$, whereas the candidate deactivation
		time is decreasing in $\alpha$, the only possible
		switch at $\hat\alpha$ is
		\[
		\varepsilon_e^-<\varepsilon_X^-,
		\qquad
		\varepsilon_X^+<\varepsilon_e^+.
		\]
		Thus, the edge is processed first in the $-$ run,
		whereas the component deactivates first in the
		$+$ run.
		Let $x\in X$ and $y\in Y$, and denote the candidate
		event times by $\varepsilon_e^\pm$ and
		$\varepsilon_X^\pm=\pi_X^\pm$. 
		Thus, $e$ is processed before $X$ deactivates
		in the $-$ run, whereas $X$ deactivates first
		in the $+$ run. Since the two event times coincide
		at $\hat\alpha$, immediately before the corresponding
		events we have
		\[
		\pi_X^-=o(1),
		\qquad
		s_e^+
		=\hat\alpha^+c_e-d_x^+-d_y^+
		=o(1).
		\]
		We distinguish three cases according to the
		status of $Y$.
		
		\emph{(i) $Y$ is active.}
		After $X$ deactivates in the $+$ run, $e$ remains
		eligible, and its slack decreases at rate at least
		one while $Y$ remains active. Hence, $e$ is
		processed after at most $o(1)$ additional growth,
		unless $Y$ deactivates first. In the latter case,
		the residual potential of $Y$ is also $o(1)$,
		since its deactivation occurs within the same
		$o(1)$ time interval. Consequently, the component
		formed by merging $X$ and $Y$ in the $-$ run
		also deactivates after at most $o(1)$ additional
		growth.
		
		\emph{(ii) $Y$ is inactive and unrooted.}
		Since $\pi_Y=0$, the component $X\cup Y$ formed
		in the $-$ run has residual potential $o(1)$
		and therefore deactivates after $o(1)$ additional
		growth. In the $+$ run, $X$ and $Y$ remain separate
		inactive components, and the unselected edge $e$
		retains slack $o(1)$ while both components remain
		inactive.
		
		If an active unrooted component $Z$ subsequently
		joins either $X$ or $Y$, then $e$ becomes eligible
		again. Its slack is still $o(1)$, so it is processed
		after at most $o(1)$ additional active growth.
		At the limiting parameter $\hat\alpha$, it is
		already tight and can be processed immediately
		after the attachment. The two runs then obtain
		the same merged component. Any intervening event
		is handled as the next event in the induction.
		
		\emph{(iii) $Y$ is rooted.}
		In the $-$ run, adding $e$ makes $X\cup Y$ rooted
		and hence inactive immediately. In the $+$ run,
		$X$ deactivates before $e$ is processed, while
		$Y$ is already rooted. Thus, neither side
		contributes further dual growth at this stage,
		and $e$ retains slack $o(1)$ while its endpoints
		remain inactive.
		
		If the component containing $X$ subsequently
		joins an active unrooted component, $e$ becomes
		eligible and is processed after at most $o(1)$
		additional active growth, unless another event
		intervenes. If that component becomes rooted
		through another attachment first, $e$ connects
		two distinct rooted components and remains
		ineligible. Hence, this case also introduces
		no positive-length discrepancy in active growth.
		
	\end{enumerate}
	
	Finally, two simultaneous deactivation events commute,
	since neither changes the other component's residual
	potential or the selected edges. Hence, they require
	no separate case.
	
	By the above case analysis, after each pair of
	competing events is processed, the two executions
	again satisfy the inductive properties. In particular,
	any unmatched active growth has duration $o(1)$,
	and the corresponding residual potentials and edge
	loads continue to differ by $o(1)$. Since each
	processed edge reduces the number of components
	and each deactivation reduces the number of active
	components, only $O(|V|)$ events occur. The induction
	therefore terminates after finitely many steps.
	
	On common growth intervals,
	\eqref{eq:prop-proof-increment} implies that the
	corresponding dual increments differ by $o(1)$.
	On unmatched intervals of total length $o(1)$,
	each dual variable increases at rate at most one
	and hence accumulates only $o(1)$ additional value.
	Summing over the $O(|V|)$ events yields
	\[
	|y^+_{v,S}-y^-_{v,S}|=o(1),
	\qquad \forall S\subseteq V,\ v\in S,
	\]
	establishing $(\romannumeral2)$.
\end{proof}
}
\subsection{Proof of Lemma~\ref{lem1130-1}}

\begin{proof}[Proof of Lemma~\ref{lem1130-1}]
		Note that any optimal solution of $k$-PenMDMTSP is feasible for PenMDMTSP. So it suffices to prove $\mathcal{C}$ (computed by Algorithm~\ref{algo4} at Line~\ref{line0128-1}) is a 2-approximation for PenMDMTSP, that is,
		\begin{equation}\label{eq1218-1}
			w(\mathcal{C})+2\pi(P\setminus P(\mathcal{C}))\leq 2opt_{pen},
		\end{equation}
		where $opt_{pen}$ is the optimal value of PenMDMTSP. The proof is similar as that for $k$-MDMTSP. We first present the LP and dual program for PenMDMTSP, then based on which get a lower bound of $opt_{pen}$ w.r.t. feasible potential assignment $\gamma^*$. Comparing with \eqref{lp-2}, there is no second constraint in the following LP program for PenMDMTSP:
		
		\begin{eqnarray}\label{lp-4}
			&&\min \sum_{e\in E}w_ex_e+\sum_{v\in P}\pi_v(1-x_v)  \\
			\mbox{s.t.}&&\sum_{e:e\in\delta(S)}x_e\geq 2x_v, \ \forall v\in P,\ S\colon v\in S\subseteq V\setminus R, \nonumber\\
			&&x_v\leq 1, \ \forall v\in P \nonumber\\
			&&x_v\geq 0, \ \forall v\in P \nonumber\\
			&&x_e\geq 0, \ \forall e\in E, \nonumber
		\end{eqnarray}		
		The dual program is
		\begin{eqnarray}\label{dual-3}
			&& \max\ \pi(P)-\sum_{v\in P}\beta_v{\color{blue}} \\
			\mbox{s.t.} && 2\sum_{S\subseteq V\setminus R:v\in S}y_{v,S}+\beta_v\geq \pi_v, \ \forall v\in P \nonumber\\
			&& \sum_{ S\subseteq V\setminus R:e\in\delta(S)}\sum_{v:v\in S}y_{v,S}\leq w_e, \ \forall e\in E\nonumber\\
			&& \beta_v\geq 0, \ \forall v\in P \nonumber\\
			&& y_{v,S}\geq 0, \ \forall v,S: v\in S\subseteq V\setminus R\nonumber
		\end{eqnarray}
		Comparing with statement above \eqref{eq1211-1}, there is no $\alpha$ and $\hat{p}$, so $\beta_v=\pi_v-\gamma^*_v$. During procedure {\bf PPD} $(N,0)$, the initial potential is        
		\begin{align*}
			\gamma_v^{(0)}=\left\{\begin{array}{ll}
				\pi_v, \ \mbox{if $v\in P$,} \\
				0, \ \mbox{otherwise,}
			\end{array}
			\right.
		\end{align*}
		Hence, $\gamma^*_v\leq \gamma_v^{(0)}\leq \pi_v$ and $\forall v\in P, \beta_v\geq 0$. The objective value of Dual~\eqref{dual-3} is
		\begin{align*}
			\pi(P)-\sum_{v\in P}\beta_v
			= \pi(P)-\sum_{v\in P}(\pi_v-\gamma^*_v)
			= \sum_{v\in P}\gamma^*_{v}.
		\end{align*}
		Now it suffices to prove 	
		\begin{equation}\label{eq1218-2}
			w(\mathcal{C})+2\pi(P\setminus P(\mathcal{C}))\leq 2\sum_{v\in P}\gamma^*_{v}.
		\end{equation}
		The inequality $w(\mathcal{C})\leq 2\sum_{v\sim \mathcal{C}}\gamma_v^*$ and $\pi(P\setminus P(\mathcal{C}))=\sum_{v\in P,\,v\not\sim\mathcal C}\gamma^*_{v}$ derive \eqref{eq1218-2}, whose proof is nearly identical to that of Lemma~\ref{lem0326-2} and \ref{lem0326-1}, respectively, with the only distinction being that in this proof, we have $\widetilde{\mathcal{C}}=\emptyset$ and every node $v\not\sim\mathcal{F}$ has potential $\hat{\gamma}_v^*=\pi_v$.
\end{proof}


\end{document}